# Coherent tunable microwave emission from a laser plasma channel driven by beats of two $CO_2$ laser beams

M. N. Shneider[1,2]

*[1]Department of Mechanical and Aerospace Engineering, Princeton University, Princeton, NJ 08544, USA*

*[2]Luxembourg Institute of Science and Technology (LIST), 4362 Esch-sur-Alzette, Luxembourg*

*E-mail: m.n.shneider@gmail.com*

## Abstract

A phase-locked, tunable source of coherent microwave radiation based on optical mixing of two $CO_2$ laser beams in a plasma produced by a femtosecond laser pulse is considered. It is shown that in a small plasma the field of polarization charges strongly suppresses the response. In a long plasma channel oriented along the bisector of the beams the driven current is a traveling wave with a phase velocity close to the speed of light, its self-fields almost cancel, and the channel radiates as a traveling-wave antenna into a forward cone whose angle can be controlled by the crossing angle of the beams. Tilting the channel relative to the bisector by a fraction of a milliradian noticeably changes the phase velocity of the beat (ponderomotive) force along the channel and the radiated power. If the tilt makes the beat force move along the channel slower than light, the power decreases; if it makes it move faster than light, a tilt of a few milliradians increases the power owing to Cherenkov phase matching along the channel. Refraction of the $CO_2$ laser beams on the channel itself limits the effective linear electron density and, together with the kinetics of air plasma in the laser field, determines the achievable microwave power. A hollow plasma channel, frequency tuning and the use of the detected signal for plasma diagnostics are discussed. Although the conversion efficiency is very low, the emission, unlike that of conventional broadband THz sources based on femtosecond filaments, is a single narrow spectral line in the 1–300 GHz range whose frequency and phase are set externally by the lasers or by an RF synthesizer, so that it can be tuned and chirped electronically and detected coherently; it is generated at a remote location in air defined by the beams, without antennas or electrodes.

**Keywords:** optical mixing; laser-induced plasma; phase-locked microwave source; tunable coherent source; traveling-wave antenna; ponderomotive force; plasma kinetics in air; $CO_2$ laser.

## Nomenclature

SI units are used throughout. Symbols used only locally (integration variables, auxiliary functions) are defined where they appear. Intensities are denoted by the script letter $\mathcal{I}$ ($CO_2$ laser beams: $\mathcal{I}_1$, $\mathcal{I}_2$, $\mathcal{I}_j$, $\mathcal{I}_{\mathrm{vac}}$, $\mathcal{I}_{\mathrm{peak}}$; radiated microwave: $\mathcal{I}_{\mathrm{rad}}$); the plain letter $I$ ($I$, $I(z)$, $I_0$) denotes the channel current; $I_n(x)$ and $K_n(x)$ with an argument are modified Bessel functions.

| Symbol | Meaning | Units, typical value |
|---|---|---|
| *Laser beams and beat drive* | | |
| $\omega_1,\ \omega_2,\ \omega;\ \lambda$ | $CO_2$ laser frequencies, $\omega \approx \omega_{1,2}$; laser wavelength | $\mathrm{s}^{-1}$; 10.6 µm |
| $\mathbf{k}_1,\ \mathbf{k}_2;\ k$ | laser wave vectors; laser wavenumber | $\mathrm{m}^{-1}$ |
| $\mathbf{E}_{ja},\ \mathcal{I}_j$ | field amplitude and intensity of beam $j$ ($j = 1,2$) | V/m; $\mathrm{W/m}^2$, $10^{12}$–$10^{13}$ |
| $\Phi_j$ | phase of beam $j$ | – |
| $\mathbf{A},\ \varphi,\ \chi$ | vector and scalar potentials; gauge function | V·s/m; V |

| Symbol | Meaning | Units, typical value |
| --- | --- | --- |
| $\Omega = \omega_2 - \omega_1,\ f_0 = \Omega/2\pi$ | beat (microwave) angular frequency and frequency | $\mathrm{s}^{-1}$; 10–300 GHz |
| $f$ | frequency in spectra | Hz |
| $\mathbf{q} = \mathbf{k}_2 - \mathbf{k}_1;\ q_x,\ q_z$ | beat wave vector; its transverse and longitudinal components | $\mathrm{m}^{-1}$; $q \approx 209.4$ at 10 GHz |
| $\alpha$ | full crossing angle of the beams | rad, 3–10 mrad |
| $\zeta$ | tilt of the fringes, $\tan\zeta = q_z/q_x$ | rad |
| $r_L$ | beam radius ($1/e^2$ intensity) | m, 1 mm |
| $z_R$ | Rayleigh length | m |
| $E_{\mathrm{eff}}$ | effective beat field, Eq. (5) | V/m, 0.44 |
| $E_{\mathrm{th}}$ | equivalent field of the thermal (electron-pressure) force, Eq. (35) | V/m |
| $\mathcal{I}_i$ | intensity equivalent to $E_{\mathrm{eff}}$, Eq. (5) | $\mathrm{W/m}^2$, $2.6 \times 10^{-4}$ |
| $a_0 = eE_{\mathrm{eff}}/m$ | amplitude of the beat acceleration | $\mathrm{m/s}^2$, $7.7 \times 10^{10}$ |
| $a_{0,\mathrm{peak}}$ | $a_0$ at the on-axis intensities of the incident beams at $z = 0$, Eq. (30) | $\mathrm{m/s}^2$ |
| $v_g,\ n_g;\ n_{\mathrm{MW}}$ | optical group velocity; group index; microwave refractive index of air | m/s; –; – |
| $N_{\mathrm{MW}}$ | microwave refractivity of air, $(n_{\mathrm{MW}} - 1) \times 10^6$ | – |
| $p_g,\ p_w$ | total gas pressure; partial pressure of water vapor | hPa |
| $v_z$ | phase velocity of the fringes along the channel | m/s |
| $\Delta$ | velocity mismatch, $\Delta = q/k_0 - 1 \approx n_g - n_{\mathrm{MW}}$; $n_{\mathrm{MW}} v_z/c \approx 1 - \Delta + \alpha^2/8$; $\Delta_{\mathrm{eff}}$, $\Delta_{\mathrm{air}}$, $\Delta_{\mathrm{pl}}$: Eq. (23) | –, $-1.5 \times 10^{-4}$ to $+10^{-4}$ (Section 5.6); $10^{-4}$ in the calculations |
| $v_{\mathrm{ph}},\ \gamma$ | phase velocity of the current wave, $v_{\mathrm{ph}} = \Omega/q$; its Lorentz factor, $\gamma^{-2} = 1 - v_{\mathrm{ph}}^2/c^2$ | m/s; – |
| $\tau_p$ | $CO_2$ laser pulse duration | s, 100 ns |
| *Plasma* | | |
| $n,\ n_e;\ n_0$ | electron density; its initial maximum value (on the axis of a filled channel, in the wall of a hollow channel) | $\mathrm{m}^{-3}$, $10^{20}$–$10^{23}$ |
| $N$ | gas number density | $\mathrm{m}^{-3}$, $2.5 \times 10^{25}$ |
| $N_l = \int n\, dS$ | linear electron density of the channel; integrals $\int \ldots dS$ are taken over the channel cross-section $S$ | $\mathrm{m}^{-1}$ |
| $N_e$ | total number of electrons in a small plasma | – |
| $n_c$ | critical density for the $CO_2$ laser light, $n_c = \varepsilon_0 m\omega^2/e^2$ | $\mathrm{m}^{-3}$, $0.99 \times 10^{25}$ |
| $\omega_p$ | electron plasma frequency, $\omega_p = (e^2 n/\varepsilon_0 m)^{1/2}$ | $\mathrm{s}^{-1}$ |
| $\nu$ | total electron transport (momentum-transfer) collision frequency, $\nu \approx \nu_{en} + \nu_{ei}$ | $\mathrm{s}^{-1}$, (1.5–3.1)$\times 10^{12}$ |
| $\nu_{en},\ \nu_{ei};\ k_{ei}$ | electron–neutral and electron–ion collision frequencies; electron–ion rate coefficient, $\nu_{ei} = k_{ei}(T_e)n_e$ (Section 7.1) | $\mathrm{s}^{-1}$; $\mathrm{m}^3/\mathrm{s}$ |
| $\ln\Lambda$ | Coulomb logarithm | – |
| $\nu_{\mathrm{eff}}$ | collision frequency from the BOLSIG+ mobility, Eq. (32) | $\mathrm{s}^{-1}$ |
| $\nu_i,\ \nu_a$ | ionization and attachment frequencies | $\mathrm{s}^{-1}$ |
| $\beta$ | effective electron–ion recombination coefficient | $\mathrm{m}^3/\mathrm{s}$ |
| $\mu N$ | reduced electron mobility | $(\mathrm{V \cdot m \cdot s})^{-1}$ |
| $E;\ E/N$ | rms field of the $CO_2$ laser light, $E^2 = (\mathcal{I}_1 + \mathcal{I}_2)/(\varepsilon_0 c)$; reduced field | V/m; Td |
| $\bar{\varepsilon},\ T_e$ | mean electron energy; electron temperature, $T_e = 2/3\,\bar{\varepsilon}$ | eV |
| $T,\ T_i,\ T_v$ | gas, ion and vibrational temperatures | K |
| $P_{\mathrm{abs}},\ \mathcal{E}$ | absorbed power and absorbed energy per unit volume | $\mathrm{W/m}^3$; $\mathrm{J/m}^3$ |

| Symbol | Meaning | Units, typical value |
| --- | --- | --- |
| $P_{\mathrm{el}},\ P_{ei},\ P_{\mathrm{rot}}$ | parts of $P_{\mathrm{abs}}$ lost in elastic, electron–ion and rotational collisions | $\mathrm{W/m^3}$ |
| $f_{\mathrm{heat}}$ | fraction of absorbed power that heats the gas promptly | –, 0.2–1% |
| $R_r,\ \nu_{rk}^{\pm}$ | rate of reaction $r$; stoichiometric coefficients of species $k$ | $\mathrm{m^{-3}s^{-1}}$; – |
| $\tau_\varepsilon$ | electron energy relaxation time, $1/\nu_\varepsilon$ | s |
| $\nu_\varepsilon$ | frequency of linear energy relaxation of the electrons, Eq. (34) | $\mathrm{s^{-1}}$, $\sim 10^{11}$ |
| $P_e;\ g_\varepsilon;\ L_\varepsilon$ | absorbed power per electron, $P_e = E^2 g_\varepsilon$; its value per unit $E^2$ (high-frequency conductivity per electron); energy loss rate per electron (Sections 7.1, 7.4) | W; $\mathrm{W\ m^2/V^2}$; W |
| $\eta_b$ | depth of the beat modulation of the intensity, $\eta_b = 2\sqrt{\mathcal{I}_1\mathcal{I}_2}/(\mathcal{I}_1 + \mathcal{I}_2)$, Eq. (34) | –, 1 for equal beams |
| $U_p$ | beat ponderomotive potential in volts, $E_{\mathrm{eff}}/q_z$ (Section 7.4) | V, $2.1 \times 10^{-3}$ |
| $\mathcal{R}$ | ratio of the thermal and ponderomotive forces, Eq. (35) | – |
| $D_a$ | ambipolar diffusion coefficient | $\mathrm{m^2/s}$ |
| $\sigma(\Omega),\ \sigma(\omega)$ | plasma conductivity at the beat frequency; at the laser frequency, $\sigma(\omega) \approx \varepsilon_0 \omega_p^2 \nu/\omega^2$ | S/m |
| $n_r$ | refractive index of the plasma for the $CO_2$ laser light | – |
| $P_L$ | $CO_2$ laser beam power | W |
| $\lambda_D,\ \alpha_s$ | Debye length; Thomson scattering parameter, $\alpha_s = 1/(k_s \lambda_D)$ | m; – |
| $h(t)$ | normalized envelope of the current, $h \approx n_e(t)/n_0$ | – |
| $u = \beta n_0 t$ | normalized recombination time | – |
| $\tau$ | plasma age at a given point, $t - z/c$ | s |
| *Small plasma (Sections 3, 4)* | | |
| $z,\ z_0,\ \psi$ | displacement of the electron cloud, its amplitude and phase | m; m; rad |
| $N_d,\ N_\parallel$ | depolarization factor; its longitudinal value for a prolate ellipsoid | – |
| $s,\ \epsilon$ | semi-axis ratio and eccentricity of the ellipsoid | – |
| $V$ | plasma volume | $\mathrm{m^3}$ |
| $p_d$ | dipole moment of the plasma | C·m |
| $\langle \Pi \rangle$ | radiated dipole power | W |
| $\mathcal{I}_{\mathrm{rad}},\ E_{0,\mathrm{rad}}$ | radiated intensity and field amplitude at distance $R$ | $\mathrm{W/m^2}$; V/m |
| $E_{\mathrm{pol}}$ | depolarizing field | V/m |
| $\theta$ | angle to the dipole or channel axis | rad |
| *Channel and its current* | | |
| $a;\ a_{\mathrm{ref}}$ | channel radius; reference radius in Fig. 4(c) | m, 100 µm |
| $L$ | channel length | m, 1 mm–30 cm |
| $\rho;\ \boldsymbol{\rho}$ | distance from the channel axis (scalar); transverse position vector, $\boldsymbol{\rho} = (x, y)$, $\lvert\boldsymbol{\rho}\rvert = \rho$ | m |
| $I(z),\ I_0$ | channel current and its amplitude | A, ~16 µA |
| $\ell$ | Gaussian envelope length, $\ell = \sqrt{2}\, r_L/\alpha$ | m |
| $\beta_t;\ \beta_{t,c}$ | tilt of the channel to the bisector in the crossing plane; its critical value for the nearly luminal regime (Section 5.5) | rad, $\lesssim 3$ mrad; mrad |
| $g(z)$ | envelope of the current amplitude along the channel, $\max g = 1$ ($g = e^{-z^2/\ell^2}$ for the Gaussian overlap) | – |
| $Q$ | line charge per unit length | C/m |
| $j_z$ | longitudinal current density in the channel, Eq. (10) | $\mathrm{A/m^2}$ |

| Symbol | Meaning | Units, typical value |
|---|---|---|
| $\rho_{\mathrm{ch}}$ | charge density in the channel, $\rho_{\mathrm{ch}} = (q/\Omega) j_z$ (continuity), Eq. (10); the subscript distinguishes it from the radial coordinate $\rho$ | $\mathrm{C/m^3}$ |
| $E_z$ | longitudinal self-field | V/m |
| $\kappa$ | radial decay constant, $\kappa^2 = q^2 - k_0^2$ | $\mathrm{m}^{-1}$ |
| $G,\ N_{\mathrm{eff}},\ \Omega_{\mathrm{sc}}$ | form factor of the self-field; effective depolarization factor; screening frequency (eigenfrequency of the electron oscillations against the self-field), $\Omega_{\mathrm{sc}}^2 = \omega_p^2 N_{\mathrm{eff}}$ | –; –; $\mathrm{s}^{-1}$ |
| $\ell_{\mathrm{end}}$ | length of the screened end region | m, ~2 cm |
| $\delta_s,\ \delta_p$ | skin depth at $\Omega$; collisionless skin depth $c/\omega_p$ | m |
| $r_e$ | classical electron radius, $r_e = e^2/(4\pi\varepsilon_0 mc^2)$ | m, $2.82 \times 10^{-15}$ |
| $N_l^{\mathrm{lim}}$ | limiting linear density of a filled channel set by refraction, $N_l^{\mathrm{lim}} = 1/(4r_e)$, Eq. (26) | $\mathrm{m}^{-1}$, $\approx 9 \times 10^{13}$ |
| $\theta_{\mathrm{cr}},\ z_{\mathrm{ex}}$ | critical angle of total internal reflection; expulsion length | rad; m |
| $D(z)$ | overlap factor, Eq. (28) | – |
| $\widetilde{D}(t)$ | overlap factor averaged over the channel length, Eq. (38) | – |
| $E,\ E_0$ | $CO_2$ laser field with and without plasma | V/m |
| $\mathcal{I}_{\mathrm{vac}}$ | $CO_2$ laser intensity without plasma | $\mathrm{W/m^2}$ |
| $p,\ K,\ \widetilde{K}$ | longitudinal wavenumber of the Fourier expansion; kernel of Eq. (30) and its transform | $\mathrm{m}^{-1}$ |
| $R_{\mathrm{in}},\ d,\ \bar{R};\ \theta_m$ | inner radius, wall thickness and mean wall radius ($\bar{R} = R_{\mathrm{in}} + d/2$) of a hollow channel; angle of its fundamental mode | m; rad |
| $\beta_{0m};\ L_b$ | propagation constant (longitudinal wavenumber) of the axisymmetric waveguide mode $\mathrm{LP}_{0m}$, field $\propto e^{i\beta_{0m}z}$; beat length of the modes $\mathrm{LP}_{01}$ and $\mathrm{LP}_{02}$, $L_b = 2\pi/(\beta_{01} - \beta_{02})$ (Section 6.4) | $\mathrm{m}^{-1}$; m |
| $N_l^{\mathrm{eff}}(z)$ | effective linear density of driven electrons, Eq. (29): electrons per unit length weighted by the local $CO_2$ laser intensity, $\mathcal{I}_{\mathrm{peak}}^{-1} \int n\,\mathcal{I}\,dS$; $N_l^{\mathrm{eff}}/N_l$ is the normalized drive | $\mathrm{m}^{-1}$ |
| *Radiation and detection* | | |
| $k_0 = n_{\mathrm{MW}}\Omega/c \approx \Omega/c,\ \lambda_\Omega$ | microwave wavenumber and wavelength | $\mathrm{m}^{-1}$; m |
| $Z_0 = 1/(\varepsilon_0 c)$ | impedance of free space | Ω, 377 |
| $F(\theta)$ | array factor of the current, Eq. (16) | A·m |
| $d\Omega_s$ | element of solid angle | sr |
| $dP/d\Omega_s$ | angular distribution of the radiated power | W/sr |
| $P$ | total radiated power | W |
| $\theta_{\mathrm{max}},\ \theta_p$ | angle of maximum emission (sharp and Gaussian channel) | rad |
| $\theta_c$ | Cherenkov angle for $v_z > c/n_{\mathrm{MW}}$ | rad |
| $W,\ dW/df$ | pulse energy; its spectral density | J; J/Hz |
| $\xi$ | collection efficiency: fraction of the radiated energy delivered to the receiver input (aperture and collector losses included) | – |
| $T_{\mathrm{sys}},\ k_B$ | system noise temperature; Boltzmann constant | K; J/K |
| $S_a$ | effective area of the receiving antenna | $\mathrm{m}^2$ |
| SNR | signal-to-noise ratio | – |
| $B;\ N_s;\ P_n$ | receiver bandwidth (intermediate-frequency, IF, or filter bandwidth); number of coherently accumulated shots; noise power per sample after accumulation, $k_B T_{\mathrm{sys}} B/N_s$ (Section 12.2) | Hz; –; W |
| $\Psi_0,\ s_{en},\ n_1$ | fitted phase offset, scale of $\nu_{en}$ and initial density in the inversion (Section 12.2) | rad; –; $\mathrm{m}^{-3}$ |

| Symbol | Meaning | Units, typical value |
| --- | --- | --- |
| *Constants* | | |
| $e,\ m$ | elementary charge; electron mass | C; kg |
| $c,\ \varepsilon_0,\ \mu_0$ | speed of light; vacuum permittivity and permeability | m/s; F/m; H/m |
| $\gamma_E$ | Euler’s constant | 0.5772 |
| *Special functions* | | |
| $I_n,\ K_n;\ J_1;\ H_0^{(1)}$ | modified Bessel functions; Bessel function; Hankel function | – |
| $\mathrm{Ci},\ \mathrm{Cin}$ | cosine integrals, $\mathrm{Cin}(x) = \ln x + \gamma_E - \mathrm{Ci}(x)$ | – |

# 1. Introduction

Generation of microwave and terahertz (THz) radiation by laser-produced plasmas has attracted considerable interest [1–9]. In most schemes the radiation originates from transient currents driven by ponderomotive or photo-ionization forces during the formation of the plasma; consequently, the emission is broadband, with a spectrum defined by the laser pulse duration or by the polarization time of the plasma. Femtosecond filaments in air emit forward conical THz radiation by a transition–Cherenkov mechanism [6, 7]. Laser plasmas driven by ultrashort mid-infrared pulses also emit coherently enhanced, ultra-broadband microwave pulses with spectra extending to the sub-gigahertz range, consistent with Cherenkov-type radiation by ponderomotively driven plasma currents [10]; such secondary emission of a filament can be described as the transient radiation of a pulsed antenna, whose length sets the low-frequency cutoff of the spectrum [11]. Two-color (fundamental plus second-harmonic) filamentation produces sub-cycle THz pulses with energies up to tens of µJ in the near infrared and sub-mJ in the mid-infrared [5, 9].

A different mechanism was proposed in [1]. It uses optical mixing in plasma [12]: two co-propagating, plane-polarized laser beams with closely spaced frequencies produce a longitudinal ponderomotive force at the difference frequency $\Omega$, which drives coherent electron oscillations in a small plasma. If the plasma is much smaller than the wavelength $\lambda_\Omega = 2\pi c/\Omega$, it radiates as a point dipole at the frequency $\Omega$, which is set entirely by the lasers and can be tuned. In this limit the problem is equivalent to coherent (Rayleigh) microwave scattering from a small laser plasma [13], which underlies radar-REMPI diagnostics [14, 15]. Related ideas include THz generation by beating lasers in rippled or magnetized plasmas [16, 17] and directed RF generation by laser pulse trains in air [18]; tunable narrow-band THz emission from filaments has also been demonstrated using chirped two-color pulse sequences [19].

However, the model of [1] does not take into account the field of polarization charges, which, as we show below, strongly suppresses the response of a small plasma. It is also not clear how a coherent beat current behaves in an extended plasma and how efficiently it radiates. This work considers a long plasma channel oriented along the beat wave vector and estimates the radiated power and the shape, spectrum and energy of the emitted pulses, taking into account the plasma kinetics in the $CO_2$ laser field and the refraction of the laser beams on the channel. As far as we know, this configuration has not been considered before.

We present the device as a phase-locked, tunable source of coherent microwave radiation, not as a high-efficiency THz generator. Here phase-locked means that the frequency and phase of the emitted wave are fixed by an external reference rather than by random processes in the plasma: the current is driven by the beat of the $CO_2$ lasers, so the emission occurs at the difference frequency, and its phase equals the phase difference of the two optical fields plus a known contribution of the plasma response. When the two frequencies are produced from one laser by an electro-optic modulator [20–22], this phase difference is set by a microwave synthesizer and is reproducible from shot to shot (Section 8.1); this makes synchronous heterodyne detection and coherent accumulation over many shots possible (Section 12). The frequency is tuned by the synthesizer without changing the plasma, and the emission is narrow-band, with a linewidth set by the plasma lifetime. Femtosecond filaments, in contrast, produce much more energetic but broadband single-cycle pulses whose spectrum is determined by the plasma itself and is not locked to an external reference. As shown below, the pulse energy of the present source is many orders of magnitude below that of femtosecond-filament THz sources. However, the emission is a single spectral line at the difference frequency of the lasers, its frequency can be tuned electronically and chirped, its carrier phase is locked to the optical beat (or to the synthesizer that drives a modulator), and it is generated at a distance in air without antennas or electrodes. These properties, rather than the energy, determine the possible applications, in particular coherent detection and plasma diagnostics (Sections 10 and 12).

The paper is organized as follows.

1. We verify the original model, identify the collision frequency implicitly used in [1], and show that depolarization screening dominates for the plasma geometry considered there (Section 3).
2. We show that a long channel oriented along $\mathbf{q}$ avoids the screening because the driven current is a luminal traveling wave, derive the self-consistent current, and estimate the end effects (Section 4).
3. We analyze the radiation of the channel as a traveling-wave antenna, the role of the crossing angle, the phase velocity of the beat pattern (including the analogy with optical lattices used in coherent Rayleigh–Brillouin scattering, CRBS), and the superluminal (Cherenkov) regime (Section 5).
4. We show that refraction of the drive beams on the channel imposes a fundamental limit on the effective linear electron density, solve the self-consistent problem with refraction and screening, and analyze a hollow-channel waveguide (Section 6).
5. We develop a kinetic model of air plasma under the $CO_2$ laser beams with full ion chemistry and electron coefficients from a high-frequency BOLSIG+ calculation (Section 7), estimate the thermal (electron-pressure) force produced by the beat modulation of the electron temperature (Section 7.4), and use the kinetic model to obtain the temporal shape, spectrum and energy of the emitted pulses (Section 8).
6. We discuss frequency tuning, detection and the optimum regime, and compare the scheme with filament-based THz sources and related work, from the point of view of frequency and phase control rather than efficiency (Sections 9–11).
7. We show that the detected signal can itself be used for diagnostics of the filament plasma: its envelope, carrier phase and frequency dependence yield the electron density decay, the collision frequency and, through electron–ion collisions, the absolute electron density, and we test the inversion on a synthetic signal with realistic receiver noise; scattering, refraction and absorption of the $CO_2$ laser beams themselves provide further diagnostics (Section 12).

Unless otherwise stated, numerical estimates are for atmospheric air (1 atm, 300 K, $N = 2.5 \times 10^{25}$ $m^{-3}$), $CO_2$ lasers ($\lambda = 10.6$ μm, $\omega = 1.78 \times 10^{14}$ $s^{-1}$), $\mathcal{I}_1 = \mathcal{I}_2 = 10^{12}$ $W/m^2$, $f_0 = \Omega/2\pi = 10$ GHz ($\lambda_\Omega = 3$ cm), initial (seed) electron density on the channel axis $n_0 = 10^{23}$ $m^{-3}$ ($\omega_p = 1.78 \times 10^{13}$ $s^{-1}$), channel radius $a = 100$ μm and beam radius $r_L = 1$–2 mm.

The experimental arrangement considered in this paper is shown schematically in Fig. 1. A femtosecond (or UV) pulse pre-ionizes a thin plasma channel of radius $a$. Two $CO_2$ laser beams with frequencies $\omega_1$ and $\omega_2 = \omega_1 + \Omega$ cross at a small angle $\alpha$, and the channel lies along their bisector. In the overlap region, of length $\ell \approx \sqrt{2}\, r_L/\alpha$, the beat ponderomotive force drives a longitudinal current wave $I(z, t) = I_0 g(z) e^{i(qz - \Omega t)}$ that moves along the channel at nearly the speed of light; here $g(z)$ is the dimensionless envelope of the current amplitude along the channel, normalized to $\max g = 1$ ($g = 1$ on $0 \le z \le L$ for a sharp-ended channel, Section 5.2, and $g = e^{-z^2/\ell^2}$ for the Gaussian overlap of the beams, Section 5.3). The fringes themselves are nearly parallel to the channel, because $|q_x| \approx k\alpha \gg q_z \approx \Omega/c$; it is their intersection with the channel that moves at $\approx c$ (Section 5.5). The channel therefore radiates as a traveling-wave antenna: the emission at $f = \Omega/2\pi$ forms a forward cone at $\theta_p \approx \sqrt{2/k_0 \ell}$ and is received by a horn. The $CO_2$ laser pulses (~100 ns) follow the ionizing pulse, so the electron density $n_e(t)$ decays during the drive. The ionizing pulse itself emits a short broadband electromagnetic pulse that precedes the beat signal; its separation from the beat signal is discussed in Section 10.

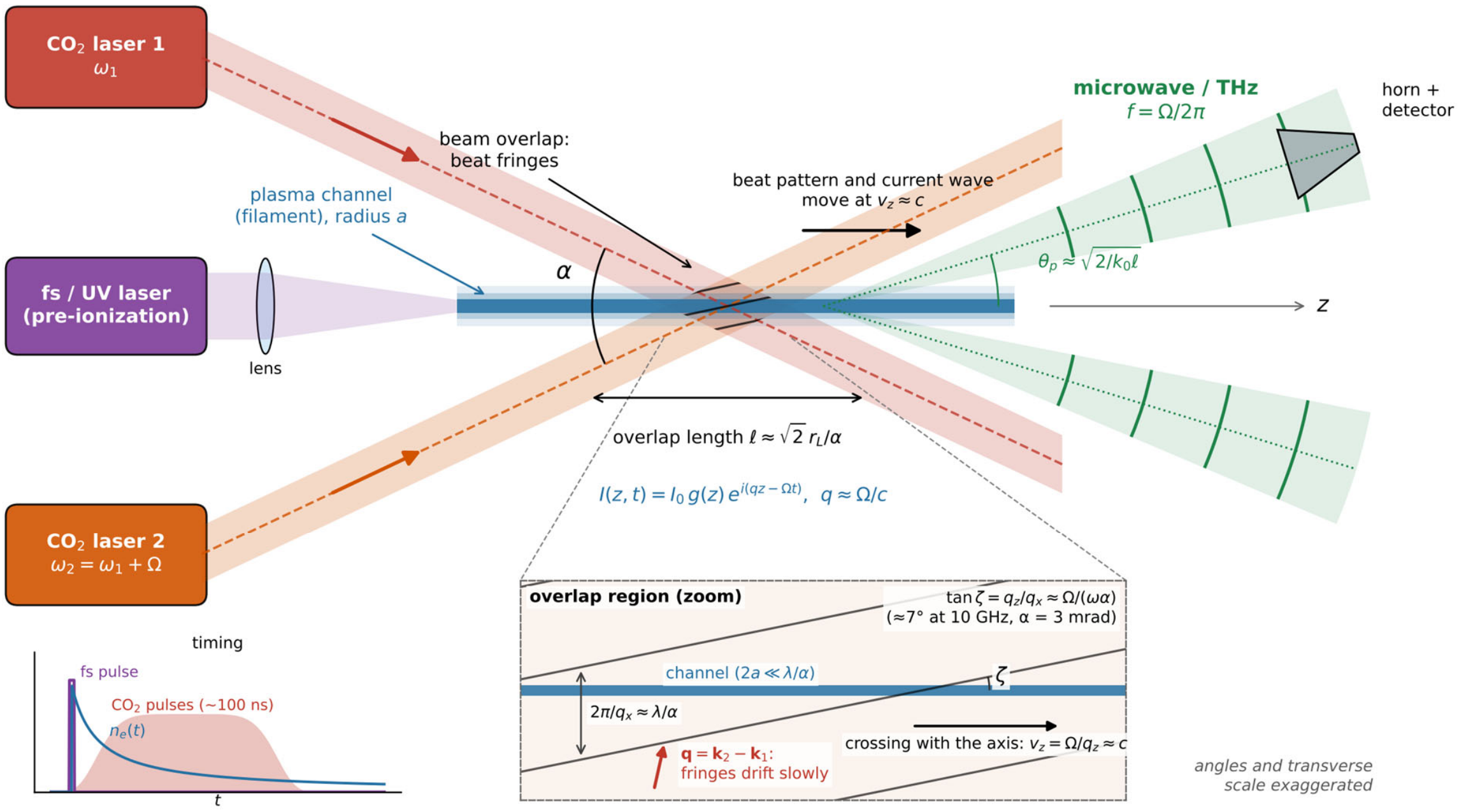

Figure 1. Schematic of the experiment (angles and transverse scale exaggerated). A fs/UV pulse creates the plasma channel; two $CO_2$ laser beams ($\omega_1, \omega_2 = \omega_1 + \Omega$), linearly polarized perpendicular to the plane of the figure, cross at an angle $\alpha$ along the channel; the beat fringes in the overlap region are nearly parallel to the channel (zoom: their normal is $\mathbf{q} = \mathbf{k}_2 - \mathbf{k}_1$, tilt $\tan\zeta = q_z/q_x \approx \Omega/(\omega\alpha)$, transverse period $\lambda/\alpha \gg 2a$); they drift slowly along $\mathbf{q}$, while their intersection with the channel, and hence the driven current wave, moves at $v_z = \Omega/q_z \approx c$; the microwave/THz radiation at $f = \Omega/2\pi$ is emitted in a forward cone at $\theta_p$ and detected by a horn. Inset: timing of the ionizing pulse, the $CO_2$ laser pulses and the electron density.

# 2. Beat ponderomotive force

Let us consider two linearly polarized plane waves with parallel polarizations (Fig. 2), $\mathbf{E}_{1a} \parallel \mathbf{E}_{2a} \perp \mathbf{k}_1, \mathbf{k}_2$. For crossing beams this means that both beams are polarized perpendicular to the crossing plane (along $y$ in Fig. 1 and Eq. (20)). The beat force is proportional to $\mathbf{E}_{1a} \cdot \mathbf{E}_{2a}$; it vanishes for orthogonal polarizations, and for polarizations lying in the crossing plane it is reduced by the factor $\cos\alpha$, i.e. negligibly at $\alpha \lesssim 10$ mrad. In the gauge $\varphi = 0$,

$$\mathbf{E} = \sum_{j=1,2} \mathbf{E}_{ja} \cos\Phi_j, \qquad \Phi_j = \omega_j t - \mathbf{k}_j \cdot \mathbf{r}, \qquad \mathbf{A} = -\sum_j \frac{\mathbf{E}_{ja}}{\omega_j} \sin\Phi_j, \qquad \mathcal{I}_j = 1/2\, \varepsilon_0 c E_{ja}^2. \qquad (1)$$

*On the gauge.* The potentials are defined up to the transformation $\mathbf{A} \to \mathbf{A} + \nabla\chi$, $\varphi \to \varphi - \partial\chi/\partial t$, which leaves $\mathbf{E} = -\nabla\varphi - \partial\mathbf{A}/\partial t$ and $\mathbf{B} = \nabla \times \mathbf{A}$ unchanged. The choice $\chi = \int \varphi\, dt$ gives the temporal (Weyl) gauge $\varphi = 0$, in which $\mathbf{E} = -\partial\mathbf{A}/\partial t$. For free plane waves without charges the field is transverse and $\nabla \cdot \mathbf{A} = 0$ holds as well, i.e. this is the radiation gauge. In it $\mathbf{A}$ is fixed uniquely by the field ($\mathbf{A} = -\mathbf{E}_a \sin\Phi/\omega$ for each wave), and $e^2\langle A^2\rangle/2m$ coincides with the standard ponderomotive potential, the mean quiver energy of the electron. Since $A^2$ itself is gauge dependent, writing the force through $\langle A^2\rangle$ is meaningful in this gauge; the resulting force is gauge invariant and can be obtained directly from $\mathbf{E}$ and $\mathbf{B}$. The self-fields of the current wave in the channel (Section 4) have sources, $\varphi \neq 0$, and are treated in the Lorenz gauge.

The equation of motion of an electron (charge $-e$) at optical frequencies, where collisions are negligible ($\nu \approx 2$–$5 \times 10^{12}\ \mathrm{s}^{-1} \ll \omega$), is $m\dot{\mathbf{v}} = -e(\mathbf{E} + \mathbf{v} \times \mathbf{B})$. To first order $\mathbf{v}_1 = e\mathbf{A}/m$; for the base parameters $v_1 \approx eE_{1a}/(m\omega) \approx 2.7 \times 10^4$ m/s $\ll c$. To second order the magnetic force is

$$\mathbf{F}^{(2)} = -\frac{e^2}{m}\mathbf{A} \times (\nabla \times \mathbf{A}) = -\frac{e^2}{2m}\nabla A^2 + \frac{e^2}{m}(\mathbf{A} \cdot \nabla)\mathbf{A} = -\frac{e^2}{2m}\nabla A^2, \qquad (2)$$

where the last term vanishes for transverse plane waves; this is the standard ponderomotive force [23] for a two-frequency field [12]. Retaining in $A^2$ only the cross term at the difference frequency,

$$\langle A^2 \rangle_\Omega = \frac{E_{1a}E_{2a}}{\omega_1\omega_2}\cos(\Omega t - \mathbf{q} \cdot \mathbf{r}), \qquad \Omega = \omega_2 - \omega_1, \quad \mathbf{q} = \mathbf{k}_2 - \mathbf{k}_1, \qquad (3)$$

we obtain the beat acceleration (Eq. (4) of [1])

$$\ddot{\mathbf{r}}_q = -\frac{e^2}{m^2}\frac{E_{1a}E_{2a}}{2\omega_1\omega_2}\,\mathbf{q}\sin(\Omega t - \mathbf{q} \cdot \mathbf{r}). \qquad (4)$$

It is convenient to introduce the equivalent driving field and the equivalent “incident” intensity (Eqs. (5) and (9) of [1]):

$$E_{\text{eff}} = \frac{e}{m}\frac{E_{1a}E_{2a}\,q}{2\omega_1\omega_2} = \frac{e}{m}\frac{(\mathcal{I}_1\mathcal{I}_2)^{1/2}q}{\varepsilon_0 c\,\omega_1\omega_2}, \qquad \mathcal{I}_i = 1/2\,\varepsilon_0 c E_{\text{eff}}^2 = \frac{e^2}{2m^2\varepsilon_0 c}\frac{\mathcal{I}_1\mathcal{I}_2\,q^2}{\omega_1^2\omega_2^2}. \qquad (5)$$

For co-propagating beams $q = \Omega n_g/c \approx \Omega/c$, so that $\mathcal{I}_i \propto \Omega^2\lambda^4$; at equal intensities a $CO_2$ laser (10.6 μm) gives a $10^2$ times larger beat force ($E_{\text{eff}} \propto \lambda^2$) and $10^4$ times larger $\mathcal{I}_i$ and radiated power than an Nd:YAG laser (1.06 μm). For the base parameters ($q = 209\ \text{m}^{-1}$): $E_{\text{eff}} = 0.44$ V/m, $\mathcal{I}_i = 2.6 \times 10^{-4}\ \text{W/m}^2$, and the acceleration amplitude is $a_0 = eE_{\text{eff}}/m = 7.7 \times 10^{10}\ \text{m/s}^2$. For realistic Gaussian beams $\langle A^2 \rangle$ also has transverse gradients on the scale $1/r_L > q$. For a plasma centered on the beam axis their dipole contribution cancels. However, an off-axis plasma acquires a transverse dipole, which sets requirements on the alignment.

In a collisional plasma the beat also modulates the heating of the electrons, since the heating rate, $e^2\nu\langle E^2 \rangle/[m(\omega^2 + \nu^2)]$, is proportional to the intensity averaged over the optical period, which contains the beat term $E_{1a}E_{2a}\cos(\Omega t - \mathbf{q} \cdot \mathbf{r})$. This produces an additional, thermal (electron-pressure) force with the same wave vector. This force is estimated in Section 7.4; elsewhere in the paper only the ponderomotive force, Eqs. (4)–(5), is retained.

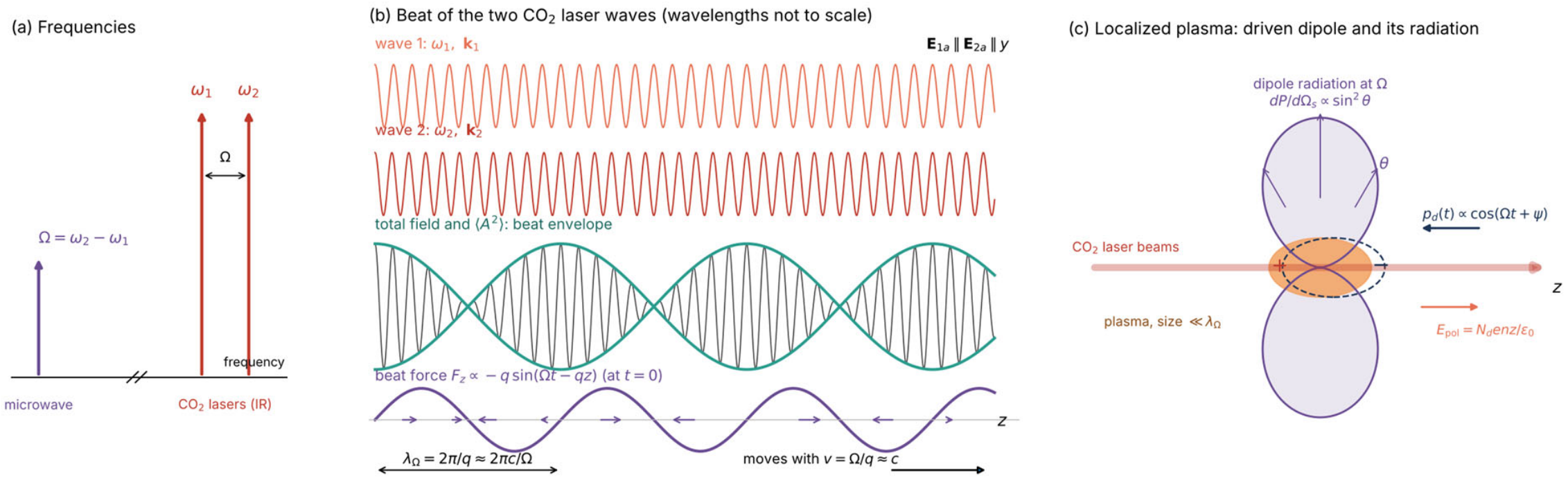

Figure 2. Optical mixing and microwave generation by a localized plasma (schematic). (a) Two $CO_2$ laser waves with frequencies $\omega_1$ and $\omega_2$ produce a beat at the microwave frequency $\Omega = \omega_2 - \omega_1$. (b) The waves (wavelengths not to scale), polarized in parallel, form a beat pattern of $\langle A^2 \rangle$ with period $\lambda_\Omega = 2\pi/q$ that moves along $\mathbf{q} = \mathbf{k}_2 - \mathbf{k}_1$ with $v = \Omega/q \approx c$; the beat ponderomotive force, Eq. (4), pushes the electrons away from the maxima of $\langle A^2 \rangle$ and oscillates at $\Omega$. (c) In a plasma much smaller than $\lambda_\Omega$ the force displaces the electron cloud as a whole by $z$; the separated charges form an oscillating dipole $p_d$, opposed by the depolarizing field $E_{\text{pol}}$ (Section 3.3), which radiates at $\Omega$ with the dipole pattern $\propto \sin^2\theta$ (Section 3.1).

# 3. Point-like plasma: dipole emission and depolarization screening

## 3.1. Response and dipole radiation

For a uniform quasineutral plasma ellipsoid with density $n$ and the beat force along its axis $z \parallel \mathbf{q}$, the displacement $z$ of the electrons creates a uniform depolarizing field $E_{\mathrm{pol}} = N_d e n z/\varepsilon_0$ [24], where $N_d$ is the depolarization factor. Here $\nu$ is the total transport (momentum-transfer) collision frequency of the electrons, which includes electron–neutral and electron–ion (Coulomb) collisions, $\nu = \nu_{\mathrm{eff}} \approx \nu_{en} + \nu_{ei}$ (Section 7.1); the same quantity enters all subsequent formulas. Including collisions,

$$\ddot{z} + \nu\dot{z} + N_d\omega_p^2 z = \frac{eE_{\mathrm{eff}}}{m}e^{-i\Omega t}, \qquad z_0 = \frac{eE_{\mathrm{eff}}/m}{\sqrt{\left(N_d\omega_p^2 - \Omega^2\right)^2 + \nu^2\Omega^2}}, \qquad \tan\psi = -\frac{\nu\Omega}{N_d\omega_p^2 - \Omega^2}. \qquad (6)$$

Here the steady state is written as $z = z_0\cos(\Omega t + \psi)$ for a force $\propto \cos\Omega t$, as in [1]; $\psi \in (-\pi, 0)$, i.e. the displacement lags the force (for this convention the sign of $\tan\psi$ in Eq. (7) of [1] should be reversed; its limit, Eq. (10) of [1], $\tan\psi \approx \nu/\Omega$, is correct).

With the dipole moment $p_d = -eN_e z$, $N_e = nV$, and the dipole power $\langle\Pi\rangle = \Omega^4 p_{d0}^2/(12\pi\varepsilon_0 c^3)$ [25] ($p_{d0}$ is the amplitude of $p_d$),

$$\langle\Pi\rangle = \frac{\mathcal{I}_i V^2 \omega_p^4 \Omega^4}{6\pi c^4\left[\left(N_d\omega_p^2 - \Omega^2\right)^2 + \nu^2\Omega^2\right]} \propto N_e^2, \qquad (7)$$

which reduces to Eq. (8) of [1] for $N_d = 1$ and to Eq. (10) of [1] for $N_d = 0$. The intensity at a distance $R$ and an angle $\theta$ to the dipole axis is $\mathcal{I}_{\mathrm{rad}} = 3\langle\Pi\rangle\sin^2\theta/(8\pi R^2)$ [25].

## 3.2. Verification of the numerical example of [1]

For $a = 100$ μm, $L = 1$ mm ($V = 3.14 \times 10^{-11}$ $m^3$), $n = 10^{23}$ $m^{-3}$, $\mathcal{I}_{1,2} = 10^{12}$ $W/m^2$ and 10 GHz we obtain $\langle\Pi\rangle = 1.66 \times 10^{-7}$ W for $\nu = 0$, $N_d = 0$. The values $\mathcal{I}_{\mathrm{rad}}(1\,\mathrm{m}) = 1.28 \times 10^{-11}$ $W/m^2$ and $E_{0,\mathrm{rad}} = 9.8 \times 10^{-5}$ V/m quoted in [1] are reproduced for $\nu = 2.47 \times 10^{12}$ $s^{-1}$, which is not stated in [1]. This value is reasonable. Indeed, the BOLSIG+ calculation of Section 7 yields an electron–neutral collision frequency $\nu_{en} \approx 1.6 \times 10^{12}$ $s^{-1}$ for electrons heated by the same beams, and $\nu \approx 3.1 \times 10^{12}$ $s^{-1}$ when electron–ion collisions at $n_e = 10^{23}$ $m^{-3}$ are included. Even without taking the screening into account, the power received by a standard X-band (8–12 GHz) horn antenna with a gain of 20 dBi ($S_a \approx 7 \times 10^{-3}$ $m^2$) is $\approx -100$ dBm, which is comparable to the thermal noise in a 10-MHz band.

## 3.3. Depolarization screening

For a prolate spheroid with semi-axis ratio $s = (L/2)/a$ and eccentricity $\epsilon = (1 - 1/s^2)^{1/2}$ [24],

$$N_\parallel = \frac{1 - \epsilon^2}{\epsilon^3}(\mathrm{artanh}\epsilon - \epsilon) \approx \frac{\ln(2s) - 1}{s^2} \quad (s \gg 1). \qquad (8)$$

For the plasma of [1] ($s = 5$) we obtain $N_\parallel = 0.056$ and $N_\parallel\omega_p^2/(\nu\Omega) = 114$ for $\nu = 2.47 \times 10^{12}$ $s^{-1}$ (117 for $\nu = 2.4 \times 10^{12}$ $s^{-1}$). Therefore, the screening dominates, and the power is reduced by a factor of $1.3 \times 10^4$ relative to Eq. (10) of [1], to $\langle\Pi\rangle \approx 8 \times 10^{-15}$ W and $\mathcal{I}_{\mathrm{rad}}(1\,\mathrm{m}) \approx 10^{-15}$ $W/m^2$. In the screening-dominated regime the power no longer depends on the density,

$$\langle\Pi\rangle_{\mathrm{sat}} = \frac{\mathcal{I}_i V^2 \Omega^4}{6\pi c^4 N_d^2}, \qquad (9)$$

because the plasma behaves as a perfectly conducting ellipsoid whose polarizability is determined by its shape. Avoiding screening at $n = 10^{23}\ \mathrm{m}^{-3}$ would require $N_d < 5 \times 10^{-4}$, i.e. $s \gtrsim 90$ and $L \gtrsim 1.9$ cm $\sim \lambda_\Omega$, outside the point-dipole limit. Since $N_\parallel \omega_p^2/(\nu\Omega) \propto n$, the depolarization becomes important only at $n \gtrsim 10^{21}\ \mathrm{m}^{-3}$; the ratio equals unity at $n \approx (6\text{–}9) \times 10^{20}\ \mathrm{m}^{-3}$ for $\nu = (1.7\text{–}2.5) \times 10^{12}\ \mathrm{s}^{-1}$. For $n < 10^{20}\ \mathrm{m}^{-3}$ the ratio is below 0.2 and the depolarization changes the power by less than 2%, so that it can be neglected; this holds for the elongated plasma of [1], whereas for a spherical plasma ($N_\parallel = 1/3$) the bound is $\sim 10^{19}\ \mathrm{m}^{-3}$. This is done in the interpretation of radar REMPI measurements [13, 14], where the electron density is usually not high. This leads naturally to the problem of a long channel.

# 4. Long channel: luminal current wave and cancellation of the longitudinal field

## 4.1. Potentials of a traveling current wave

Let a channel of radius $a$ lie along $z \parallel \mathbf{q}$ and carry a current that follows the phase of the drive,

$$j_z = \frac{I}{\pi a^2}\Theta(a - \rho)\, e^{i(qz - \Omega t)}, \qquad \rho_{\mathrm{ch}} = \frac{q}{\Omega} j_z. \qquad (10)$$

Here $\rho$ is the distance from the channel axis (the problem is axisymmetric), $\Theta$ is the Heaviside function, and $\rho_{\mathrm{ch}}$ is the charge density given by continuity. In the Lorenz gauge, $\nabla \cdot \mathbf{A} + c^{-2}\,\partial_t \varphi = 0$, Maxwell’s equations reduce to wave equations for the potentials [25, §6.3]; for the time dependence $e^{-i\Omega t}$ they become the Helmholtz equations

$$\left(\nabla^2 + \frac{\Omega^2}{c^2}\right) A_z = -\mu_0 j_z, \qquad \left(\nabla^2 + \frac{\Omega^2}{c^2}\right) \varphi = -\frac{\rho_{\mathrm{ch}}}{\varepsilon_0}. \qquad (11)$$

By Eq. (10), $\rho_{\mathrm{ch}}/\varepsilon_0 = (q/\Omega)\, j_z/\varepsilon_0 = (c^2 q/\Omega)\, \mu_0 j_z$ (since $\mu_0 c^2 = 1/\varepsilon_0$), i.e. both sources have the same shape and differ only by a constant factor. The same factor therefore relates the solutions, and everywhere

$$\varphi = \frac{c^2 q}{\Omega} A_z, \qquad E_z = -\partial_z \varphi - \partial_t A_z = i\left(\Omega - \frac{c^2 q^2}{\Omega}\right) A_z = -i\frac{c^2 \kappa^2}{\Omega} A_z, \qquad \kappa^2 \equiv q^2 - \frac{\Omega^2}{c^2}. \qquad (12)$$

For $\kappa a \ll 1$ the cross-section-averaged potential is $\langle A_z \rangle = (\mu_0 I/2\pi) G$ with $G = K_0(\kappa a) + 1/4$; more generally, for a uniform cylinder, $G = 2[1 - 2I_1(x)K_1(x)]/x^2$, $x = \kappa a$.

**Physical meaning.** Denoting by $v_{\mathrm{ph}} = \Omega/q$ the phase velocity of the current wave, we have $E_z = i\Omega A_z\left(1 - c^2/v_{\mathrm{ph}}^2\right)$ and $\kappa^2 = q^2/\gamma^2$. A current wave with $v_{\mathrm{ph}} \approx c$ ($q \approx \Omega/c$, $\kappa \to 0$) is called luminal; slower and faster waves are called subluminal and superluminal. In air $c$ is replaced by $c/n_{\mathrm{MW}}$ (Section 4.4). The electrostatic field of the line charge $Q = I/v_{\mathrm{ph}}$ and the inductive field of the current are individually large (they contain $\ln(1/\kappa a)$) but cancel to order $1/\gamma^2$. This is the same factor by which the longitudinal field of a relativistic charge is suppressed [25]. A charge–current distribution moving at $c$ has only $E_\rho = cB_\varphi$, as in a TEM wave on a thin wire (the Sommerfeld–Goubau wave [26]); these fields do not decelerate electrons along the channel. A point plasma oscillating in phase corresponds to $v_{\mathrm{ph}} \to \infty$, for which the inductive part is negligible and pure electrostatics (depolarization) remains.

## 4.2. Self-consistent current

The equation of motion with the longitudinal self-field $E_z$ of Eq. (12), i.e. the field produced by the current and the charge of the channel itself, is $-i\Omega v = a_0 - (e/m)E_z - \nu v$, where $a_0 = eE_{\mathrm{eff}}/m$ is the beat acceleration (Section 2). With the cross-section-averaged potential $\langle A_z \rangle = (\mu_0 I/2\pi) G$, the current $I = -en\pi a^2 v$ and Eq. (12), the self-field term is $(e/m)E_z = i\left(\omega_p^2/\Omega\right)\left(a^2\kappa^2 G/2\right) v$ (since $\mu_0 c^2 = 1/\varepsilon_0$), which gives

$$v = \frac{a_0}{\nu - i\Omega + i\Omega_{\text{sc}}^2/\Omega}, \qquad \Omega_{\text{sc}}^2 = \omega_p^2 N_{\text{eff}}, \qquad N_{\text{eff}} = \frac{a^2 \kappa^2 G}{2}. \qquad (13)$$

Here $\Omega_{\text{sc}}$ is the eigenfrequency of the electron oscillations against the self-field of the current wave, the analog of $\sqrt{N_d}\,\omega_p$ of a small plasma body (Section 3.1). The self-field suppresses the current when $\Omega_{\text{sc}}^2/\Omega \gg \max(\nu, \Omega)$, i.e. $N_{\text{eff}}\omega_p^2/(\nu\Omega) \gg 1$ for $\Omega \ll \nu$ (last column of Table 1).

With $\Delta = q/k_0 - 1$, where $k_0 = n_{\text{MW}}\Omega/c \approx \Omega/c$ is the microwave wavenumber in air, $\kappa^2 \approx 2\Delta k_0^2$ (in air the vacuum wavenumber $\Omega/c$ in Eq. (12) is replaced by $k_0$, so that $\kappa^2 = q^2 - k_0^2$). The mismatch $\Delta$ is governed by the difference between the optical group index and the microwave index of air (both $\approx 3 \times 10^{-4}$); a filled plasma channel itself gives no appreciable contribution (Section 5.6). Under ground-level conditions $|\Delta| \lesssim 1.5 \times 10^{-4}$, with the sign set mainly by humidity (Section 5.6); the larger values in Table 1 illustrate the trend.

| $\Delta$ | $\kappa$, $\text{m}^{-1}$ | $N_{\text{eff}}$ | $N_{\text{eff}}\omega_p^2/(\nu\Omega)$ |
| --- | --- | --- | --- |
| $10^{-4}$ | 3.0 | $3.7 \times 10^{-7}$ | $8 \times 10^{-4}$ |
| $10^{-3}$ | 9.4 | $3.2 \times 10^{-6}$ | $7 \times 10^{-3}$ |
| $5 \times 10^{-3}$ | 21 | $1.4 \times 10^{-5}$ | 0.03 |
| point plasma of [1] | – | 0.056 | 114 |

Table 1. Effective depolarization factor of a long channel compared with the point plasma of [1].

The current is therefore unscreened and independent of $L$:

$$I_0 = en\pi a^2 \frac{a_0}{\sqrt{\nu^2 + \Omega^2}} \approx 16\ \mu\text{A} \qquad (\mathcal{I}_1 = \mathcal{I}_2 = 10^{12}\ \text{W/m}^2,\ n = 10^{23}\ \text{m}^{-3}). \qquad (14)$$

Here $\nu = 2.4 \times 10^{12}\ \text{s}^{-1}$. With $\nu = 3.1 \times 10^{12}\ \text{s}^{-1}$ from the BOLSIG+ calculation (Section 7; electron–ion collisions at $n_e = 10^{23}\ \text{m}^{-3}$), $I_0 \approx 13$ μA and the powers of Section 5 are lower by a factor of $\approx 1.7$; at lower densities ($10^{21}$–$10^{22}\ \text{m}^{-3}$) $\nu \approx 1.5$–$1.8 \times 10^{12}\ \text{s}^{-1}$. For uniformity Section 5 keeps $I_0 = 16$ μA, while Sections 6–10 use $\nu$ from BOLSIG+.

## 4.3. Microscopic picture: how electrons follow a luminal drive

A phase velocity close to $c$ does not require the electrons to move fast. Each electron feels only the local force $F_z \propto q_z \sin(\Omega t - q_z z)$, i.e. a force oscillating at $\Omega$ (period 100 ps at 10 GHz). The phase delay between neighboring points, $\Delta t = \Delta z/c$, is a property of the drive pattern, not of the particles. The electron response times are much shorter than $1/\Omega$: $1/\nu \approx 0.4$ ps and $1/\omega_p \approx 0.06$ ps at $n = 10^{23}\ \text{m}^{-3}$. At every point the oscillation is therefore quasi-stationary, with velocity amplitude $v = a_0/\sqrt{\nu^2 + \Omega^2} \approx 3$ cm/s and displacement $v/\Omega \approx 5 \times 10^{-13}$ m for $E_{\text{eff}} = 0.44$ V/m. The electrons are not carried along with the beat pattern; the luminal (or even superluminal, Section 5.5) phase velocity is that of the collective oscillation, as in a “stadium wave”.

The resulting current is an alternating conduction current at the difference frequency,

$$j_z(z, t) = \sigma(\Omega)\, E_{\text{eff}}\, e^{i(q_z z - \Omega t)}, \qquad \sigma(\Omega) = \frac{e^2 n_e}{m(\nu - i\Omega)}, \qquad (15)$$

coherent over the whole overlap length and with the phase velocity of the drive. At 10 GHz ($\Omega \ll \nu$) it is practically purely resistive and in phase with the force: the ponderomotive force acts as an effective field in which the electrons drift, losing their momentum in collisions. In the THz range ($\Omega \sim \nu$) an inertial part appears. The amplitude $I_0$ follows $n_e(t)$ and the envelope of the $CO_2$ laser pulse, which sets the spectral width (Section 8).

The current is not a polarization current with a restoring force. It is accompanied by an oscillating charge density $\rho_{\text{ch}} = (q_z/\Omega) j_z$ (continuity), i.e. a polarization wave. In a short object the field of these charges would return the electrons (depolarization, $\sqrt{N_d}\,\omega_p \gg \Omega$) and suppress the current by $\sim 10^2$ and the power by $\sim 10^4$ (Section 3.3). In a long channel with $q_z \approx \Omega/c$ the Coulomb field of these charges is almost exactly cancelled by the inductive field $-\partial A_z/\partial t$ (Section 4.1), and the current is limited only by friction and not by the plasma frequency.

Three other motions are present but do not contribute to the coherent emission at $\Omega$:

- *Quiver motion at the laser frequency* $\omega \approx 1.8 \times 10^{14}$ s$^{-1}$. Each electron oscillates along the polarization direction $y$ with the velocity amplitude $eE/(m\omega) \approx 3 \times 10^4$ m/s and the displacement $\approx 0.15$ nm (for $\mathcal{I}_1 = \mathcal{I}_2 = 10^{12}$ W/m$^2$, where $E \approx 2.7 \times 10^7$ V/m is the field amplitude of one beam); this motion only scatters the $CO_2$ laser light. The beat force is its second-order consequence: the displaced electron samples the field at a slightly different point, and the magnetic force acts on the quiver velocity. Averaged over the optical period, these two effects give a force $\propto E_1 E_2$ at $\Omega$ along $\mathbf{q} = \mathbf{k}_2 - \mathbf{k}_1$, $\sim 10^8$ times weaker than $eE$ but coherent along the channel.
- *Transverse component of the beat force.* Since $q_x \approx k\alpha$ exceeds $q_z \approx \Omega/c$ (by a factor of $\approx 8$ at 10 GHz and $\alpha = 3$ mrad), this component is even larger than the longitudinal one. However, it is uniform across the thin channel ($a \ll \lambda/\alpha$) and only shifts the electrons toward the side surface. The field of the resulting surface charges suppresses the transverse response by $\sim \left(\omega_p^2/2\right)/(\nu\Omega) \sim 10^3$.
- *Non-oscillating ponderomotive force* $\propto \nabla(\mathcal{I}_1 + \mathcal{I}_2)$. It is mainly radial and slowly expels electrons from the axis; it is balanced by the ambipolar field. It produces no longitudinal DC current, only weak static charges at the ends of the overlap region, where the envelope varies along $z$.

## 4.4. End regions, coherence length and skin effect

At the channel ends the current must vanish, and uncompensated end charges screen a region of length $\ell_{\text{end}}$ given by $N_\parallel(\ell_{\text{end}}/2a)\,\omega_p^2 \simeq \nu\Omega$, i.e. $\ell_{\text{end}} \approx 1.9$ cm ($\approx 190a$); the channel must satisfy $L \gg \ell_{\text{end}}$. The phase mismatch accumulates over the coherence length $L_c = \lambda_\Omega/(2|\Delta|) \approx 150$ m for $|\Delta| = 10^{-4}$. In humid air the microwave index exceeds the optical group index, the drive becomes superluminal, and a Cherenkov cone appears, but only for $L \gtrsim L_c$, i.e. 100–600 m at 10 GHz (Section 5.6). The conductivity $\sigma \approx \varepsilon_0\omega_p^2/\nu \approx 1.2 \times 10^3$ S/m corresponds to a skin depth $\delta_s \approx 150$ µm $> a$ at 10 GHz, and the uniform-current approximation is acceptable. Since $\sigma \propto n/\nu$, the frequency at which $\delta_s = a$ depends on the density: $\approx 25$ GHz at $10^{23}$ m$^{-3}$ ($\delta_s \approx 50$ µm at 100 GHz), $\approx 150$ GHz at $10^{22}$ m$^{-3}$ and $\gtrsim 400$ GHz at $n \lesssim 3 \times 10^{21}$ m$^{-3}$, the densities at which most of the energy is emitted when refraction is included (Section 6.3).

# 5. Radiation of the channel

## 5.1. General expression

For a line current $I(z)e^{-i\Omega t}$ the far field and the angular distribution of the power are [25, 27]

$$E_\theta = -\frac{ik_0 Z_0 \sin\theta}{4\pi R}\,e^{ik_0 R}F(\theta), \qquad F(\theta) = \int I(z)e^{-ik_0 z\cos\theta}\,dz, \qquad \frac{dP}{d\Omega_s} = \frac{Z_0 k_0^2 \sin^2\theta\,|F(\theta)|^2}{32\pi^2}, \qquad (16)$$

where $Z_0 = 1/(\varepsilon_0 c) = 377\ \Omega$ is the impedance of free space and $\theta$ is measured from the channel axis. The same antenna description, applied in the time domain, explains the bandwidth of the broadband secondary emission of femtosecond filaments [11]; here it is applied to a narrow-band current at a single frequency.

## 5.2. Sharp-ended channel

In the examples below the long channel has $L = 30$ cm. This length is of the order of the overlap length of the beams, $\ell = \sqrt{2}\,r_L/\alpha = 14$–$47$ cm for $r_L = 1$ mm and $\alpha = 3$–$10$ mrad (Section 5.4); the parts of a longer channel outside the overlap would receive no drive. As shown in Section 6.3, with refraction a channel of a few centimeters is sufficient.

For $I(z) = I_0 e^{iqz}$ on $[0, L]$ with $q = k_0$,

$$\frac{dP}{d\Omega_s} = \frac{Z_0 I_0^2}{8\pi^2} \frac{\sin^2\theta \sin^2[k_0 L(1 - \cos\theta)/2]}{(1 - \cos\theta)^2}, \qquad \theta_{\max} \approx \sqrt{0.742\,\lambda_\Omega/L}, \qquad (17)$$

$$P = \frac{Z_0 I_0^2}{4\pi} \left[\ln(2k_0 L) + \gamma_E - 1 - \mathrm{Ci}(2k_0 L) + \frac{\sin 2k_0 L}{2k_0 L}\right] \overset{k_0 L \gg 1}{\rightarrow} \frac{Z_0 I_0^2}{4\pi} [\ln(2k_0 L) - 0.42]. \qquad (18)$$

For $L \ll \lambda_\Omega$ this reduces to the Hertzian dipole, $P = 40\pi^2 (L/\lambda_\Omega)^2 I_0^2$, which for $L = 1$ mm and $I_0 = 15.7$ µA ($\nu = 2.47 \times 10^{12}$ $s^{-1}$, Section 3.2) amounts to $1.08 \times 10^{-10}$ W, identical to Eq. (10) of [1] ($1.12 \times 10^{-10}$ W for $I_0 = 16$ µA). Eqs. (17) and (18) are derived in Appendix D. The angle $\theta_{\max}$ in Eq. (17) follows from its small-angle form at $k_0 L \gg 1$: with $x = k_0 L\theta^2/4$ the pattern becomes proportional to $k_0 L \sin^2 x/x$, whose maximum is at $\tan x = 2x$, i.e. $x \approx 1.166$ and $\theta_{\max}^2 = 4x/k_0 L \approx 0.742\,\lambda_\Omega/L$. The sharp ends produce side lobes with spacing $\sim \lambda_\Omega/L$. A real end is never sharp. If the current rises or falls over a length $\delta$, the contribution of each end is multiplied by $\approx \exp(-\delta k^2 \delta^2/4)$, where $\delta k = k_0(1 - \cos\theta)$, so the end may be regarded as sharp at an angle $\theta$ if $\delta \ll 1/\delta k$. In the main lobe $\delta k \approx 2.3/L$ at any frequency, and $\delta \ll L/2$ is sufficient; the main lobe of Eq. (17) is therefore robust. At large angles $\delta k \approx k_0$, and $\delta \ll \lambda_\Omega/2\pi$ is required (5 mm at 10 GHz, 0.16 mm at 300 GHz); in practice the far side lobes are suppressed, the more so the higher the frequency. The opposite limit, $\delta \sim L$, is the Gaussian envelope of Section 5.3. The sharp channel is thus a limiting model and not a requirement of the scheme. In a dense channel the profile of the current is set not by the plasma boundaries but by the physics of the channel itself: near the entrance the current rises over 2–4 mm because of the screening of the uncompensated end charge, and further on it decays smoothly as refraction removes the $CO_2$ laser light (Section 6.3). The main results of Sections 6–10 therefore do not depend on the shape of the ends.

## 5.3. Gaussian envelope

For $I(z) = I_0 e^{-z^2/\ell^2} e^{iqz}$, $q = k_0$:

$$\frac{dP}{d\Omega_s} = \frac{Z_0 k_0^2 I_0^2 \ell^2}{32\pi} \sin^2\theta \, e^{-k_0^2 \ell^2 (1 - \cos\theta)^2/2}, \qquad \theta_p = \sqrt{\frac{2}{k_0 \ell}}, \qquad \left(\frac{dP}{d\Omega_s}\right)_{\max} = \frac{Z_0 I_0^2 k_0 \ell}{16\pi e^{1/2}}, \qquad P = \frac{Z_0 I_0^2}{8}. \qquad (19)$$

Thus, for a luminal current only the inhomogeneities of the envelope radiate: a sharp cut-off adds a factor $(2/\pi)[\ln(2k_0 L) - 0.42]$ ($\approx 2.8$ for $L = 30$ cm), whereas a smooth envelope produces a clean cone without side lobes, with total power independent of length and peak intensity proportional to length. This is close to the transition–Cherenkov emission of filaments [6]; however, here the source is narrow-band and tunable. Figure 3 compares the radiation patterns of the point dipole of [1], of the sharp-ended channel and of the Gaussian envelope at 10–300 GHz.

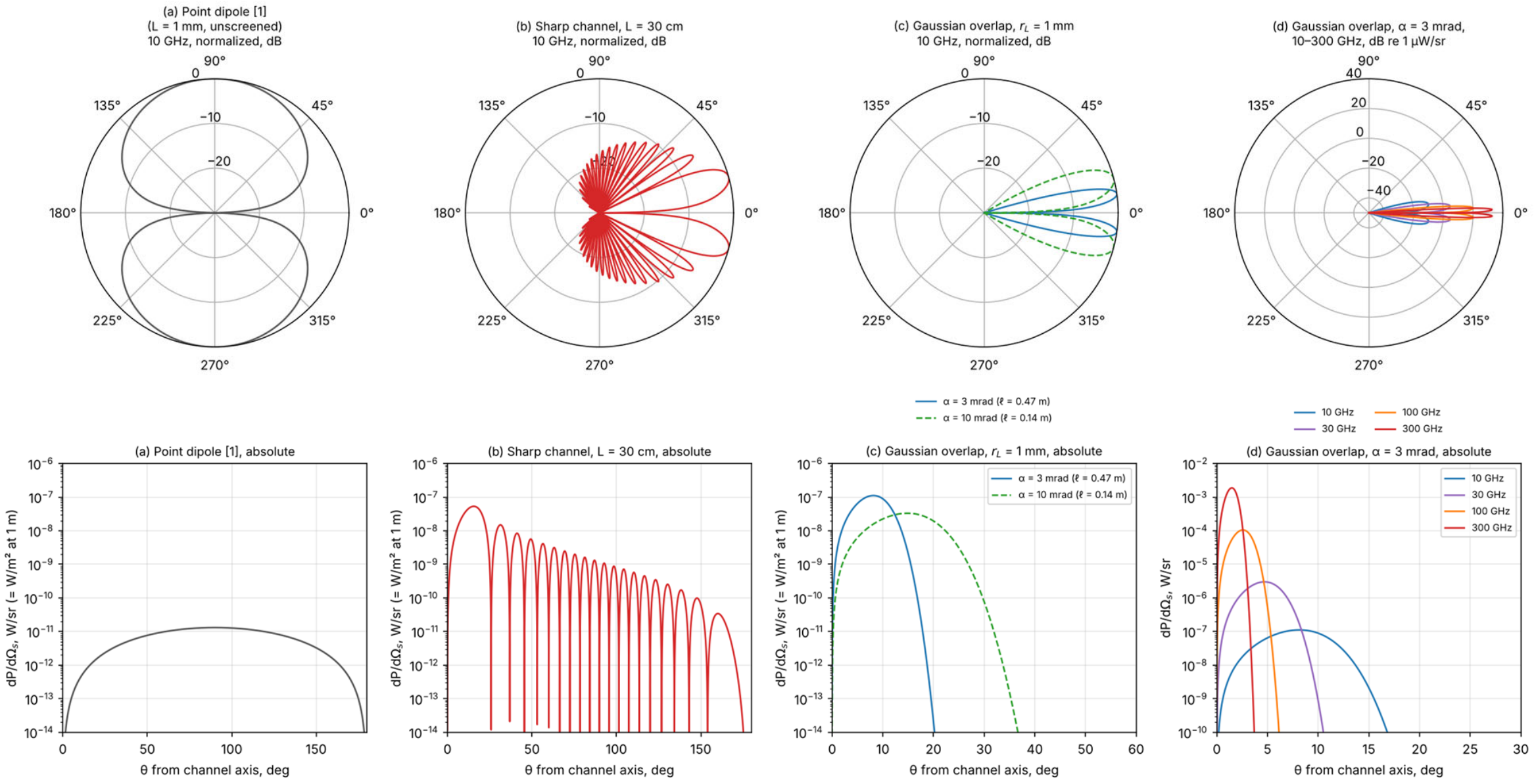

Figure 3. Radiation patterns, each case in its own panel; the channel and beam axis is horizontal ($\theta = 0$). Top row: polar patterns; bottom row: the same in absolute units (W/sr). (a) Point dipole of [1] ($L = 1$ mm, unscreened), 10 GHz. (b) Sharp channel, $L = 30$ cm, 10 GHz. (c) Gaussian overlap, $r_L = 1$ mm, $\alpha = 3$ and 10 mrad, 10 GHz. (d) Gaussian overlap, $r_L = 1$ mm, $\alpha = 3$ mrad, at 10–300 GHz (dB relative to 1 μW/sr in the polar plot). In (a)–(c) the polar patterns are normalized to their maxima. Values before the refraction correction of Section 6.

## 5.4. Overlap length and crossing angle

Let beams of radius $r_L$, both linearly polarized along $y$ (perpendicular to the crossing plane $xz$), propagate at angles $\pm\alpha/2$ to $z$, with the channel along the bisector:

$$q_z = (k_2 - k_1)\cos\alpha/2 \approx \frac{\Omega}{c}, \qquad q_x = (k_1 + k_2)\sin\alpha/2 \approx k_1\alpha, \qquad \sqrt{\mathcal{I}_1\mathcal{I}_2} \propto e^{-z^2\alpha^2/2r_L^2} \;\Rightarrow\; \ell = \frac{\sqrt{2}\,r_L}{\alpha}. \tag{20}$$

The longitudinal drive ($\propto q_z$) is independent of $\alpha$; the transverse force component is strongly screened ($N_\perp = 1/2$). The angle is bounded from below approximately by the beam divergence $\lambda/(\pi r_L)$ (3.4 mrad for $r_L = 1$ mm; for smaller $\alpha$ the length is limited by $2z_R = 2\pi r_L^2/\lambda \approx 0.6$ m, so that $\alpha = 3$ mrad with $\ell = 0.47$ m is still acceptable) and from above by the transverse phase across the channel, $k_1\alpha a \lesssim 1$, i.e. $\alpha \lesssim \lambda/(2\pi a) \approx 17$ mrad for $a = 100$ μm (otherwise the drive is averaged with the factor $2J_1(u)/u$, $u = k_1\alpha a$, where $J_1$ is the Bessel function). Taking $|\mathbf{q}|$ as the longitudinal wavenumber would give an incorrect tolerance of $\sim 0.1$ mrad.

| Configuration | Length | $P$, W | $\theta_{\max}$ | Peak $dP/d\Omega_s$, W/sr |
| --- | --- | --- | --- | --- |
| point plasma [1], unscreened | 1 mm | $1.1 \times 10^{-10}$ | 90° | $1.3 \times 10^{-11}$ |
| point plasma [1], screened | 1 mm | $8 \times 10^{-15}$ | 90° | $1 \times 10^{-15}$ |
| sharp channel | 10 cm | $2.5 \times 10^{-8}$ | 27° | $1.8 \times 10^{-8}$ |
| sharp channel | 30 cm | $3.4 \times 10^{-8}$ | 15.6° | $5.5 \times 10^{-8}$ |
| sharp channel | 1 m | $4.3 \times 10^{-8}$ | 8.5° | $1.8 \times 10^{-7}$ |
| Gaussian, $r_L = 1$ mm, $\alpha = 3$ mrad | $\ell = 0.47$ m | $1.2 \times 10^{-8}$ | 8.2° | $1.1 \times 10^{-7}$ |
| Gaussian, $r_L = 1$ mm, $\alpha = 10$ mrad | $\ell = 0.14$ m | $1.2 \times 10^{-8}$ | 14.9° | $3.4 \times 10^{-8}$ |
| Gaussian, $r_L = 2$ mm, $\alpha = 3$ mrad | $\ell = 0.94$ m | $1.2 \times 10^{-8}$ | 5.8° | $2.3 \times 10^{-7}$ |

Table 2. Radiation of channels at 10 GHz with $I_0 = 16$ μA, before the refraction correction of Section 6 (initial values, before recombination).

## 5.5. Phase velocity of the beat pattern

The overlap region itself is stationary. The moving object is the beat pattern, i.e. the intensity modulation $\mathcal{I}_1 + \mathcal{I}_2 + 2\sqrt{\mathcal{I}_1 \mathcal{I}_2}\cos(\Omega t - \mathbf{q} \cdot \mathbf{r})$, which is the envelope of the total optical field and travels with the group velocity:

$$q = k(\omega_2) - k(\omega_1) \approx \frac{dk}{d\omega}\Omega = \frac{\Omega}{v_g}, \qquad v_z = \frac{\Omega}{q_z} = \frac{v_g}{\cos(\alpha/2)} \approx \frac{c}{n_{\mathrm{MW}}}\left(1 - \Delta + \frac{\alpha^2}{8}\right). \qquad (21)$$

Here $v_z$ is compared with the phase velocity of the microwaves in air, $c/n_{\mathrm{MW}}$, and $\Delta \approx n_g - n_{\mathrm{MW}}$ as in Section 4.2.

More generally, the grating moves along $\mathbf{q}$ with $v_q = \Omega/|\mathbf{q}|$, where $|\mathbf{q}|^2 \approx (\Omega/c)^2 + 4k_1k_2\sin^2(\alpha/2)$, and along an arbitrary direction $\mathbf{n}$ the phase moves with $\Omega/(\mathbf{q} \cdot \mathbf{n}) \geq v_q$. For counter-propagating beams $v_q = \Omega/(k_1 + k_2) \ll c$: these are the moving optical lattices of coherent Rayleigh–Brillouin scattering (CRBS) [28, 29], whose velocity can be tuned from zero (standing wave) to the sound speed ($\Omega = 2kc_s$) and beyond. The same beat pattern of crossed beams is simultaneously luminal along the bisector and slow across it, $v_x = \Omega/\big(2k\sin(\alpha/2)\big)$. A channel along a slow grating realizes classical optical mixing [12]: a density wave is excited that scatters light but hardly radiates at $\Omega$, because the self-field is not compensated ($\kappa \approx q \sim 2k$, $\kappa a \gg 1$) and a slow current wave produces an evanescent field. Therefore, co-propagating (or slightly inclined) beams and a channel along the bisector are required.

**Why the counter-propagating (CRBS) geometry does not radiate at $\Omega$.** Note first that the lattice is formed by the same difference-frequency term $\propto e^{i[(\mathbf{k}_2-\mathbf{k}_1)\cdot\mathbf{r}-\Omega t]}$; for counter-propagating beams $|\mathbf{k}_2 - \mathbf{k}_1| \approx k_1 + k_2$, whereas the sum-frequency term $\propto e^{i[(\mathbf{k}_1+\mathbf{k}_2)\cdot\mathbf{r}-(\omega_1+\omega_2)t]}$ oscillates at the optical second harmonic and drops out of the period-averaged ponderomotive force. Three effects suppress the microwave emission of a plasma driven by such a lattice. (i) No phase matching: the far field is proportional to $\int g(z)e^{i(q-k_0\cos\theta)z}dz$ with $q/k_0 \approx 2\omega/\Omega \approx 6 \times 10^3$ at 10 GHz, so $q - k_0\cos\theta$ vanishes in no direction, contributions along the channel cancel, and only the ends radiate, with a relative intensity of order $(k_0/q)^2 \sim 10^{-7}$–$10^{-8}$; the field of the current wave is evanescent and decays from the channel as $e^{-\kappa\rho}$ with $\kappa \approx q$, i.e. within $\sim 1$ μm. (ii) Screening: the charge density of the current wave, $\rho_{ch} = (q/\Omega)j_z$, Eq. (10), is not compensated by the current as in the luminal regime ($\kappa \to 0$), and for $\omega_p \gg \Omega$ the plasma suppresses the driven current by a factor of order $\Omega(\nu^2 + \Omega^2)^{1/2}/\omega_p^2 \approx \nu\Omega/\omega_p^2$ (cf. Table 1). (iii) Diffusive smearing: the electron mean free path, $v_{Te}/\nu \approx 0.1$ μm, is much shorter than the lattice period $\pi/k \approx 5.3$ μm, so the electron motion across the lattice is diffusive; the diffusion time over the lattice wavelength, $1/(q^2D_e) \approx 20$–$30$ ps with $D_e \approx 0.02$–$0.04$ $\mathrm{m}^2$/s (BOLSIG+, Section 7.1), is shorter than the beat period of 100 ps, so the density response is smeared out by diffusion and the coherent response is damped. CRBS itself works because what is detected is not emission at $\Omega$ but a probe light wave Bragg-scattered by the density lattice, for which the Bragg condition provides phase matching; the lattice is the acoustic response of the gas (or ion-acoustic response of a plasma) with $\Omega \approx qc_s$.

**Superluminal regime.** For $\Delta > 0$ the drive along the bisector becomes superluminal at $\alpha \gtrsim \sqrt{8\Delta}$ ($\approx 1.6°$ for $\Delta = 10^{-4}$); in humid air, where $\Delta < 0$ (Section 5.6), it is superluminal at any $\alpha$, and the channel emits Cherenkov radiation with power proportional to length,

$$\sin^2\theta_c \approx \frac{\alpha^2}{4} - 2\Delta, \qquad \frac{P}{L} = \frac{Z_0k_0I_0^2\sin^2\theta_c}{8}, \qquad (22)$$

i.e. $k_0L\sin^2\theta_c$ times the Gaussian-envelope result. For the present parameters there is no gain: at $\alpha \approx 50$ mrad, $\sin^2\theta_c \sim 4 \times 10^{-4}$, and even at 300 GHz with $L = 0.3$ m the factor is $\approx 0.8$; in addition, the transverse phase requires $a \lesssim 1/(k_1\alpha) \approx 34$ μm and $I_0 \propto a^2$ (Fig. 4c).

**Origin of the Cherenkov emission and the three regimes.** No electron moves faster than light: each oscillates in place with a velocity of centimeters per second (Section 4.3). What is superluminal is the phase of the excitation running along the channel, i.e. the source. The far field of $I(z,t) = I_0g(z)e^{i(q_zz-\Omega t)}$ is proportional to $F(\theta) = \int g(z)e^{i(q_z-k_0\cos\theta)z}dz$, so contributions of different channel elements add in phase at $k_0\cos\theta = q_z$, i.e. $\cos\theta_c = c/(n_{\mathrm{MW}}v_z)$, which exists only for $v_z > c/n_{\mathrm{MW}}$. This is the Vavilov–Cherenkov condition for a superluminal source [30]; the conical THz emission of femtosecond filaments, driven by the luminal ionization front, has the same origin [6, 7]. Two effects compete in Eq. (21): the dispersion of air makes the beat pattern subluminal ($-\Delta$), whereas the tilt of the beams lengthens the beat period along the bisector ($+\alpha^2/8$). Three regimes are possible:

- *Subluminal wave* ($v_z < c$, small $\alpha$): an infinite uniform channel does not radiate at all, and the field is bound to the channel like a Sommerfeld–Goubau surface wave [26]; only the ends and the inhomogeneities of the envelope $g(z)$ radiate.
- *Nearly luminal wave* ($|q_z - k_0| \ll 1/\ell$, the base case of this paper): the sign of $v_z - c$ is irrelevant; the cone angle is set by the overlap length, $\theta_p \approx \sqrt{2/k_0\ell}$, and $P = Z_0I_0^2/8$. This is the traveling-wave-antenna regime, close to the transition–Cherenkov emission of filaments.
- *Superluminal wave* ($\alpha^2/4 - 2\Delta \gg 1/(k_0\ell)$): genuine Cherenkov emission from every element of the channel, with power proportional to length, Eq. (22). For the present parameters it provides no gain, as shown above, and the nearly luminal geometry with a small crossing angle remains preferable.

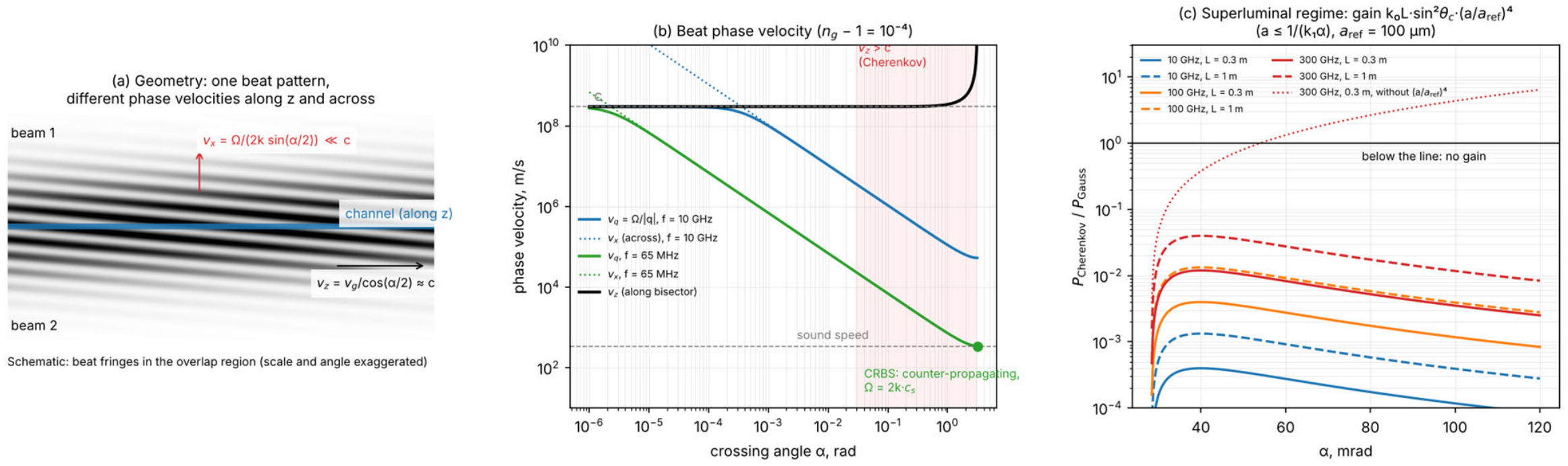

Figure 4. (a) Beat fringes in the beam-overlap region (schematic, angle and scale exaggerated): the same pattern moves at $\approx c$ along the channel and slowly across it. (b) Phase velocities versus the crossing angle ($\Delta = 10^{-4}$) for $f = 10$ GHz and 65 MHz; for counter-propagating beams the lattice moves at the sound speed (CRBS); $v_z$ exceeds $c$ in the shaded region. (c) Gain of the superluminal (Cherenkov) regime over the Gaussian envelope, including the channel-radius limitation $a \leq 1/(k_1\alpha)$ through the factor $(a/a_{\mathrm{ref}})^4$, where $a_{\mathrm{ref}} = 100$ μm is the reference channel radius; dotted: without this limitation.

**Tilt of the channel.** The phase velocity along the channel depends also on its orientation. A channel tilted to the bisector by a small angle $\beta_t$ in the crossing plane crosses the beat fringes (Fig. 5a), and the longitudinal wavenumber of the drive becomes $q_z + q_x\beta_t$, where $q_x \approx k\alpha$ and $\beta_t > 0$ corresponds to a tilt toward the transverse component of $\mathbf{q} = \mathbf{k}_2 - \mathbf{k}_1$. Then $(v_z - c)/c \approx -(\omega\alpha/\Omega)\beta_t$, i.e. 0.85% per milliradian at 10 GHz and $\alpha = 3$ mrad. This change is of first order in $\alpha$ and contains the ratio of the optical and microwave frequencies, so it is much larger than the change $\alpha^2/8$ produced by the crossing angle itself. The nearly luminal regime requires $|q_x\beta_t|\ell_r \lesssim 1$, where $\ell_r$ is the length over which the current radiates. For the Gaussian overlap $\ell_r = \ell$, and $|\beta_t| \lesssim \beta_{t,c} = 1/(k\alpha\ell) = \lambda/(2\sqrt{2}\pi r_L) \approx 1.2$ mrad for $r_L = 1$ mm, independently of $\alpha$ and of the frequency. For a channel shorter than the overlap length $\ell_r = L$, and $\beta_{t,c} = 1/(k\alpha L) \approx 1.9$ mrad for $L = 30$ cm and $\alpha = 3$ mrad. A dense channel radiates only from its first centimeters (Section 6.3), and for it $\beta_{t,c} \gtrsim 20$ mrad.

A calculation for a 30-cm channel in Gaussian beams with $r_L = 1$ mm crossing at $\alpha = 3$ mrad (static plasma, three-dimensional refraction, $\mathcal{I}_1 + \mathcal{I}_2 = 2 \times 10^{12}$ W/m$^2$) shows that the effect is asymmetric (Fig. 5b). For $\beta_t > 0$ the drive becomes subluminal and the power decreases; for $\beta_t < 0$ it becomes superluminal, the channel emits Cherenkov radiation into the cone $\cos\theta_c = (q_z + q_x\beta_t)/k_0$, and the power grows. At 10 GHz and $10^{21}$ m$^{-3}$ a tilt of $\pm 0.5$ mrad changes the power by $-7\%$ and $+8\%$, a tilt of $\pm 1$ mrad by $-14\%$ and $+16\%$, and a tilt of $-3$ mrad increases it by a factor of 1.55. At $3 \times 10^{21}$ m$^{-3}$ this factor is 1.33, and at $10^{22}$ m$^{-3}$, in accordance with the estimate of $\beta_{t,c}$ for a dense channel, the effect does not exceed 11%. At 100 GHz it is about half as large.

The asymmetry is due to the phase matching of the emission along the channel, not to a change of the current. The far field is proportional to the form factor $F(\theta) = \int g(z)\exp[i(q_z + q_x\beta_t - k_0\cos\theta)z]\,dz$. For a superluminal tilt ($q_z + q_x\beta_t < k_0$) there is an angle, $\cos\theta_c = (q_z + q_x\beta_t)/k_0$, at which the phase is constant along the whole channel; the contributions of all elements add coherently, and the power grows in proportion to the length, Eq. (22). The gain, of the order of $k_0 L\sin^2\theta_c$ ($\approx 3$ at $-3$ mrad and 10 GHz), is limited by the overlap envelope $g(z)$ and by refraction. It is therefore larger at $10^{21}$ $m^{-3}$, where the current flows along the whole channel, and small at $10^{22}$ $m^{-3}$, where only the first centimeters radiate. For the nearly luminal wave the phase is constant along the channel only at $\theta \to 0$, where the emission vanishes. At the angle of the lobe, $\theta_p \approx (2/k_0\ell)^{1/2}$, the phase $k_0(1 - \cos\theta)z$ changes by about unity over the overlap length, so that a longer overlap only narrows the lobe and the power does not grow, $P = Z_0 I_0^2/8$. For a subluminal tilt ($q_z + q_x\beta_t > k_0$) the phase $(q_z + q_x\beta_t - k_0\cos\theta)z$ accumulates at all angles even faster, the contributions of different elements partly cancel, and mainly the ends and the inhomogeneities of the envelope radiate.

The screening of the current is practically unchanged by the tilt. The tilt shifts the longitudinal wavenumber of the drive by $q_x\beta_t$, so that $|\kappa| = |p^2 - k_0^2|^{1/2} \approx (2k_0 q_x|\beta_t|)^{1/2} \approx 47$ $m^{-1}$ and $|\kappa|a \approx 0.005$ at $|\beta_t| = 3$ mrad and 10 GHz, and the longitudinal self-field of the current wave remains almost compensated. A direct comparison confirms this. At $10^{21}$ $m^{-3}$ the self-consistent current differs from the free current, driven by the ponderomotive force alone, by 0.1–0.2% for all tilts, and the power calculated without screening shows the same asymmetry: 1.52 and 0.67 instead of 1.55 and 0.66 at $\beta_t = -3$ and $+3$ mrad. At $10^{22}$ $m^{-3}$ screening changes the effect by a few percent (1.11 with screening and 1.07 without at $-3$ mrad). Screening would become important only for a much larger mismatch, comparable with $k_0$ at $10^{21}$–$10^{22}$ $m^{-3}$, as for counter-propagating beams.

When the radiating length is fixed by the channel length, the effect grows with the crossing angle, since the phase mismatch over the channel is $k\alpha\beta_t L$: for $\alpha = 10$ mrad and $r_L = 3$ mm a tilt of $-3$ mrad increases the power by a factor of 1.9–3.6 at $10^{21}$–$3 \times 10^{21}$ $m^{-3}$ and 10–100 GHz. Unlike the superluminal regime obtained with a large crossing angle, Eq. (22), the tilt does not require a thinner channel, because the transverse phase $k\alpha a$ across the channel does not change. A tilt in the perpendicular plane does not change the drive phase, since $q_y = 0$. For the power to be reproducible to $\approx 10\%$ at low density, the channel has to be aligned with the bisector in the crossing plane to within $\approx 0.5$ mrad. A deliberate superluminal tilt is a further way to increase the power; its optimization with the plasma kinetics is left for further work.

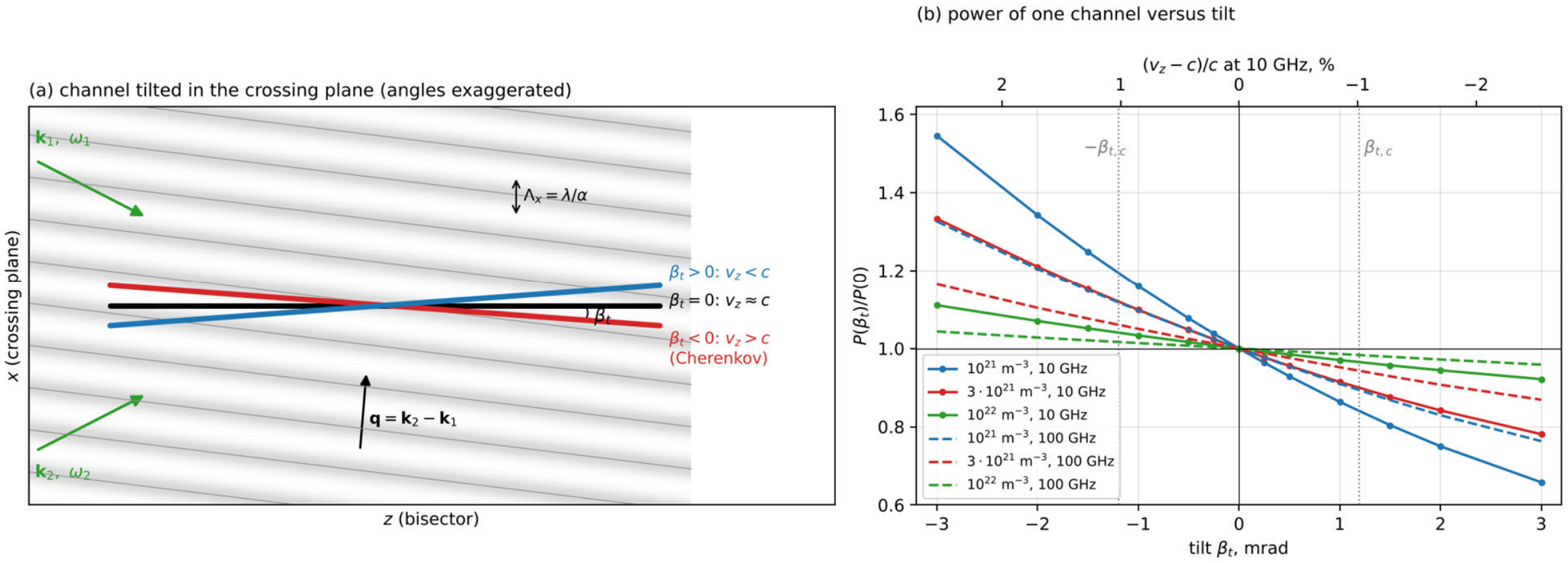

Figure 5. Tilt of the channel in the crossing plane. (a) Schematic, angles exaggerated: the beat fringes (lines of constant phase of the drive, gray) are nearly parallel to the bisector; along a channel on the bisector the drive is nearly luminal; $\beta_t > 0$ corresponds to a tilt toward the transverse component of $\mathbf{q}$; a channel tilted toward the direction of the fringes ($\beta_t < 0$) crosses them more slowly, and the drive along it is superluminal (Cherenkov emission); a channel tilted the other way ($\beta_t > 0$) sees a subluminal drive. (b) Power of one channel versus the tilt $\beta_t$: Gaussian beams with $r_L = 1$ mm crossing at $\alpha = 3$ mrad, $L = 30$ cm, $\mathcal{I}_1 + \mathcal{I}_2 = 2 \times 10^{12}$ $W/m^2$, static plasma with three-dimensional refraction; solid: 10 GHz, dashed: 100 GHz; dotted lines: $\pm\beta_{t,c} = \pm\lambda/(2\sqrt{2}\,\pi r_L)$, the estimate for the Gaussian overlap; top axis: relative change of the phase velocity at 10 GHz.

## 5.6. Velocity mismatch in the atmosphere

The mismatch that enters Eqs. (12)–(22) along the bisector is

$$\Delta_{\mathrm{eff}} = \Delta_{\mathrm{air}} + \Delta_{\mathrm{pl}} - \frac{\alpha^2}{8}, \qquad \Delta_{\mathrm{air}} = n_g(\lambda) - n_{\mathrm{MW}}, \qquad (23)$$

where $n_g$ is the group index of air at the $CO_2$ wavelength, $n_{\mathrm{MW}}$ the microwave phase index, $\Delta_{\mathrm{pl}}$ the contribution of the plasma to the group index of the beams, and $\alpha^2/8$ the lengthening of the beat period by the crossing angle (Eq. 21). We evaluated $n_g$ at 10.6 µm from the infrared model of Mathar [31] (line sums over the HITRAN database [32], fitted for 7.5–14.1 µm, including water vapor), and $n_{\mathrm{MW}}$ from the microwave refractivity $N_{\mathrm{MW}} = (n_{\mathrm{MW}} - 1) \times 10^6 = 77.6\,(p_g + 4810 p_w/T)/T$, where $p_g$ is the total gas pressure and $p_w$ the partial pressure of water vapor (both in hPa) and $T$ is in K [33]. The results for sea-level pressure are given in Table 3.

| Conditions ($p_g = 1013$ hPa unless stated) | $p_w$, hPa | $n_g - 1$ (10.6 µm) | $n_{\mathrm{MW}} - 1$ | $\Delta_{\mathrm{air}}$ |
| --- | --- | --- | --- | --- |
| dry, 15 °C | 0 | $2.727 \times 10^{-4}$ | $2.729 \times 10^{-4}$ | $-2 \times 10^{-7}$ |
| dry, 15 °C, $p_g = 850$ hPa | 0 | $2.288 \times 10^{-4}$ | $2.289 \times 10^{-4}$ | $-1 \times 10^{-7}$ |
| 0 °C, 80% RH | 4.9 | $2.878 \times 10^{-4}$ | $3.123 \times 10^{-4}$ | $-2.5 \times 10^{-5}$ |
| 15 °C, 50% RH | 8.5 | $2.731 \times 10^{-4}$ | $3.112 \times 10^{-4}$ | $-3.8 \times 10^{-5}$ |
| 20 °C, 50% RH | 11.7 | $2.686 \times 10^{-4}$ | $3.190 \times 10^{-4}$ | $-5.0 \times 10^{-5}$ |
| 25 °C, 70% RH | 22.2 | $2.645 \times 10^{-4}$ | $3.568 \times 10^{-4}$ | $-9.2 \times 10^{-5}$ |
| 30 °C, 80% RH | 33.9 | $2.605 \times 10^{-4}$ | $3.973 \times 10^{-4}$ | $-1.37 \times 10^{-4}$ |

Table 3. Group index of air at 10.6 µm, microwave index and their difference.

Three conclusions follow.

- *Dry air.* The optical and microwave refractivities are both due to the electronic polarizability and nearly coincide, $|\Delta_{\mathrm{air}}| \approx 2 \times 10^{-7}$; since both scale as $p_g/T$, this does not depend on altitude or temperature.
- *Water vapor sets the sign and magnitude.* The permanent dipole of $H_2O$ contributes to $n_{\mathrm{MW}}$ (the term $3.73 \times 10^5 p_w/T^2$ in $N_{\mathrm{MW}}$) but not at 10.6 µm: $\partial n_{\mathrm{MW}}/\partial p_w = 4.3 \times 10^{-6}$ $\mathrm{hPa}^{-1}$, whereas $\partial n_g/\partial p_w = 4 \times 10^{-8}$ $\mathrm{hPa}^{-1}$. This term arises from the orientational (Debye) polarization of the polar $H_2O$ molecules (dipole moment $d_w \approx 1.85$ D), whose polarizability $d_w^2/(3k_BT)$ gives the dependence $p_w/T^2$. At 10.6 µm (28 THz), above the rotational spectrum of $H_2O$, the molecules cannot follow the field, and only the much smaller electronic polarizability remains. Hence $\Delta_{\mathrm{air}} \approx -4.3 \times 10^{-6}\, p_w[\mathrm{hPa}] < 0$, from $-2.5 \times 10^{-5}$ to $-1.4 \times 10^{-4}$ for typical ground conditions. At 20 °C and 50% RH, $\partial \Delta_{\mathrm{air}}/\partial(\mathrm{RH}) = -1.0 \times 10^{-6}$ per %, $\partial \Delta_{\mathrm{air}}/\partial T = -2.8 \times 10^{-6}$ $\mathrm{K}^{-1}$ (through the saturation pressure), and the pressure dependence is negligible ($-9 \times 10^{-11}$ $\mathrm{hPa}^{-1}$). In humid air the drive is therefore slightly superluminal, $v_z > c/n_{\mathrm{MW}}$.
- *Dispersion is minor.* On the optical side, $n_g(9.4\ \mu\mathrm{m}) - n_g(10.6\ \mu\mathrm{m}) = 5 \times 10^{-7}$, and the second-order term $\Omega^2 k''/2$ in $q$ is negligible, so the choice of $CO_2$ lines changes $\Delta$ by less than $10^{-6}$. On the microwave side, the formula for $N$ is frequency-independent; the dispersive refractivity of the $O_2$ (50–70 and 118.75 GHz) and $H_2O$ (22.2 and 183.3 GHz) lines is of order $10^{-6}$ outside the absorption bands [34], small compared with the humidity term.

The plasma term is negligible for a filled channel. Weighting the plasma group index $1 + n/2n_c$ by the power of a beam with $r_L \gg a$ would give $(a/r_L)^2 n_0/n_c \approx 10^{-4}$ at $10^{23}$ $\mathrm{m}^{-3}$. However, in a channel uniform along $z$ the longitudinal wavenumber of each plane-wave component of the beams is conserved, the drive field at the electrons is the field of the external beams (cf. Eq. (25)), and the plasma produces only a bounded phase shift rather than a group delay accumulated along the channel. A paraxial calculation at two frequencies (the method of Section 6.2) confirms this: for $n_0 = 10^{21}$–$10^{23}$ $\mathrm{m}^{-3}$ the beat phase introduced by the plasma along a 30-cm channel remains below $10^{-3}$ rad for a frequency difference of 1% of $\omega$, i.e. $|\Delta_{\mathrm{pl}}| \lesssim 10^{-6}$. The situation is different in a plasma waveguide (Section 6.4), where the light propagates inside the plasma and $\Delta_{\mathrm{pl}}$ is of the order of $n_{\mathrm{core}}/2n_c$ plus the waveguide dispersion. The crossing angle contributes $-\alpha^2/8 = -1.1 \times 10^{-6}$ for 3 mrad and $-1.25 \times 10^{-5}$ for 10 mrad. Under ground-level conditions, therefore, $-1.5 \times 10^{-4} \lesssim \Delta_{\mathrm{eff}} \lesssim 0$ for a filled channel.

**Sensitivity.** Within this range the results depend on $\Delta_{\mathrm{eff}}$ only through the parameter $k_0\ell|\Delta_{\mathrm{eff}}|$ (or $k_0L|\Delta_{\mathrm{eff}}|$ for a sharp channel), which measures how far the drive is from the nearly luminal regime.

- *Screening* is unaffected: $|\kappa^2| = 2|\Delta_{\mathrm{eff}}|k_0^2$, and by Table 1 the reduction of the current is below 0.2% for $|\Delta_{\mathrm{eff}}| \leq 1.5 \times 10^{-4}$; for $\Delta_{\mathrm{eff}} < 0$ the same small term acquires a radiative phase.
- *Radiated power and pattern.* Relative to $\Delta_{\mathrm{eff}} = 0$, the values $\Delta_{\mathrm{eff}} = -1.5 \times 10^{-4}$ (humid air) and $+10^{-4}$ (e.g. a plasma waveguide with $n_{\mathrm{core}} \approx 2 \times 10^{21}$ $\mathrm{m}^{-3}$) change the total power of the Gaussian envelope ($\ell = 0.47$ m) by $+1.9\%/{-1.2\%}$ at 10 GHz, $+20\%/{-12\%}$ at 100 GHz and $+65\%/{-33\%}$ at 300 GHz, and the peak $dP/d\Omega_s$ by $+1.5\%/{-1.0\%}$, $+15\%/{-10\%}$ and $+49\%/{-27\%}$. The cone angle changes from 8.16° to 8.19°/8.14° at 10 GHz and from 1.49° to 1.66°/1.38° at 300 GHz. For the sharp 30-cm channel the power changes by $+0.3\%/{-0.2\%}$, $+2.2\%/{-1.5\%}$ and $+6\%/{-4\%}$ at 10, 100 and 300 GHz.
- *Coherence length.* $L_c = \lambda_\Omega/(2|\Delta_{\mathrm{eff}}|)$ is 100–600 m at 10 GHz and 3–20 m at 300 GHz for the humid conditions of Table 3, much longer than the channel; a genuine Cherenkov cone (Section 5.5) would require $L \gtrsim L_c$.

The numerical calculations of Sections 4, 6 and 8 use $\Delta = +10^{-4}$. At 10 GHz the results change by less than 2% over the whole range of $\Delta_{\mathrm{eff}}$ above, so they hold for any ground-level humidity. At 100–300 GHz the nearly luminal formulas (Eqs. (17)–(19)) should be corrected by the factors given above, and the humidity should be stated with the result.

# 6. Refraction of the drive beams, radial profile and self-consistent current

## 6.1. Radial profile

The response velocity $v = a_0/(\nu - i\Omega)$ depends on the density only through $\nu$. If $\nu$ is the same over the cross-section, $j_z(\rho) \propto n(\rho)$ and the total current depends only on the linear density $N_l = \int n\, 2\pi\rho\, d\rho$ (for $n = n_0e^{-\rho^2/a^2}$, $N_l = \pi a^2n_0$). This holds for $n_0 \lesssim 10^{22}$ $\mathrm{m}^{-3}$, where electron–neutral collisions dominate ($\nu \approx (1.5\text{–}1.8) \times 10^{12}$ $\mathrm{s}^{-1}$, Table 4). At $n_0 = 10^{23}$ $\mathrm{m}^{-3}$ electron–ion collisions raise $\nu$ on the axis to $3.1 \times 10^{12}$ $\mathrm{s}^{-1}$, whereas in the wings it remains $\approx 1.6 \times 10^{12}$ $\mathrm{s}^{-1}$, so that the electrons in the wings move almost twice as fast. For $\nu = \nu_{en} + \nu_{ei}(n_0)\, n/n_0$ and a Gaussian profile, the total current is 1.37 times (1.34 times at 100 GHz) larger than with $\nu$ taken at the maximum density, as in the calculations of this paper. In this respect the calculations are conservative. Relation (12) holds for any radial profile, which preserves the TEM compensation; only the constant in $G$ changes (for a Gaussian current, $G \approx K_0(\kappa a) - 0.06$ instead of $K_0(\kappa a) + 1/4$, i.e. $\approx 4\%$ less at $\kappa a = 3 \times 10^{-4}$). Radial currents associated with the inhomogeneity radiate with a suppression factor $\sim (k_0a)^2 \sim 4 \times 10^{-4}$. Since recombination scales as $n^2$, the core decays faster than the wings. For purely recombinative decay ($u = \beta n_0t$),

$$N_l^{\mathrm{gauss}}(t) = \pi a^2n_0\frac{\ln(1+u)}{u}, \qquad N_l^{\mathrm{flat}}(t) = \frac{\pi a^2n_0}{1+u}, \qquad \frac{W^{\mathrm{gauss}}}{W^{\mathrm{flat}}} = \int_0^\infty \left(\frac{\ln(1+x)}{x}\right)^2 dx = \frac{\pi^2}{3} \approx 3.3, \qquad (24)$$

so the wings live longer, the signal is longer and the line narrower. Ambipolar diffusion broadens the profile by only $\sim 1$ μm in 10 ns.

The kinetic calculations of Sections 7–12 use a self-similar profile: the kinetic equations are solved for the density on the axis, and the Gaussian shape is kept at all times, so that $N_l(t) = \pi a^2n_e(t)$. To estimate the error of this approximation, we solved the kinetic equations of Section 7.2 independently at 39 radii between 0 and $3.9a$, with the initial density $n_0e^{-\rho^2/a^2}$ ($n_0 = 10^{23}$ $\mathrm{m}^{-3}$) and the local intensity of the drive beams, and recalculated the pulse energies. The drive is the sum of the local currents weighted by the local beam intensity; the overlap factor $D$ and the screening were taken for a Gaussian profile with the same $N_l(t)$, and $\nu$ at the density on the axis. Without refraction and screening (Table 11, rows 1–6) the energy increases by a factor of 3.2–3.3, 2.5 and 2.2 at $\mathcal{I}_1 + \mathcal{I}_2 = 2 \times 10^{12}$, $10^{13}$ and $2.5 \times 10^{13}$ W/m$^2$, practically equally at 10 and 100 GHz; at the lowest intensity this is close to the factor $\pi^2/3$ of Eq. (24) for purely recombinative decay. With refraction and screening (Table 11, rows 7–9, and Table 12, column 5) the factors are smaller, 2.2–2.7 at 10 GHz and 2.1–2.7 at 100 GHz, the larger values again at the lower intensity, because a larger $N_l$ expels more of the $CO_2$ laser light, so that the effective linear density grows less than $N_l$ (Section 6.2). The time to emit 90% of the energy then increases from 7–9 ns to $\approx$ 20–25 ns at 10 GHz and from 4.5–5.3 ns to $\approx$ 12–15 ns at 100 GHz, and the line is correspondingly narrower. The local collision frequency $\nu(n)$ increases the energies by a further 4–10% with refraction and by 20% without it, much less than the factor $1.37^2 \approx 1.9$ that the initial profile would give, since on the axis the density falls below $10^{22}$ m$^{-3}$ within 1–3 ns, after which electron–neutral collisions dominate over the whole cross-section. In this respect, too, the energies of Tables 11 and 12 are conservative: the radially resolved kinetics with the local $\nu$ increases them by a factor of 2.3–2.9 with refraction and screening and 2.6–4.1 without.

## 6.2. Total internal reflection of the drive beams

The refractive index of the plasma for $CO_2$ radiation, $n_r \approx 1 - \omega_p^2/2\omega^2 = 1 - n/2n_c$, is below unity ($n_0/n_c \approx 0.01$, $1 - n_r = 5 \times 10^{-3}$ at $10^{23}$ m$^{-3}$), and a channel with an on-axis density maximum acts as a diverging lens (anti-guide). Paraxial rays are incident on the channel boundary at small angles $\theta$ to the axis (grazing incidence) and are totally reflected when $\theta < \theta_{\mathrm{cr}} = \omega_p/\omega$. With $k_z = \omega/c$ imposed from outside,

$$k_\perp^2 = \frac{\omega^2 - \omega_p^2}{c^2} - k_z^2 = -\frac{\omega_p^2}{c^2}, \qquad \theta_{\mathrm{cr}} = \frac{\omega_p}{\omega} \approx 0.1, \qquad \delta_p = \frac{c}{\omega_p} \approx 17\ \mu\mathrm{m}, \qquad z_{\mathrm{ex}} \sim \frac{a\omega}{\omega_p} \approx 1\ \mathrm{mm}. \qquad (25)$$

Since $k_z$ is imposed by the incident beam, the terms $\omega^2/c^2$ and $k_z^2$ cancel, $k_\perp$ is imaginary, and the field penetrates the plasma only to the depth $\delta_p$; light initially inside the channel leaves it over $z_{\mathrm{ex}}$. Here $a$ is the $1/e$ radius of the Gaussian density profile $n = n_0 \exp(-\rho^2/a^2)$, so that $N_l = \pi a^2 n_0$. For $a \ll \delta_p$ the field passes through the channel almost unperturbed; for $a \gtrsim \delta_p$ it does not reach the core and is expelled. Expulsion is therefore significant when $\omega_p a/c \gtrsim 1$. With $\omega_p^2 = e^2 n/(\varepsilon_0 m)$ this condition contains only the product $na^2$, $\left(\omega_p a/c\right)^2 = e^2 n a^2/(\varepsilon_0 m c^2) = 4 r_e N_l$, where $r_e = e^2/(4\pi\varepsilon_0 m c^2)$ is the classical electron radius. This leads to a universal limit on the linear density, $N_l^{\mathrm{lim}} = 1/(4r_e)$, which is independent of both $\lambda$ and $a$ (the factor 1/4 depends on the profile shape and holds to within a factor of order unity):

$$\frac{\omega_p a}{c} \simeq 1 \ \Leftrightarrow \ N_l = \pi a^2 n \simeq \frac{\pi\varepsilon_0 m c^2}{e^2} = \frac{1}{4r_e} \equiv N_l^{\mathrm{lim}} \approx 9 \times 10^{13}\ \mathrm{m}^{-1}, \qquad I_{\mathrm{max}} \sim e N_l^{\mathrm{lim}} v \approx 0.4\ \mu\mathrm{A}\ (10\ \mathrm{GHz}). \qquad (26)$$

We solved the paraxial equation for the slowly varying envelope $E(\rho, z)$ of an axisymmetric beam ($r_L = 1$ mm) with a plasma channel ($a = 100$ μm):

$$\frac{\partial E}{\partial z} = \frac{i}{2k}\nabla_\perp^2 E - \frac{ik}{2}\frac{n(\rho)}{n_c}E, \qquad (27)$$

where $k = \omega/c$ and the last term is the phase shift due to the plasma refractive index $n_r \approx 1 - n/2n_c$. Equation (27) is the standard paraxial wave equation [35, 36]. It follows from the Helmholtz equation for the $CO_2$ laser field in the plasma, $\nabla^2 U + k^2 n_r^2 U = 0$ with $n_r^2 = 1 - \omega_p^2/\omega^2 = 1 - n/n_c$, if the field is written as $U = E(\rho, z)e^{ikz}$ and $\partial^2 E/\partial z^2$ is neglected compared with $2k\,\partial E/\partial z$ (slowly varying envelope). This is justified because the envelope changes on scales ($r_L$, $z_{\mathrm{ex}}$, $z_R$) much larger than $\lambda$, and the angles involved are small, $\lesssim \theta_{\mathrm{cr}} \approx 0.1$.

Equation (27) was integrated in $z$ by the Crank–Nicolson scheme [37, 38], which is unconditionally stable and conserves the beam power in the absence of absorption. The radial Laplacian was discretized by finite volumes on a uniform grid ($\Delta\rho = 2$ μm, 5000 nodes, radial domain 10 mm, regular at $\rho = 0$), and the tridiagonal system at each step ($\Delta z = 50$ μm) was solved by a banded LAPACK solver [39]. Reflection from the outer boundary was suppressed by an absorbing layer between 6 and 10 mm, introduced as an imaginary potential [40]. The initial field is the free Gaussian beam, $E(\rho, 0) = \exp(-\rho^2/r_L^2)$; the field without plasma, $E_0$, was computed with the same scheme for $n = 0$. The method and its parameters are summarized in Table A1 (Appendix A). Convergence was checked in two ways. First, without plasma the scheme conserves the beam power to $10^{-6}$ over 30 cm and reproduces the on-axis intensity of a diffracting Gaussian beam, $[1 + (z/z_R)^2]^{-1}$, to $2 \times 10^{-4}$. Second, halving $\Delta\rho$ (to 1 μm) or $\Delta z$ (to 25 μm) changes $D$ at $z = 1$ mm, 1 cm and 30 cm by less than $7 \times 10^{-4}$ for $n_0 = 10^{21}$–$10^{23}$ $m^{-3}$.

The current is determined not by the field of the $CO_2$ lasers as such but by its value at the electrons: light displaced from the channel still propagates in the surrounding air but no longer drives any current. An electron at radius $\rho$ is driven by the local beat force, which is proportional to the product of the two beam fields, $E_1 E_2^* \approx |E|^2$: the two beams have equal profiles, cross at a small angle and are refracted alike, so that their common phase factor $e^{iqz}$ can be separated. The current $I = -e\int nv\, dS$ is therefore proportional to $\int n|E|^2 dS$ (Appendix C, Eq. C2). Normalizing this integral to its value without plasma defines the overlap factor

$$D(z) = \frac{\int n|E|^2 \rho\, d\rho}{\int n|E_0|^2 \rho\, d\rho}, \qquad (28)$$

where $E_0$ is the field without plasma. $D = 1$ when the channel does not disturb the beams, and $D < 1$ when the light is pushed out of the region occupied by the electrons (Fig. 6, Table 4). In other words, $D$ is the $CO_2$ laser intensity averaged over the electrons of the channel, divided by its vacuum value. Since the refractive index of the plasma, $n_r = 1 - n/2n_c$, is smallest on the axis, the channel acts as a diverging lens and pushes the light out of the region where the electrons are. The beams are not absorbed; they simply bypass the electrons. Therefore, the current scales as $D$ and the power as $D^2$. For $N_l \lesssim 1/(4r_e)$, i.e. $\omega_p a/c \lesssim 1$, $D \approx 1$ over the whole channel; at higher densities $D$ falls within the first millimeters, and a further increase in $n$ no longer increases the product $nD$. This sets the optimum density seen in Table 5 and Fig. 9.

| $n_0$, $m^{-3}$ | $N_l$, $m^{-1}$ | $\omega_p a/c$ | $D$(1 mm) | $D$(1 cm) | $D$(30 cm) | $P$ (30 cm), refraction / none, W |
|---|---|---|---|---|---|---|
| $10^{20}$ | $3 \times 10^{12}$ | 0.19 | 1.00 | 0.99 | 0.93 | $6.6 \times 10^{-14}$ / $7.3 \times 10^{-14}$ |
| $10^{21}$ | $3 \times 10^{13}$ | 0.60 | 1.00 | 0.89 | 0.51 | $3.9 \times 10^{-12}$ / $8.5 \times 10^{-12}$ |
| $3 \times 10^{21}$ | $9 \times 10^{13}$ | 1.0 | 0.99 | 0.69 | 0.19 | $1.6 \times 10^{-11}$ / $7.8 \times 10^{-11}$ |
| $10^{22}$ | $3 \times 10^{14}$ | 1.9 | 0.98 | 0.25 | 0.035 | $5.0 \times 10^{-11}$ / $6.4 \times 10^{-10}$ |
| $10^{23}$ | $3 \times 10^{15}$ | 6.0 | 0.77 | 0.015 | 0.0014 | $1.9 \times 10^{-10}$ / $2.1 \times 10^{-8}$ |

Table 4. Overlap factor $D(z)$ for a Gaussian channel profile and radiated power of a 30-cm sharp channel ($\mathcal{I}_1 + \mathcal{I}_2 = 2 \times 10^{12}$ $W/m^2$, 10 GHz) with refraction only (no screening); $\nu(n_0)$ from BOLSIG+ (1.5–1.8$\times\ 10^{12}$ $s^{-1}$ at $10^{20}$–$10^{22}$ $m^{-3}$, $3.1 \times 10^{12}$ $s^{-1}$ at $10^{23}$ $m^{-3}$). $D$ is referred to the free beam at the same $z$, Eq. (28), and does not contain its diffraction; accordingly, both powers are calculated without the diffraction of the free beam, which alone reduces the power of the 30-cm channel to 0.65 (Table 5).

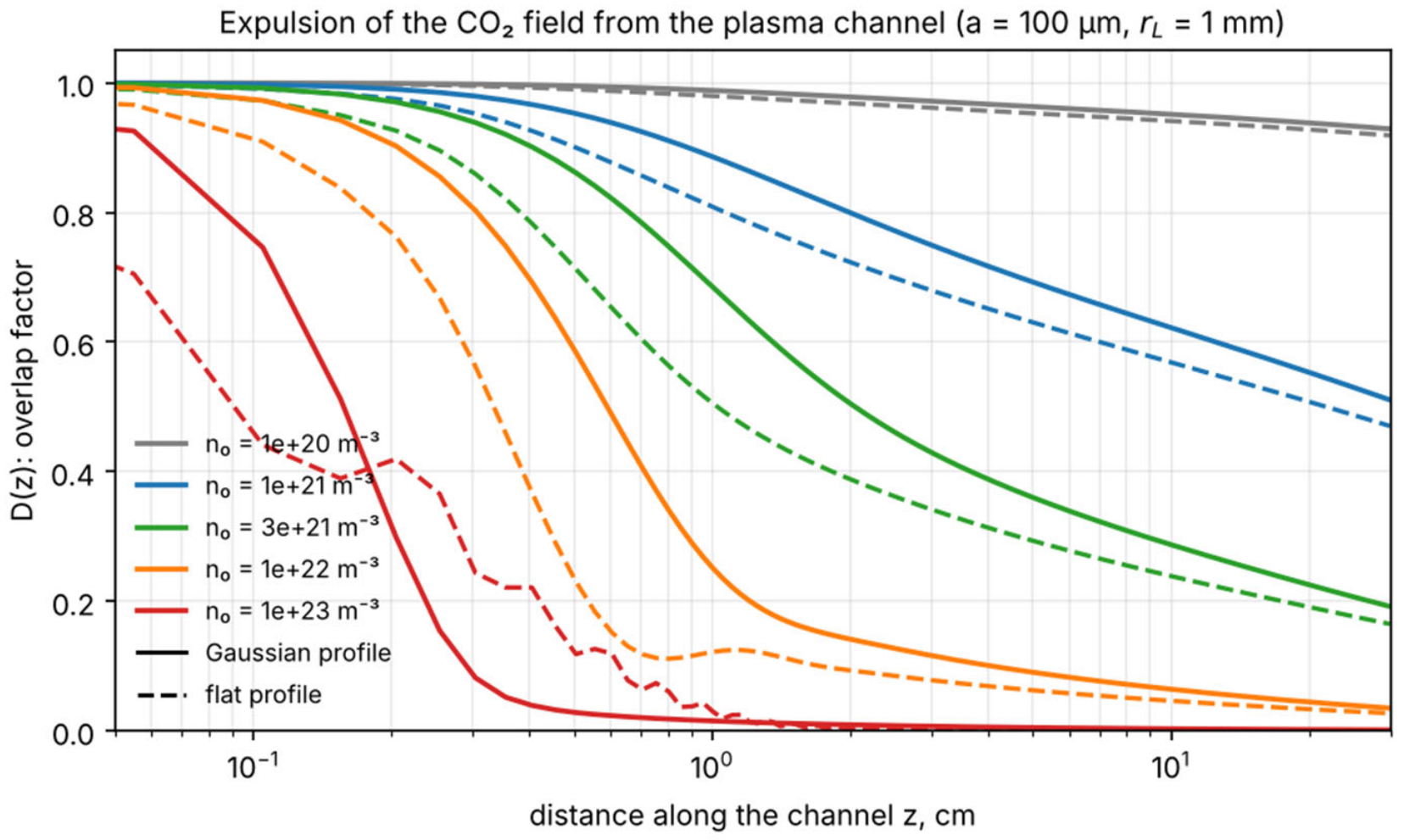

Figure 6. Overlap factor $D(z)$ of the $CO_2$ laser intensity with the plasma electrons, for several $n_0$ (solid lines: Gaussian profile; dashed lines: flat profile); $a = 100\ \mu\mathrm{m}$, $r_L = 1\ \mathrm{mm}$, $\lambda = 10.6\ \mu\mathrm{m}$.

**Dynamics in the luminal geometry.** Since the seed (ionizing) pulse and the $CO_2$ laser beams both move at $c$, light lagging the ionization front by $\tau$ has traversed the whole path $[0, z]$ through plasma of the same age $\tau$. The overlap factor at $(z, \tau)$ is therefore $D(z; n(\tau))$, and as the density decays the drive recovers. Emission is thus shifted to later times, when the density has decayed to $n \lesssim 3 \times 10^{21}\ \mathrm{m}^{-3}$, i.e. when the linear density $N_l = \pi a^2 n$ has decreased to the limiting linear density $N_l^{\mathrm{lim}} = 1/(4r_e)$ of Eq. (26): at higher density the light is expelled from the channel, at lower density there are fewer electrons.

**The limit cannot be avoided by a larger crossing angle, a thinner channel or a shorter wavelength.** Total internal reflection occurs because the beams cross the channel at grazing angles, $\alpha/2 < \theta_{\mathrm{cr}} = \omega_p/\omega$. Crossing at $\alpha \gtrsim \theta_{\mathrm{cr}}$ lets the light enter the plasma, but the transverse phase of the drive then varies across the channel, and an undiminished drive requires $a \lesssim 1/(k\alpha)$ (Section 5.4). Combining the two conditions, we obtain $a \lesssim 1/(k\theta_{\mathrm{cr}}) = c/\omega_p$, i.e. $\omega_p a/c \lesssim 1$, which is exactly the condition $N_l \lesssim 1/(4r_e)$ of Eq. (26). The same limit therefore reappears: with grazing incidence it comes from expulsion of the field, at larger angles from averaging of the drive phase over the channel cross-section. A shorter drive wavelength increases $\theta_{\mathrm{cr}} \propto \lambda$ and the expulsion length $z_{\mathrm{ex}} \propto \omega/\omega_p$, but leaves $N_l \simeq 1/(4r_e)$ unchanged, while the beat force falls as $\lambda^2$ and the radiated power as $\lambda^4$ (Eq. 5). Only a geometry in which the drive field and the electrons are not separated by refraction changes the trade-off: an empty hollow channel (Section 6.4) improves only the efficiency, not the absolute power, whereas a plasma waveguide with a lower-density plasma in the core (end of Section 6.4) also raises the absolute power above that of the best filled channel.

## 6.3. Self-consistent solution with refraction and screening

A current that decays over a few millimeters because of refraction (shorter than $\ell_{\mathrm{end}}$) carries uncompensated charge and is itself screened. We therefore solved the integral equation for the current in a channel occupying only $[0, L]$. Its source is expressed through the effective linear density of driven electrons, which we define first.

**Effective linear density.** The beat force on an electron is proportional to the product of the two beam fields at its position, i.e. for equal beams, to the local $CO_2$ laser intensity, and the channel current is the sum of the contributions of all electrons in the cross-section. The quantity that drives the current at a given $z$ is therefore

$$N_l^{\mathrm{eff}}(z) = \frac{1}{\mathcal{I}_{\mathrm{peak}}} \int n(\rho, z)\, \mathcal{I}(\rho, z)\, dS, \qquad (29)$$

where $\mathcal{I}(\rho, z)$ is the local $CO_2$ laser intensity in the presence of the plasma (refraction and diffraction included), $\mathcal{I}_{\mathrm{peak}}$ is the on-axis intensity of the incident beam at $z = 0$, and the integral is taken over the channel cross-section $S$. Thus $N_l^{\text{eff}}$ is the number of electrons per unit length, each counted with the weight $\mathcal{I}/\mathcal{I}_{\text{peak}}$; it has the dimension $\text{m}^{-1}$. If all electrons were exposed to the peak intensity, $N_l^{\text{eff}}$ would equal the linear density $N_l = \int n\, dS$. The ratio $N_l^{\text{eff}}/N_l = \langle \mathcal{I} \rangle_{\text{plasma}}/\mathcal{I}_{\text{peak}}$ is the $CO_2$ laser intensity averaged over the electrons, in units of the peak intensity. $D$ of Eq. (28) compares the field in the plasma with the free beam at the same $z$, whereas $N_l^{\text{eff}}$ is referred to the fixed intensity $\mathcal{I}_{\text{peak}}$ and therefore also contains the diffraction of the free beam ($z_R = \pi r_L^2/\lambda \approx 30$ cm). For a filled channel with $a \ll r_L$, $N_l^{\text{eff}} \approx N_l D\, \mathcal{I}_{\text{vac}}(0, z)/\mathcal{I}_{\text{peak}}$, where $\mathcal{I}_{\text{vac}}(0, z)$ is the on-axis intensity of the free beam.

The corresponding acceleration amplitude is $a_{0,\text{peak}} = eE_{\text{eff}}/m$ with $E_{\text{eff}}$ from Eq. (5) evaluated at the on-axis intensities of the incident beams at $z = 0$ ($a_{0,\text{peak}} = 7.7 \times 10^{10}$ m/s$^2$ for $\mathcal{I}_1 = \mathcal{I}_2 = 10^{12}$ W/m$^2$, the value $a_0$ of Section 2). Since $E_{\text{eff}} \propto (\mathcal{I}_1 \mathcal{I}_2)^{1/2}$, an electron at $(\rho, z)$ is driven with the amplitude $a_{0,\text{peak}} \mathcal{I}(\rho, z)/\mathcal{I}_{\text{peak}}$, and the current obeys (Appendix C)

$$I(z) - \frac{e^2 N_l}{m(\nu - i\Omega)} \int_0^L K(z - z') I(z') dz' = -\frac{e\, a_{0,\text{peak}}}{\nu - i\Omega} N_l^{\text{eff}}(z) e^{iqz}, \qquad (30)$$

$$K(u) = \int \frac{dp}{2\pi} e^{ipu} \left[ -\frac{i(p^2 - k_0^2) G(p)}{2\pi \varepsilon_0 \Omega} \right], \qquad G = \frac{2[1 - 2I_1(x) K_1(x)]}{x^2}, \quad x = a\sqrt{p^2 - k_0^2}. \qquad (31)$$

For $p < k_0$ the kernel is complex and contains radiation damping. All electrons of the channel participate in screening (the 10-GHz field $E_z$ penetrates the plasma), while the drive acts only where the $CO_2$ laser field is present. The solver reproduces the depolarization estimate for a 1-mm channel ($7.5 \times 10^{-15}$ W vs $8 \times 10^{-15}$ W from Eqs. (7)–(8), Section 3.3) and yields 0.97 of the unscreened power for a 30-cm channel without refraction (the ends are screened, and radiation reaction lowers the current by $\approx 2\%$; Appendix C).

| $n_0$, m$^{-3}$ | No refraction, no screening (no diffraction), W | Free beam, diffraction only | Screening only | Refraction only | Refraction + screening |
| --- | --- | --- | --- | --- | --- |
| $10^{21}$ | $8.5 \times 10^{-12}$ | $5.6 \times 10^{-12}$ | $8.5 \times 10^{-12}$ | $2.9 \times 10^{-12}$ | $2.8 \times 10^{-12}$ |
| $3 \times 10^{21}$ | $7.8 \times 10^{-11}$ | $5.1 \times 10^{-11}$ | $7.8 \times 10^{-11}$ | $1.4 \times 10^{-11}$ | $1.1 \times 10^{-11}$ |
| $10^{22}$ | $6.4 \times 10^{-10}$ | $4.2 \times 10^{-10}$ | $6.4 \times 10^{-10}$ | $4.7 \times 10^{-11}$ | $2.3 \times 10^{-11}$ |
| $10^{23}$ | $2.1 \times 10^{-8}$ | $1.4 \times 10^{-8}$ | $2.1 \times 10^{-8}$ | $1.9 \times 10^{-10}$ | $7.7 \times 10^{-12}$ |

Table 5. Radiated power of a 30-cm channel ($\mathcal{I}_1 + \mathcal{I}_2 = 2 \times 10^{12}$ W/m$^2$, 10 GHz; $\nu(n_0)$ from BOLSIG+). The drive is $a_{0,\text{peak}} N_l^{\text{eff}}(z)$, Eq. (30), i.e. it includes the diffraction of the free beam ($z_R \approx 30$ cm), as in Table 6 and Fig. 7. Columns 2 and 4 use a uniform drive, i.e. neither refraction nor diffraction; column 3 is the free Gaussian beam without plasma, $N_l^{\text{eff}} = N_l \mathcal{I}_{\text{vac}}(0, z)/\mathcal{I}_{\text{peak}}$, so that the ratio of columns 5 and 3 isolates the effect of refraction. In columns 5 and 6 the drive is interpolated in $\lg n$ between 12 tabulated densities; a direct calculation at the listed $n_0$ gives powers up to 6% higher.

Screening alone is negligible for a long channel: the luminal current wave produces almost no longitudinal field (Section 4), and only the end regions of length $\ell_{\text{end}} \approx 1.9$ cm are screened (Section 4.4). Together with refraction, however, it becomes important. For example, at $n = 10^{23}$ m$^{-3}$ refraction makes the current decay within a few millimeters, i.e. over a length shorter than $\ell_{\text{end}}$; the decaying current leaves an uncompensated line charge $Q = -(i/\Omega)\, dI/dz$, whose field opposes the drive. This reduces the power further by a factor of $\sim 25$ and shifts the maximum of the pattern from 16° to 39°, because the radiating length becomes shorter. The saturation at $\sim (0.8\text{–}2) \times 10^{-11}$ W agrees with the estimate $P \sim Z_0 I_{\text{max}}^2/8$ from Eq. (26).

**Fall-off of the drive and of the emission along the channel.** Figure 7 shows how the $CO_2$ laser intensity in the plasma, the channel current and the radiated power develop along the channel when refraction and screening are both included ($\mathcal{I}_1 + \mathcal{I}_2 = 2 \times 10^{12}$ W/m$^2$, 10 GHz, $a = 100$ μm, $r_L = 1$ mm). The drive is shown as the normalized effective linear density $N_l^{\text{eff}}(z)/N_l$ of Eq. (29), which is proportional to the source of Eq. (30). It decays in two stages. First the light is expelled from the channel over $z_{\text{ex}} \sim a\omega/\omega_p$ (1–2 mm at $10^{23}$ m$^{-3}$). Then a slow tail follows, sustained by the field that penetrates the plasma over the skin depth $c/\omega_p$. $N_l^{\text{eff}}/N_l$ falls to 0.5 at $z = 13$ cm, 2.0 cm, 6.0 mm and 1.6 mm for $n_0 = 10^{21}$, $3 \times 10^{21}$, $10^{22}$ and $10^{23}$ $\mathrm{m}^{-3}$ ($D$ itself falls to 0.5 at $> 30$ cm, 2.1 cm, 6.0 mm and 1.6 mm, Fig. 6; at $z \ll z_R$ the two coincide, whereas at larger $z$ $N_l^{\mathrm{eff}}$ also contains the diffraction of the free beam); at $10^{23}$ $\mathrm{m}^{-3}$ it is already 0.09 at 3 mm and $7 \times 10^{-4}$ at 30 cm. The beams themselves lose only $\sim 2\%$ of their power, since only the part crossing the channel cross-section is deflected.

The self-consistent current reaches its maximum at a depth of 2–4 mm from the entrance: near the entrance it is suppressed by screening of the uncompensated end charge (over $\ell_{\mathrm{end}}$), farther on it decays because the drive light leaves the plasma. The maximum $|I|$ is 0.25, 0.68, 1.3 and 0.78 μA for the four densities, and at 30 cm it is reduced to $10^{-3}$–$2 \times 10^{-2}$ μA. Without refraction the current at $10^{23}$ $\mathrm{m}^{-3}$ would be $\approx 13$ μA over the whole length, i.e. $\sim 16$ times larger at the maximum and four orders of magnitude larger at the far end.

| $n_0$, $\mathrm{m}^{-3}$ | $z(N_l^{\mathrm{eff}}/N_l = 0.5)$ | $L = 1$ mm | 3 mm | 1 cm | 3 cm | 10 cm | 30 cm | 30 cm, no refraction |
|---|---|---|---|---|---|---|---|---|
| $10^{21}$ | 13 cm | $5.5 \times 10^{-15}$ | $1.7 \times 10^{-13}$ | $1.5 \times 10^{-12}$ | $2.8 \times 10^{-12}$ | $3.2 \times 10^{-12}$ | $2.8 \times 10^{-12}$ | $8.5 \times 10^{-12}$ |
| $3 \times 10^{21}$ | 2.0 cm | $6.9 \times 10^{-15}$ | $8.2 \times 10^{-13}$ | $1.0 \times 10^{-11}$ | $1.3 \times 10^{-11}$ | $1.3 \times 10^{-11}$ | $1.1 \times 10^{-11}$ | $7.8 \times 10^{-11}$ |
| $10^{22}$ | 6.0 mm | $7.0 \times 10^{-15}$ | $1.3 \times 10^{-12}$ | $3.8 \times 10^{-11}$ | $2.7 \times 10^{-11}$ | $2.4 \times 10^{-11}$ | $2.3 \times 10^{-11}$ | $6.4 \times 10^{-10}$ |
| $10^{23}$ | 1.6 mm | $6.1 \times 10^{-15}$ | $5.0 \times 10^{-13}$ | $2.3 \times 10^{-11}$ | $1.1 \times 10^{-11}$ | $7.9 \times 10^{-12}$ | $7.7 \times 10^{-12}$ | $2.1 \times 10^{-8}$ |

Table 6. Distance at which the normalized drive $N_l^{\mathrm{eff}}/N_l$ falls to 0.5 and radiated power (W) versus channel length $L$ with refraction and screening ($\mathcal{I}_1 + \mathcal{I}_2 = 2 \times 10^{12}$ $\mathrm{W/m^2}$, 10 GHz, $a = 100$ μm). The last column is calculated with a uniform drive, i.e. without refraction and without the diffraction of the free beam (with diffraction, 0.65 of these values; Table 5).

Table 6 shows three features. (i) The power saturates at $L \approx 1$–3 cm, whereas without refraction it would keep growing as $\ln L$; the effective radiating length is the decay length of the current, not the channel length. (ii) For dense channels ($n_0 \geq 10^{22}$ $\mathrm{m}^{-3}$) the dependence is non-monotonic: a 1-cm channel radiates 1.5–3 times more than a 30-cm one. When the channel is cut at 1 cm the current there is still appreciable and the sharp end radiates (Section 5.2), whereas in a long channel the current decays smoothly and this end contribution disappears. This gain requires that the plasma density drop over $\lesssim 1$ mm, i.e. over a length small compared with the 2–4 mm on which the current itself rises near the end. Such an end is obtained with a transverse seed focused into a line and limited by an imaged slit, or with a gas cell; it is not obtained with a co-propagating filament seed, whose start and end are smeared over centimeters. For a density edge of 3–5 mm the gain largely disappears. (iii) For $n_0 \gtrsim 3 \times 10^{21}$ $\mathrm{m}^{-3}$ the saturated power is $(0.8\text{–}2) \times 10^{-11}$ W, consistent with the limit $N_l \approx 1/(4r_e)$ of Eq. (26). (iv) Consequently, for a dense seed a channel of $L \approx 3$ cm is as good as a 30-cm one. This holds also with the plasma kinetics included: for $2 \times 10^{12}$ $\mathrm{W/m^2}$ and 10 GHz the pulse energy of a single channel is $1.0 \times 10^{-19}$, $0.98 \times 10^{-19}$ and $0.90 \times 10^{-19}$ J for $L = 3$, 10 and 30 cm. A long channel is useful only when $N_l \lesssim 10^{14}$ $\mathrm{m}^{-1}$ over the whole pulse, or with a hollow channel.

Figure 7(d) shows the time evolution of the normalized effective linear density $N_l^{\mathrm{eff}}(z, t)/N_l(0)$ for the $CO_2$ laser intensity $\mathcal{I}_1 + \mathcal{I}_2 = 10^{13}$ $\mathrm{W/m^2}$ with a co-propagating seed (Section 6.2, “Dynamics in the luminal geometry”). At $t = 0.1$ ns ($n_e = 6 \times 10^{22}$ $\mathrm{m}^{-3}$) only the first millimeters are driven: $N_l^{\mathrm{eff}}/N_l(0)$ is 0.52 at 1 mm, 0.018 at 1 cm and $9 \times 10^{-4}$ at 30 cm. As the plasma decays the light refills the channel; by 3–10 ns ($n_e \approx 5 \times 10^{21}$–$6 \times 10^{20}$ $\mathrm{m}^{-3}$) $N_l^{\mathrm{eff}}$ is nearly uniform along the channel ($\approx 0.006$ at 10 ns), but small. Most of the energy (70–75%) is therefore emitted at 1–10 ns, and 90% of it within 7–9 ns (Section 8.2). Therefore, for a dense seed a long channel brings no gain: only the first 1–3 cm radiate. A long channel is useful only if $N_l \lesssim 10^{14}$ $\mathrm{m}^{-1}$ is maintained, so that $N_l^{\mathrm{eff}}/N_l(30\ \mathrm{cm}) \sim 0.1$–$0.25$ ($D \sim 0.2$–$0.5$), or with a hollow channel (Section 6.4), where $N_l^{\mathrm{eff}} \approx 10^{13}$ $\mathrm{m}^{-1}$ is preserved over the whole 30 cm. It should be kept in mind that even without refraction the length gives little in total power: by Eq. (18), $P \propto \ln(2k_0L) - 0.42$, so at 10 GHz a 30-cm channel radiates only about twice as much as a 3-cm one. The main advantage of a long channel is directivity, since the peak $dP/d\Omega_s$ grows as $k_0L$ and the lobe narrows as $\theta_{\mathrm{max}} \propto (\lambda_\Omega/L)^{1/2}$. Refraction removes mainly this advantage: the radiating length becomes the decay length of the current, about a centimeter, and the pattern becomes as wide as that of a short channel.

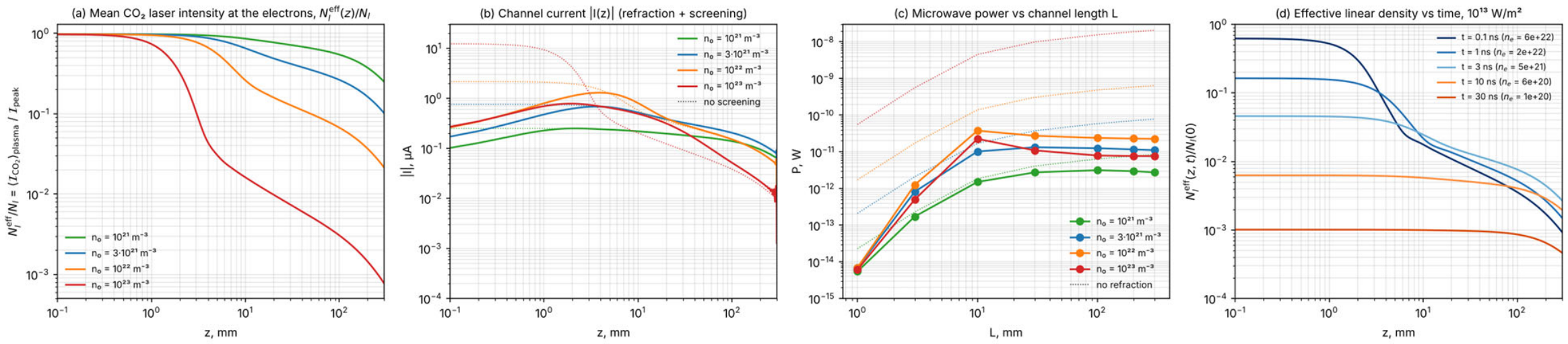

Figure 7. (a) $CO_2$ laser intensity averaged over the electrons of the channel, in units of the on-axis intensity of the incident beam at the channel entrance, $\langle \mathcal{I}_{\mathrm{CO_2}} \rangle_{\mathrm{plasma}} / \mathcal{I}_{\mathrm{peak}} = N_l^{\mathrm{eff}}(z)/N_l$, versus the distance along the channel. It decreases because the plasma pushes the light out of the channel (refraction) and, at large $z$, also because of the diffraction of the beam; (b) self-consistent current $|I(z)|$ with refraction and screening (dotted: without screening); (c) radiated power versus channel length (dotted: without refraction); (d) effective linear density of the driven electrons $N_l^{\mathrm{eff}}(z, t)$, normalized to the initial linear density $N_l(0)$, at several times after ionization for $\mathcal{I}_1 + \mathcal{I}_2 = 10^{13}$ $W/m^2$. $\mathcal{I}_1 + \mathcal{I}_2 = 2 \times 10^{12}$ $W/m^2$ in (a)–(c), 10 GHz, $a = 100$ μm, $r_L = 1$ mm.

## 6.4. Hollow channel as a waveguide

In an annular plasma (inner radius $R_{\mathrm{in}}$, wall thickness $d$) the refractive index is maximal on the axis and the wall reflects $CO_2$ laser light at grazing incidence; the channel becomes a hollow waveguide (Fig. 8) with the fundamental-mode angle $\theta_m \approx 2.405/(kR_{\mathrm{in}})$ (0.04 rad for $R_{\mathrm{in}} = 100$ μm). The field at the inner wall is $\sim \theta_m/\theta_{\mathrm{cr}}$ of its maximum and penetrates the wall by $c/\omega_p$; the current is still luminal and the TEM compensation is preserved (thin-shell form factor $G = I_0(\kappa \bar{R})K_0(\kappa \bar{R})$ with the mean wall radius $\bar{R} = R_{\mathrm{in}} + d/2$). The two channels are compared at equal peak $CO_2$ laser intensity by the effective linear density $N_l^{\mathrm{eff}}(z)$ of Eq. (29), i.e. the number of electrons per unit length weighted by the fraction of the peak $CO_2$ laser intensity that reaches them. For a filled channel (density maximum on the axis, as opposed to the hollow channel) with $a \ll r_L$ the incident intensity is nearly uniform over the plasma cross-section, and $N_l^{\mathrm{eff}} \approx N_l D$ within the Rayleigh length.

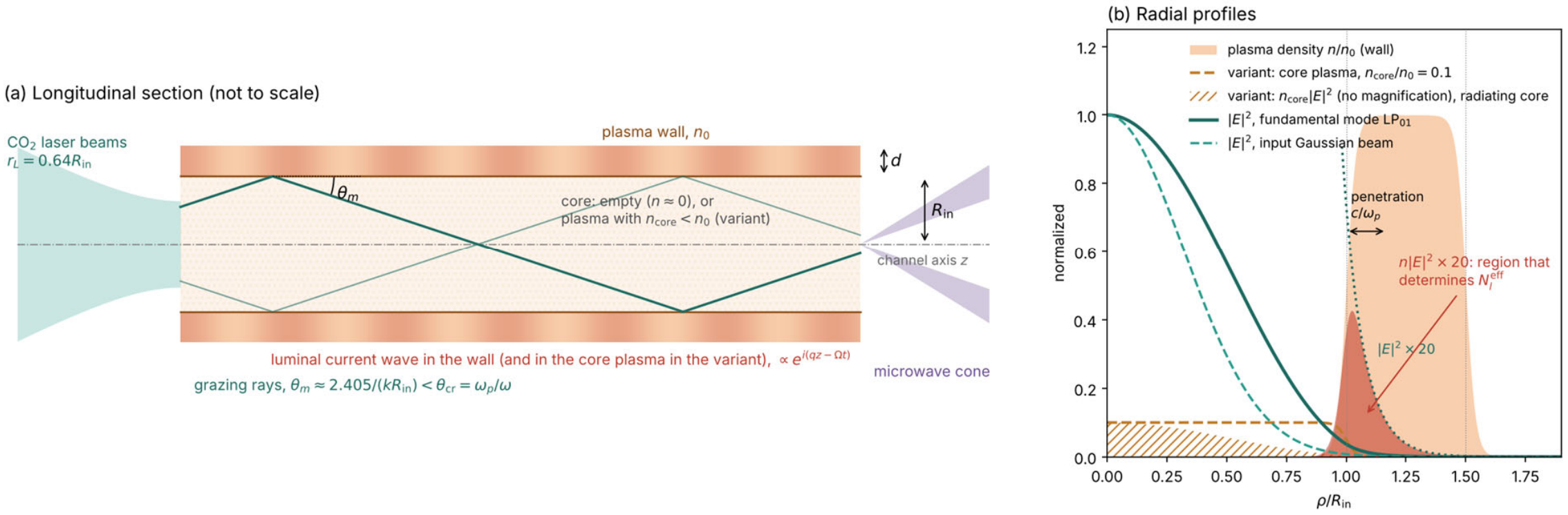

Figure 8. Hollow plasma channel as a waveguide for the $CO_2$ laser beams (schematic). (a) Longitudinal section, not to scale and with exaggerated angles: the beams enter the hollow core with $r_L = 0.64R_{\mathrm{in}}$ and are guided by total internal reflection at grazing incidence, $\theta_m < \theta_{\mathrm{cr}}$; the field penetrates the wall by $c/\omega_p$ and drives there a luminal current wave, which radiates into a forward microwave cone. (b) Illustrative radial profiles for $n_0 = 10^{23}$ $m^{-3}$, $R_{\mathrm{in}} = 100$ μm, $d = 50$ μm: plasma density, $|E|^2$ of the fundamental mode (Bessel profile in the core and evanescent tail in the wall) and of the input Gaussian beam; the shaded product $n|E|^2$ (magnified 20 times) is the part of the field that determines $N_l^{\mathrm{eff}}$ and the current. Variant with plasma in the core (end of Section 6.4, Fig. 10): the core is filled with a plasma of lower density, $n_{\mathrm{core}} < n_0$ (dotted fill in (a), dashed line in (b) for $n_{\mathrm{core}}/n_0 = 0.1$); the radiating electrons are then mainly those of the core, where the field is maximal (hatched area $n_{\mathrm{core}}|E|^2$ in (b), not magnified).

**Method.** The calculation repeats the steps of Section 6.3 with an annular density profile. (i) The wall is described by $n(\rho) = n_0\{[1 + e^{-(\rho - R_{\mathrm{in}})/\delta}][1 + e^{(\rho - R_{\mathrm{in}} - d)/\delta}]\}^{-1}$ with $d = 50$ μm and edge width $\delta = 2$ μm. (ii) The $CO_2$ laser field is found from the paraxial equation (27) in axisymmetric form, with a Gaussian beam $E(\rho, 0) = \exp(-\rho^2/r_L^2)$ at the entrance. The waist $r_L = 0.64R_{\mathrm{in}}$ gives the best coupling to the fundamental mode $J_0(2.405\rho/R_{\text{in}})$ of a hollow waveguide [41]. (iii) The effective linear density $N_l^{\text{eff}}(z)$ is calculated from Eq. (29). (iv) The free current $-e\,a_{0,\text{peak}}N_l^{\text{eff}}(z)e^{iqz}/(\nu - i\Omega)$, with $\nu$ from the tables computed with BOLSIG+ (Section 7.1) at $n_e/N = n_0/N$, is substituted into Eq. (30). In Eq. (30) the cylinder form factor $G$ of Eq. (31) is replaced by the thin-shell form factor $G = I_0(\kappa\bar{R})K_0(\kappa\bar{R})$ with the mean wall radius $\bar{R} = R_{\text{in}} + d/2$, and $N_l = \int n\,dS$. (v) The radiated power is obtained from the far field, Eq. (16). At equal peak intensity the required $CO_2$ laser power scales as $r_L^2$. The filled channels in Table 7 ($a = 100$ μm, Gaussian density profile, $r_L = 1$ mm) are computed with the same scheme. Numerical details and convergence checks are given in Appendix A.

**Assumptions.** The results of Table 7 rest on the following assumptions.

1. Static plasma: the density is fixed at $n_0$ along the whole 30-cm channel. Its decay during the $CO_2$ laser pulse (Section 7) is discussed only qualitatively at the end of this section.
2. Axial symmetry: a straight channel with constant $R_{\text{in}}$ and $d$ along $z$, and a beam launched on the axis and matched to the fundamental mode. Misalignment, tilt and nonuniformity of the wall, which excite higher modes and increase the leakage, are not considered.
3. Scalar paraxial approximation, Eq. (27): the $CO_2$ laser field is described by a single complex amplitude $E(\rho, z)$ of one polarization component that varies slowly along $z$. The paraxial approximation is justified since all ray angles are $\lesssim \theta_{\text{cr}} \approx 0.1$. The scalar (weakly guiding) approximation is justified since the difference between the refractive indices of the core and the wall, $n_0/2n_c \approx 5 \times 10^{-3}$, is small; the polarization dependence of the reflection from the wall and the vector character of the modes give corrections of this order.
4. Real refractive index $n_r = 1 - n/2n_c$: absorption of the $CO_2$ laser light in the wall (inverse bremsstrahlung, $\propto \nu/\omega$) and depletion of the beams are not included. The attenuation along the channel is therefore underestimated; its effect is estimated at the end of this section.
5. The two $CO_2$ laser beams are treated as one beam with the total intensity, coupled to the same mode. The small crossing angle and the difference of the propagation constants of the two beams in the waveguide are neglected; the drive phase is taken as $e^{iqz}$, the luminal wave of Section 4.
6. Local electron response: the electron velocity is proportional to the local intensity, Eq. (C1), and $\nu$ is uniform over the wall and evaluated at the peak intensity. At the wall the intensity is lower, but $\nu$ depends on the intensity only weakly (Table 8).
7. Screening in the thin-shell approximation, with a uniform current at the mean radius $\bar{R}$. For $d = 50$ μm and $R_{\text{in}} = 50$–200 μm the wall is not thin, so the screening is estimated only approximately; it is weak in the hollow channel, since $N_l^{\text{eff}} \ll N_l$.
8. The neutral gas is unperturbed: no gas-density lens from heating and no Kerr effect, which is negligible at $10^{12}$ W/m$^2$.

| Channel | $N_l^{\text{eff}}$(1 cm), m$^{-1}$ | $N_l^{\text{eff}}$(30 cm), m$^{-1}$ | $P$ (refraction + screening), W | $CO_2$ power (rel. to $r_L = 1$ mm) |
| --- | --- | --- | --- | --- |
| filled, $n_0 = 3 \times 10^{21}$, $r_L = 1$ mm | $6.5 \times 10^{13}$ | $9.0 \times 10^{12}$ | $1.1 \times 10^{-11}$ | 1 |
| filled, $n_0 = 10^{23}$, $r_L = 1$ mm | $4.8 \times 10^{13}$ | $2.2 \times 10^{12}$ | $7.7 \times 10^{-12}$ | 1 |
| hollow, $n_0 = 10^{23}$, $R_{\text{in}} = 50$ μm | $1.3 \times 10^{13}$ | $2.6 \times 10^{11}$ | $6.8 \times 10^{-14}$ | $1 \times 10^{-3}$ |
| hollow, $n_0 = 10^{23}$, $R_{\text{in}} = 100$ μm | $2.0 \times 10^{13}$ | $9.2 \times 10^{12}$ | $2.3 \times 10^{-13}$ | $4 \times 10^{-3}$ |
| hollow, $n_0 = 10^{23}$, $R_{\text{in}} = 200$ μm | $9.7 \times 10^{12}$ | $4.1 \times 10^{12}$ | $1.4 \times 10^{-13}$ | $1.6 \times 10^{-2}$ |
| hollow, $n_0 = 10^{22}$, $R_{\text{in}} = 200$ μm | $2.5 \times 10^{13}$ | $6.4 \times 10^{11}$ | $6.1 \times 10^{-13}$ | $1.6 \times 10^{-2}$ |
| hollow, $n_0 = 10^{22}$, $R_{\text{in}} = 100$ μm | $6.2 \times 10^{12}$ | $1.7 \times 10^{9}$ | $8.9 \times 10^{-14}$ | $4 \times 10^{-3}$ |

Table 7. Filled and hollow channels at equal peak $CO_2$ laser intensity ($\mathcal{I}_1 + \mathcal{I}_2 = 2 \times 10^{12}$ W/m$^2$, 10 GHz, $L = 30$ cm). $N_l^{\text{eff}}$ is calculated from Eq. (29) for all channels; for the filled channels it includes the diffraction of the free beam with $r_L = 1$ mm.

For $n_0 = 10^{23}$ m$^{-3}$ and $R_{\text{in}} = 100$ µm the effective linear density $N_l^{\text{eff}} \approx 10^{13}$ m$^{-1}$ is maintained over the whole 30 cm (a free beam with $r_L = 64$ µm would diffract within $z_R \approx 1.2$ mm); the oscillations of $N_l^{\text{eff}}(z)$ are beats between waveguide modes. The Gaussian input beam excites, besides the fundamental mode $\text{LP}_{01}$, a small fraction of the higher axisymmetric modes, whose field at the wall is much larger. Since $N_l^{\text{eff}}$ is determined only by the field in the wall, even a small admixture of these modes strongly modulates it with the beat length $L_b = 2\pi/(\beta_{01} - \beta_{02})$, where $\beta_{0m}$ are the propagation constants. Expansion of the input beam over the eigenmodes of the same density profile gives, for $n_0 = 10^{23}$ m$^{-3}$ and $R_{\text{in}} = 100$ µm, about 4% of the power in $\text{LP}_{02}$, whose weight in the wall is $\approx 10$ times that of $\text{LP}_{01}$, and $L_b \approx 4.3$ mm, which coincides with the period of the oscillations in Fig. 9. Here $kR_{\text{in}}\theta_{\text{cr}} \approx 6$, so $\text{LP}_{02}$ is nearly guided and the beats persist over the whole 30 cm. For $R_{\text{in}} = 200$ µm ($kR_{\text{in}}\theta_{\text{cr}} \approx 12$; $\text{LP}_{02}$ carries $\approx 2\%$ of the power, $L_b \approx 14$ mm) several higher modes are guided, and their interference gives an irregular pattern of lower contrast. For $R_{\text{in}} = 50$ µm ($kR_{\text{in}}\theta_{\text{cr}} \approx 3$) only the fundamental mode is guided, and the oscillations decay within $\sim 1$ cm. The initial growth of $N_l^{\text{eff}}$ for $R_{\text{in}} = 100$ µm has the same origin: the input Gaussian beam has almost no field at the wall. Note that the depth and persistence of the beats in Fig. 9 are overestimated, since absorption of the $CO_2$ laser light in the wall is neglected (assumption 4 above); the higher modes, which have more field in the wall, would be damped faster than the fundamental one, and after a few centimeters $N_l^{\text{eff}}(z)$ would become smoother. At equal peak intensity the microwave power of the hollow channel is 20–50 times lower than that of the best filled channel. However, the required $CO_2$ laser power is $\sim 250$ times lower ($\approx 13$ kW instead of $\approx 3$ MW), and the conversion efficiency $P_{\text{MW}}/P_{\text{CO}_2}$ is $\sim 1.8 \times 10^{-17}$ versus $\sim 3.5 \times 10^{-18}$, i.e. a gain of $\sim 5$. (With a density-independent $\nu = 2.4 \times 10^{12}$ s$^{-1}$ the gain would be $\sim 20$; the dense wall is penalized by electron–ion collisions.) At a lower wall density, $10^{22}$ m$^{-3}$, the penetration depth of the $CO_2$ laser light into the wall, $c/\omega_p \approx 53$ µm, is comparable to the wall thickness $d = 50$ µm. The light then leaks through the wall, and the waveguide loses it (Table 7). Since the plasma density decays in time (Section 7), the waveguide works only while the wall remains much thicker than the penetration depth, $d \gg c/\omega_p$. Therefore, either the wall must be made thick enough for the lowest density reached during the $CO_2$ laser pulse, or the wall density must be kept high during the pulse, e.g. by repeated ionization.

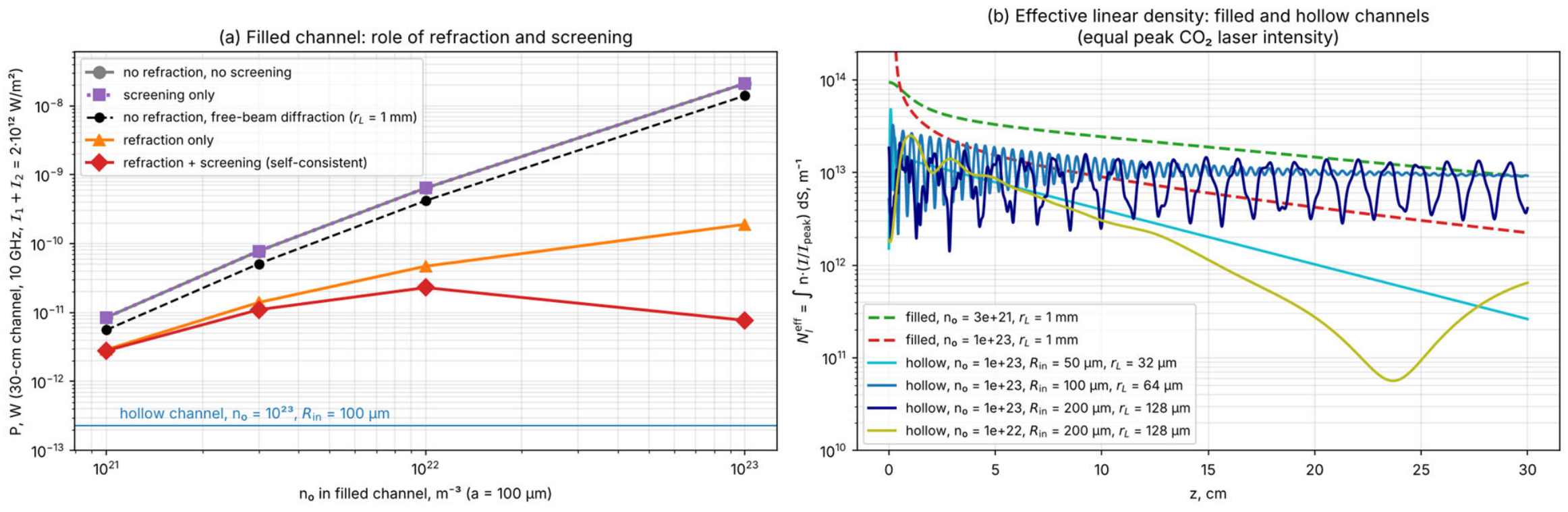

Figure 9. (a) Radiated power of a 30-cm filled channel ($a = 100$ µm, $r_L = 1$ mm) versus its density $n_0$: without refraction and screening, with screening only, without refraction but with the diffraction of the free beam (black dashed line), with refraction only, and self-consistently (refraction and screening). The horizontal line shows, for comparison, the self-consistent power of a hollow channel, $2.3 \times 10^{-13}$ W (wall density $n_0 = 10^{23}$ m$^{-3}$, $R_{\text{in}} = 100$ µm, $d = 50$ µm, beam radius $r_L = 64$ µm; Table 7), at the same peak $CO_2$ laser intensity and therefore at a $CO_2$ laser power $\approx 250$ times lower. This value refers to a single hollow-channel configuration and does not depend on the abscissa, which is the density of the filled channel. (b) Effective linear density $N_l^{\text{eff}}(z) = \int n \left(\mathcal{I}/\mathcal{I}_{\text{peak}}\right) dS$ in filled (dashed lines; Eq. (29), including the diffraction of the free beam) and hollow (solid lines) channels at equal peak $CO_2$ laser intensity (Section 6.4).

**Plasma waveguide with plasma in the core.** A plasma channel with a density minimum on the axis guides the light in the same way as an empty hollow channel, provided that the density in the core $n_{\text{core}}$ is lower than that of the wall; such profiles are produced, for example, by the hydrodynamic expansion of a laser-heated plasma column [42]. In this case the radiating electrons are mainly those of the core, where the $CO_2$ laser field is maximal, and not those of the wall. We calculated this configuration for a wall with $n_0 = 10^{23}$ $m^{-3}$ and $d = 50$ μm and for $n_{\text{core}} = 10^{21}–3 \times 10^{22}$ $m^{-3}$ ($\mathcal{I}_1 + \mathcal{I}_2 = 2 \times 10^{12}$ $W/m^2$, 10 GHz, $L = 30$ cm, $r_L = 0.64R_{\text{in}}$) by the method described above, with three changes. (i) The core and the wall are treated as two electron populations with their own collision frequencies from BOLSIG+ ($\nu \approx 1.5–2.1 \times 10^{12}$ $s^{-1}$ in the core and $3.1 \times 10^{12}$ $s^{-1}$ in the wall). Their effective linear densities enter the source of Eq. (30) with the weights $1/(\nu - i\Omega)$, and the screening term contains the sum of $N_l/(\nu - i\Omega)$ over both populations. (ii) Absorption of the $CO_2$ laser light (inverse bremsstrahlung) is included through the term $-(k/2)(n/n_c)(\nu/\omega)E$ in Eq. (27). With plasma in the core the whole beam passes through it, and the intensity absorption coefficient $(n/n_c)\nu/c$ is 0.5, 1.5, 6 and 21 $m^{-1}$ for $n_{\text{core}} = 10^{21}$, $3 \times 10^{21}$, $10^{22}$ and $3 \times 10^{22}$ $m^{-3}$, so that assumption 4 above does not apply. (iii) The screening kernel is that of a uniform cylinder of radius $R_{\text{in}}$; the thin-shell kernel at the mean wall radius changes the power by less than 7%. The other assumptions listed above are retained. The results are shown in Fig. 10.

1. The effective linear density grows with $n_{\text{core}}$ and near the entrance exceeds the limiting linear density $N_l^{\text{lim}} = 1/(4r_e)$ of a filled channel. At $z = 1$ cm, $N_l^{\text{eff}} = 2.5 \times 10^{13}$, $3.6 \times 10^{13}$, $7.2 \times 10^{13}$ and $1.5 \times 10^{14}$ $m^{-1}$ for $R_{\text{in}} = 100$ μm and $n_{\text{core}} = 10^{21}$, $3 \times 10^{21}$, $10^{22}$ and $3 \times 10^{22}$ $m^{-3}$, and $8.5 \times 10^{13}$ and $2.5 \times 10^{14}$ $m^{-1}$ for $R_{\text{in}} = 200$ μm and $n_{\text{core}} = 3 \times 10^{21}$ and $10^{22}$ $m^{-3}$. The limit (26) does not apply here, since a core with a density minimum on the axis does not expel the light but guides it.
2. Absorption limits the useful length. For $R_{\text{in}} = 100$ μm the fraction of the $CO_2$ laser power remaining at 30 cm is 0.34, 0.24, 0.05 and $\approx 0$ for the four core densities (0.41 for the empty core, because of absorption in the wall and leakage through it); at $3 \times 10^{22}$ $m^{-3}$ the beams are absorbed within $\sim 5$ cm. For $R_{\text{in}} = 200$ μm it is 0.55 and 0.14 for $n_{\text{core}} = 3 \times 10^{21}$ and $10^{22}$ $m^{-3}$.
3. The radiated power (refraction, screening and absorption included) for $R_{\text{in}} = 100$ μm is $4.2 \times 10^{-13}$, $1.3 \times 10^{-12}$, $4.0 \times 10^{-12}$ and $8.0 \times 10^{-12}$ W, i.e. 3.5–67 times more than for the empty core with absorption ($1.2 \times 10^{-13}$ W, item 4) but still below the best filled channel ($1.1 \times 10^{-11}$ W, Table 7). For $R_{\text{in}} = 200$ μm it is $2.5 \times 10^{-11}$ and $6.3 \times 10^{-11}$ W for $n_{\text{core}} = 3 \times 10^{21}$ and $10^{22}$ $m^{-3}$, i.e. 2–6 times more than the best filled channel, at a $CO_2$ laser power 60 times lower ($\approx 50$ kW instead of $\approx 3$ MW). The conversion efficiency $P_{\text{MW}}/P_{\text{CO}_2}$ is then $\approx 5 \times 10^{-16}$ and $1.2 \times 10^{-15}$, 140–350 times higher than for the filled channel. A wider core is better: it contains more electrons ($N_l \propto R_{\text{in}}^2$), and a smaller fraction of the mode reaches the absorbing wall. For $R_{\text{in}} = 50$ μm the beams leak through the wall and are absorbed, and the power with $n_{\text{core}} = 10^{22}$ $m^{-3}$ is only $1.7 \times 10^{-13}$ W.
4. With absorption included, the power of the empty-core channels of Table 7 decreases from $2.3 \times 10^{-13}$ to $1.2 \times 10^{-13}$ W for $R_{\text{in}} = 100$ μm, from $1.4 \times 10^{-13}$ to $1.1 \times 10^{-13}$ W for 200 μm and from $6.8 \times 10^{-14}$ to $4.2 \times 10^{-14}$ W for 50 μm; the values of Table 7 are therefore upper estimates. Absorption in the wall also damps the higher modes, and the beats of $N_l^{\text{eff}}(z)$ become weaker along the channel (Fig. 10(a)).

Thus, a plasma waveguide with a lower-density plasma in the core combines guiding of the $CO_2$ laser beams with a large number of driven electrons. The optimum core density is set by absorption: the absorption length $c/[(n_{\text{core}}/n_c)\nu]$ should be comparable with the channel length, which gives $n_{\text{core}} \sim (3–10) \times 10^{21}$ $m^{-3}$ for $L = 30$ cm; a denser core requires a shorter channel. As for the empty core, the calculation is static: the core and the wall decay at different rates (Section 7), and the profile must keep its density minimum on the axis during the $CO_2$ laser pulse.

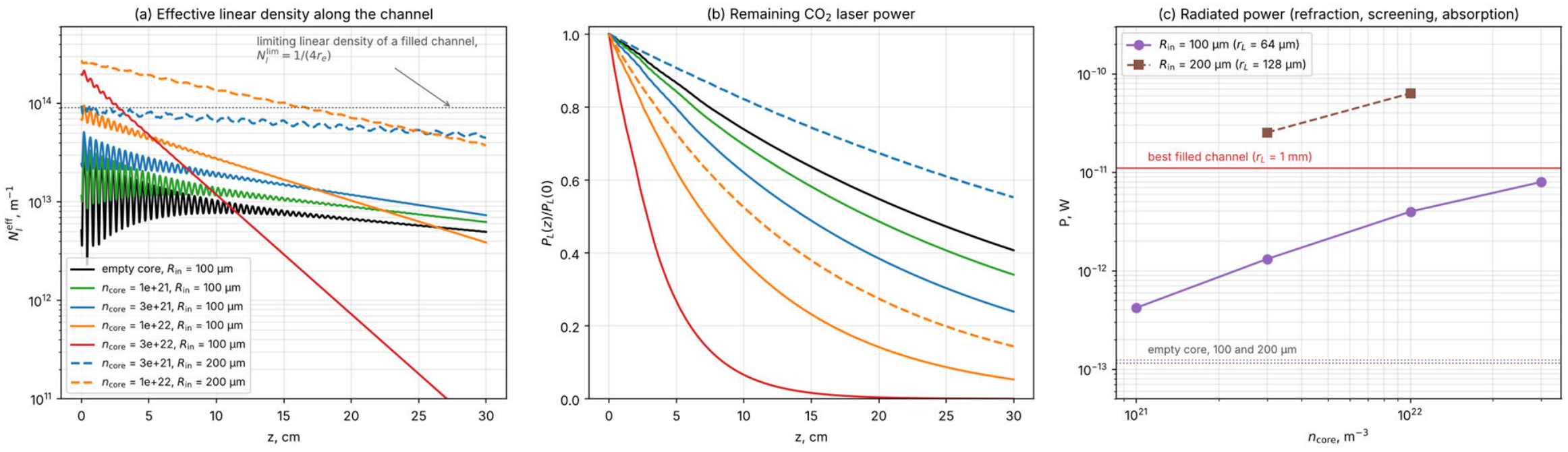

Figure 10. Plasma waveguide with plasma in the core (wall $n_0 = 10^{23}$ m$^{-3}$, $d = 50$ μm; $\mathcal{I}_1 + \mathcal{I}_2 = 2 \times 10^{12}$ W/m$^2$, 10 GHz, $L = 30$ cm, $r_L = 0.64R_{\text{in}}$; absorption of the $CO_2$ laser light included). (a) Effective linear density of the driven electrons along the channel, $N_l^{\text{eff}}(z)$ of Eq. (29), i.e. the number of electrons of the core and the wall per unit length, each weighted by the local $CO_2$ laser intensity relative to the peak intensity; solid lines: $R_{\text{in}} = 100$ μm (empty core and $n_{\text{core}} = 10^{21}$–$3 \times 10^{22}$ m$^{-3}$), dashed lines: $R_{\text{in}} = 200$ μm ($n_{\text{core}} = 3 \times 10^{21}$ and $10^{22}$ m$^{-3}$). The dotted horizontal line, $N_l^{\text{lim}} = 1/(4r_e) \approx 9 \times 10^{13}$ m$^{-1}$, where $r_e$ is the classical electron radius, is the largest effective linear density that a filled channel can reach, since at higher density it expels the $CO_2$ laser light (Eq. (26)); where a curve lies above this line, the waveguide drives more electrons than any filled channel. (b) Fraction of the $CO_2$ laser power remaining in the beams. (c) Radiated power with refraction, screening and absorption versus core density; dotted lines: empty core, solid line: best filled channel of Table 7 ($r_L = 1$ mm).

**Possible realization.** An annular plasma of the required size can be produced by a femtosecond Bessel beam of high order $m$. Such a beam is formed by a phase plate (kinoform) with the phase $k_\perp \rho + m\phi$, where $\phi$ is the azimuthal angle, or by an axicon combined with a spiral phase plate; its intensity is proportional to $J_m^2(k_\perp \rho)$ and vanishes on the axis, and the first ring ionizes the gas. Hollow plasma channels have been produced in this way in lithium vapor: a 34-mJ, 100-fs pulse with $m = 7$ and a cone angle of 4.4 mrad created an 8-cm plasma annulus with inner and outer radii of 240 and 290 μm [43]. For $R_{\text{in}} = 100$ μm and $d = 50$ μm at 800 nm the first ring of $J_m$ with $m = 5$–$7$ requires a cone angle $\theta \approx 8$–$9$ mrad. The energy per unit length of a Bessel beam does not depend on $\theta$. Indeed, the energy delivered to the axial region per unit length is $2\pi r\theta \mathcal{I}_{\text{in}}\tau$, and the peak intensity of the ring is $\mathcal{I}_r \approx 2\pi k r\theta \mathcal{I}_{\text{in}} J_{m,\text{max}}^2$, where $\mathcal{I}_{\text{in}}$ is the input intensity at the radius $r = z\theta$, $\tau$ is the pulse duration and $J_{m,\text{max}} \approx 0.35$–$0.4$ is the maximum of $J_m$; therefore, $dE/dz \approx \mathcal{I}_r \tau/(k J_{m,\text{max}}^2)$. Ionization of air to $\sim 10^{23}$ m$^{-3}$ by a 100-fs pulse requires $\mathcal{I}_r \approx 5 \times 10^{17}$ W/m$^2$, which gives $\approx 40$–$50$ mJ/m. With the losses in the phase plate and in ionization, a Ti:sapphire laser with 50–100 mJ per pulse would be needed for a 30-cm channel, and $\sim 10$ mJ for a channel a few centimeters long.

Three difficulties remain. (i) Azimuthal uniformity. The power in the first ring, $\sim 20$ GW, exceeds the critical power of self-focusing in air several times, and intense femtosecond vortices in air tend to break up into several filaments [44]. In a Bessel beam the energy crosses the ring over only $d/\theta \approx 6$ mm, and the nonlinear phase accumulated there is of order 1 rad, so that the instability should be moderate; in glass, vortex Bessel beams produce a stationary tubular plasma [45]. However, a continuous plasma tube in atmospheric air has not yet been demonstrated, and gaps in the wall would let the $CO_2$ laser light leak out (assumption 2 above). (ii) Lifetime. At 1 atm the wall density decreases from $10^{23}$ to $\sim 10^{22}$ m$^{-3}$ within 1–2 ns even with the electrons heated by the $CO_2$ laser field (Sections 6.3 and 7.3), and at $10^{22}$ m$^{-3}$ the penetration depth $c/\omega_p \approx 53$ μm is already equal to the wall thickness. The waveguide therefore works only during the first nanoseconds of a 100-ns $CO_2$ laser pulse, and the static values of Table 7 and Fig. 10 are upper estimates. This time can be extended by a thicker wall, by a train of femtosecond pulses with a spacing of $\sim 1$ ns, by a reduced gas pressure or by a short $CO_2$ laser pulse. (iii) Coupling. The $CO_2$ laser beams must be focused to $r_L = 0.64R_{\text{in}}$ on the axis and aligned with the channel to within micrometers and milliradians. Since the Bessel beam is annular in the far field, they can be launched through a mirror with a central hole, as in [43].

A core of lower density can be added by a second, weaker zero-order Bessel or Gaussian pulse, delayed by $\sim 1$ ps to avoid interference with the first one; because of the steep dependence of multiphoton ionization on the intensity, a small difference in intensity gives the required density ratio of 10–30. However, recombination is faster in the denser wall, and the density minimum on the axis disappears within $t \sim$ $1/(\beta n_{\text{core}}) \approx 1$–3 ns. Hydrodynamic channels [42], in particular those initiated by optical field ionization, are well developed in hydrogen at low pressure [46]; simulations show that meter-scale channels of this kind can be generated with about 1.2 J of laser energy per meter [47]. In atmospheric air this route is not available: a femtosecond filament heats the gas only weakly, and the plasma recombines long before the expansion forms a channel. The remaining long-lived density depressions of the neutral gas are used as air waveguides for visible light [48], but such a waveguide has denser gas in the core, and its uniform ionization would produce a plasma with a density maximum on the axis, i.e. an anti-guide for the $CO_2$ laser light. Therefore, a demonstration with a channel a few centimeters long, preferably at reduced pressure, appears realistic with existing femtosecond lasers, whereas a uniform 30-cm hollow channel in atmospheric air remains a challenge.

# 7. Air plasma kinetics in the $CO_2$ laser field

## 7.1. Electrons in the $CO_2$ laser field: BOLSIG+ calculation

The electron energy distribution was obtained with the Boltzmann solver BOLSIG+ [49] in the two-term approximation for a harmonic field of angular frequency $\omega$ ($\omega/N = 7 \times 10^{-12}$ $\text{m}^3/\text{s}$, $\lambda = 10.6$ μm; calculation by the author). Air ($N_2$:$O_2$ = 79:21) at 1 atm and 300 K was described with the cross sections of Phelps and Pitchford for $N_2$ [50] (SIGLO database) and Lawton and Phelps for $O_2$ [51] (PHELPS database), retrieved from LXCat [52]. Electron–electron and electron–ion collisions were included (BOLSIG+ Coulomb model 3) for ionization degrees $n_e/N = 10^{-6}$, $10^{-5}$, $10^{-4}$, $10^{-3}$ and $4 \times 10^{-3}$, with $E/N$ from 100 to 20 000 Td on a logarithmic grid. In BOLSIG+, $E/N$ is the rms field: the tabulated absorbed power equals $\text{Re}(\mu N)(E/N)^2$. We use

$$\frac{E}{N} = \frac{1}{N}\sqrt{\frac{\mathcal{I}_1 + \mathcal{I}_2}{\varepsilon_0 c}}, \qquad \nu_{\text{eff}} = \frac{eN}{m\,(\mu N)} \approx \nu_{en} + \nu_{ei}, \qquad P_{\text{abs}} = e\,n_e N\,\frac{P}{N}, \qquad T_e = 2/3\,\bar{\varepsilon}, \qquad (32)$$

where $\mu N$ is the mobility with the HF distribution (it governs the response at the beat frequency $\Omega \ll \omega$), $P/N$ is the absorbed power per electron normalized to $N$ in $\text{eV·m}^3/\text{s}$ (BOLSIG+ output), and the factor $e$ converts electronvolts to joules, so that the absorbed power per electron is $P_e = eN\,(P/N)$; equivalently, $P_{\text{abs}} = e\,n_e \text{Re}(\mu)E^2 = \text{Re}\,\sigma(\omega)E^2$ is the Joule heating with the HF mobility. Here $\bar{\varepsilon}$ is the mean energy. The effective (transport) collision frequency $\nu_{\text{eff}}$, denoted simply $\nu$ elsewhere in the paper, equals the sum of the electron–neutral and electron–ion frequencies to within a few percent. The electron–ion part can be written as $\nu_{ei} = k_{ei}(T_e)\,n_e$, where $k_{ei}$ is the electron–ion momentum-transfer rate coefficient; in the classical (Spitzer) form $k_{ei} \approx 2.9 \times 10^{-12} \ln\Lambda\, T_e^{-3/2}$ $\text{m}^3/\text{s}$ ($T_e$ in eV, $\ln\Lambda$ the Coulomb logarithm). In the calculation $\nu_{ei}$ is taken from the tables computed with BOLSIG+ as $\nu_{\text{eff}} - \nu_{en}$; $k_{ei}$ depends on $n_e$ only weakly, through $\ln\Lambda$ and $T_e$. The local-field approximation is justified because the electron-energy relaxation time, $\tau_\varepsilon = 1/\nu_\varepsilon \approx 5$–17 ps (Section 7.4), is much shorter than the nanosecond time scale of the kinetics; the kinetic coefficients are therefore taken at the mean intensity. The beat modulation of the intensity (period 100 ps at 10 GHz) is not averaged by the electron energy; its effect on the current is estimated in Section 7.4. In the kinetic model all coefficients are interpolated bilinearly in $\lg(E/N)$ and $\lg(n_e/N)$, so that $\nu$ and $T_e$ evolve together with $n_e(t)$.

| $\mathcal{I}_1 + \mathcal{I}_2$, $\text{W/m}^2$ | $E/N$, Td | $\bar{\varepsilon}$, eV | $\nu_{\text{eff}}$, $\text{s}^{-1}$ | $\nu_{en}$, $\text{s}^{-1}$ | $\nu_i$, $\text{s}^{-1}$ | $\nu_a$, $\text{s}^{-1}$ |
| --- | --- | --- | --- | --- | --- | --- |
| $2 \times 10^{12}$ | 1100 | 0.60 (0.84) | $3.1 \times 10^{12}$ ($1.7 \times 10^{12}$) | $1.6 \times 10^{12}$ | $\sim 10^{-3}$ (7) | $3.4 \times 10^7$ |
| $10^{13}$ | 2460 | 0.97 (1.14) | $3.4 \times 10^{12}$ ($2.2 \times 10^{12}$) | $2.3 \times 10^{12}$ | $1.7 \times 10^4$ ($6.9 \times 10^5$) | $2.3 \times 10^7$ |
| $2.5 \times 10^{13}$ | 3880 | 1.95 (1.93) | $3.9 \times 10^{12}$ ($2.5 \times 10^{12}$) | $3.1 \times 10^{12}$ | $1.8 \times 10^7$ ($4.3 \times 10^7$) | $5.1 \times 10^7$ |
| $5 \times 10^{13}$ | 5490 | 3.4 (3.0) | $4.1 \times 10^{12}$ ($2.9 \times 10^{12}$) | $3.7 \times 10^{12}$ | $5.0 \times 10^8$ ($4.8 \times 10^8$) | $1.4 \times 10^8$ |

Table 8. Electron parameters in the $CO_2$ laser field from BOLSIG+ for $n_e = 10^{23}$ $\text{m}^{-3}$ ($n_e/N = 4 \times 10^{-3}$); in parentheses, for a low ionization degree ($10^{-6}$), where electron–ion collisions are negligible. $\nu_a$ is the sum of dissociative (BOLSIG+) and three-body ([53], Section 7.2) attachment at $T = 300$ K. $E/N$ is calculated with $N = 2.5 \times 10^{25}$ $\text{m}^{-3}$, the gas density of the BOLSIG+ input; at exactly 1 atm and 300 K, $N = 2.45 \times 10^{25}$ $\text{m}^{-3}$ and $E/N$ is 2% higher.

Compared with the previous effective-field model with dc swarm fits [54], BOLSIG+ predicts weaker heating at $2 \times 10^{12}$ W/m$^2$ ($\nu_{en} \approx 1.6 \times 10^{12}$ s$^{-1}$ and $T_e \approx 0.4$ eV instead of $2.4 \times 10^{12}$ s$^{-1}$ and 0.75 eV), but at $n_e = 10^{23}$ m$^{-3}$ electron–ion collisions add almost as much, and $\nu_{\text{eff}} \approx 3.1 \times 10^{12}$ s$^{-1}$, of the same order as the value implicit in [1]. With increasing intensity $\nu$ grows more slowly than in the previous model. Ionization balances attachment ($\nu_i = \nu_a$) at $\mathcal{I}_1 + \mathcal{I}_2 \approx 2.9 \times 10^{13}$ W/m$^2$ for a low ionization degree and $3.3 \times 10^{13}$ W/m$^2$ for $n_e/N = 4 \times 10^{-3}$ ($E/N \approx 4200–4450$ Td, $\bar{\varepsilon} \approx 2.2–2.5$ eV), close to the known $CO_2$-laser breakdown threshold of air [55]. In the working range ($E/N = 1100–5500$ Td) the Coulomb logarithm is only 2.5–6.5 (2.5–5 at $n_e/N = 4 \times 10^{-3}$; it approaches 1 for weak heating), so the plasma is nearly non-ideal and the classical treatment of electron–ion collisions is approximate.

**Margin to breakdown.** The threshold above refers to the mean intensity $\mathcal{I}_1 + \mathcal{I}_2$ and to a vibrationally unexcited gas; the actual margin is smaller for two reasons. (i) Beats. For equal beams with parallel polarizations the instantaneous intensity oscillates between 0 and $2(\mathcal{I}_1 + \mathcal{I}_2)$ at the beat frequency. The frequency of linear energy relaxation of the electrons, $\nu_\varepsilon = 2P_e/(d\bar{\varepsilon}/d\ln E)$ (Section 7.4), is $(0.6–1.4) \times 10^{11}$ s$^{-1}$ at $2 \times 10^{12}$ W/m$^2$ and $(1.3–2) \times 10^{11}$ s$^{-1}$ at $10^{13}$ W/m$^2$, i.e. comparable to or larger than $\Omega = 6.3 \times 10^{10}$ s$^{-1}$ at 10 GHz. Therefore, at $f_0 \lesssim 10–30$ GHz the electron energy largely follows the beat. Since $\nu_i$ depends steeply on the field, the ionization rate averaged over the beat period is determined by the maxima. In the quasi-stationary limit (electrons follow the instantaneous intensity; Table 8 interpolated in $\lg \mathcal{I}$) the period-averaged $\nu_i$ reaches $\nu_a$ already at $\mathcal{I}_1 + \mathcal{I}_2 \approx 1.7 \times 10^{13}$ W/m$^2$, and at $10^{13}$ W/m$^2$ $\langle \nu_i \rangle / \nu_a \approx 0.2$ instead of 0.03. At $f_0 \gtrsim 100$ GHz the electrons respond to the mean intensity, and the threshold of Table 8 applies. (ii) Vibrational excitation. The 0.2–0.75 eV per molecule stored in vibrations at $10^{13}–2.5 \times 10^{13}$ W/m$^2$ (Section 7.3) raises the tail of the distribution through superelastic collisions and opens stepwise and associative ionization. Both effects lower the threshold, and they grow during the pulse; neither is included in the tables computed with BOLSIG+ ($T_v = 300$ K). In addition, aerosol particles in unfiltered air can initiate breakdown below the threshold of clean air [55]. Note that the seed plasma does not lower the avalanche threshold, since growth still requires $\nu_i > \nu_a$, but it removes the statistical delay: once the threshold is exceeded in the beat maxima, the avalanche starts immediately from $n_e \sim 10^{23}$ m$^{-3}$. Thus, $10^{13}$ W/m$^2$ should be regarded as an upper limit whose safety has to be verified experimentally, and $\mathcal{I}_1 + \mathcal{I}_2 \lesssim (3–5) \times 10^{12}$ W/m$^2$ is recommended for reliable operation. At these intensities less than $\sim 0.1$ eV per molecule is stored in vibrations, and $\langle \nu_i \rangle / \nu_a \lesssim 5 \times 10^{-3}$ even with the beat modulation.

## 7.2. Kinetic scheme

Species: e, $N_2^+$, $O_2^+$, $N_4^+$, $O_4^+$, $O_2^+N_2$, $O_2^-$ (including $O_3^-$), $O^-$. Ion–molecule and recombination rate constants follow Kossyi et al. [53] (Appendix B; see also [56]). From the tables computed with BOLSIG+ we take the mean energy, the mobility, the ionization rate constants of $N_2$ (15.6 eV) and $O_2$ (12.06 eV) separately (so that ionization feeds $N_2^+$ and $O_2^+$ directly), the dissociative attachment rate constant and the absorbed power with its partition among loss channels. Three-body attachment e + $O_2$ + M is effectively absent in BOLSIG+ (the Phelps cross section is normalized to a reference gas density); for this reason it is taken from [53] with $T_e$ from BOLSIG+. The balance and energy equations are

$$\frac{dn_k}{dt} = \sum_r (\nu_{rk}^+ - \nu_{rk}^-) R_r, \qquad \frac{d\mathcal{E}}{dt} = P_{\text{abs}}, \qquad \frac{dT}{dt} = \frac{f_{\text{heat}}}{5/2\, k_B N} \frac{d\mathcal{E}}{dt}, \qquad (33)$$

where $\mathcal{E}$ is the energy absorbed from the $CO_2$ laser field per unit volume, and the prompt heating fraction $f_{\text{heat}} = (P_{\text{el}} + P_{ei} + P_{\text{rot}})/P_{\text{abs}}$ (elastic, electron–ion and rotational losses) is only 0.2–1%: nearly all absorbed energy is stored in $N_2$ and $O_2$ vibrations. Initial conditions: $n_e = n_0 = 10^{23}$ m$^{-3}$, 80% $O_2^+$ and 20% $N_2^+$ (multiphoton ionization by a femtosecond pulse proceeds mainly via $O_2$), $T = 300$ K, $CO_2$ laser pulse with a flat top of 100 ns.

**Atoms and $NO^+$.** The basic scheme does not contain the atoms O and N, the molecule NO and the ions $O^+$ and $NO^+$. The only channel that forms $NO^+$ without products of dissociation, $O_2^+ + N_2 \rightarrow NO^+ + NO$, has the rate constant $\sim 10^{-17}$ cm$^3$/s [53] and a characteristic time of $\sim 5$ ms, whereas $O_2^+$ is converted into $O_4^+$ within $\sim 10$ ns. The other channels require O, N or NO. To check the importance of these species, the scheme was extended by O, N, NO, $O^+$ and $NO^+$ with the rate constants of [53]: formation of $NO^+$ ($O_2^+$ + N, $O_2^+$ + NO, $N_2^+$ + O, $N_2^+$ + NO, $N_4^+$ + NO, $O^+$ + $N_2$, $O^+$ + NO), charge transfer involving O and $O^+$, dissociative recombination of $NO^+$, associative detachment ($O^-$ + O, $O^-$ + N, $O^-$ + NO, $O_2^-$ + O) and the neutral reactions N + $O_2$, N + NO and atom recombination. The sources of atoms were taken as upper estimates: electron-impact dissociation of $O_2$ (6.0 and 8.4 eV channels) and $N_2$ (11–13 eV channels) from the tables computed with BOLSIG+, quenching of electronically excited $N_2$ by $O_2$ with formation of two O atoms, taken as instantaneous, dissociative attachment, dissociative recombination of $O_2^+$ and $N_2^+$, and ionization of O with the rate coefficient of $O_2$. The results are given in Section 7.3, item 6.

## 7.3. Results

| $\mathcal{I}_1 + \mathcal{I}_2$, W/m$^2$ | $n_e$(1 ns), m$^{-3}$ | $n_e$(10 ns) | $n_e$(100 ns) | Absorbed, eV/molecule | $T$(100 ns), K |
|---|---|---|---|---|---|
| 0 (no $CO_2$ lasers) | $6 \times 10^{19}$ | $1 \times 10^{19}$ | $2 \times 10^{16}$ | – | 300 |
| $2 \times 10^{12}$ | $1.1 \times 10^{22}$ | $4.8 \times 10^{20}$ | $7.6 \times 10^{18}$ | 0.02 | 301 |
| $10^{13}$ | $1.7 \times 10^{22}$ | $6.4 \times 10^{20}$ | $7.4 \times 10^{18}$ | 0.19 | 304 |
| $2.5 \times 10^{13}$ | $2.4 \times 10^{22}$ | $9.6 \times 10^{20}$ | $1.3 \times 10^{19}$ | 0.75 | 312 |
| $5 \times 10^{13}$ (above threshold) | $3.3 \times 10^{22}$ | $5.5 \times 10^{21}$ | $6.9 \times 10^{21}$ | 11 | 410 |

Table 9. Electron density, absorbed energy and gas temperature (BOLSIG+ electron coefficients).

The time dependences of the electron density, of the microwave power and of the ion composition are shown in Fig. 11.

1. Below threshold there is no avalanche: an electron absorbs $\approx 18$ eV/ns at $2 \times 10^{12}$ W/m$^2$ and $n_e = 10^{23}$ m$^{-3}$ (BOLSIG+; $\approx 9$ eV/ns at a low ionization degree), but this energy goes into vibrational excitation, and the mean electron energy is determined by the balance with losses. Above threshold ($5 \times 10^{13}$ W/m$^2$) the density grows again after the initial decay, to $\sim 7 \times 10^{21}$ m$^{-3}$ at 100 ns.
2. Hot electrons preserve the plasma: at 1 ns $n_e$ is $\sim 200$–$400$ times higher than without the field (180–280 times at $2 \times 10^{12}$–$10^{13}$ W/m$^2$ and $\approx 400$ times at $2.5 \times 10^{13}$ W/m$^2$). The ions are mostly $O_2^+$ (~90%) at 1 ns, are converted into $O_4^+$ by 10 ns (~85%) and practically completely (99%) by 100 ns, since the gas stays cold and the cluster ions are not destroyed. The field-free curve is a lower bound because it assumes $T_e = 300$ K from $t = 0$ (three-body recombination overestimated). This is the mechanism of long-lived laser-induced plasma guides [57, 58].
3. Attachment becomes noticeable at the end of the pulse: at $10^{13}$ W/m$^2$ the negative-ion density at 100 ns is $\sim 0.6$ of the electron density; detachment is not activated in the cold gas.
4. Gas heating is small: below threshold $T$ rises by only 1–12 K in 100 ns ($f_{\text{heat}} < 1\%$), but the absorbed energy of 0.02–0.75 eV per molecule is stored in vibrations. Above threshold it reaches $\sim 10$ eV per molecule, which leads to vibrational–translational relaxation, the overheating instability and a spark at later times; the 0D model is not applicable there. At 0.2–0.75 eV per molecule superelastic collisions and stepwise ionization from vibrationally excited molecules become important, whereas the tables computed with BOLSIG+ assume an unexcited gas ($T_v = 300$ K).
5. Depletion of the beams by a thin channel: $-(1/P_L)dP_L/dz = 2\sigma(\omega)(a/r_L)^2/\varepsilon_0 c \approx 2.1$–$2.8$ m$^{-1}$ (with $\nu = 3.1$–$4.1 \times 10^{12}$ s$^{-1}$ from Table 8), where $P_L$ is the beam power and $\sigma(\omega) \approx \varepsilon_0 \omega_p^2 \nu/\omega^2$ the plasma conductivity at the laser frequency, at $n_0 = 10^{23}$ m$^{-3}$ and $r_L = 1$ mm, which matters only if the density is sustained.
6. Atoms and $NO^+$ (extended scheme, Section 7.2). Atomic oxygen accumulates to $\sim 10^{17}$ cm$^{-3}$ ($\sim 10^{18}$ cm$^{-3}$ at $2.5 \times 10^{13}$ W/m$^2$), mainly from the dissociative recombination of the initial $O_2^+$ ions and from dissociative attachment. The fraction of $NO^+$ among positive ions is 2–3% at 10 ns and 12–13% at 100 ns for $\mathcal{I}_1 + \mathcal{I}_2 = 2 \times 10^{12}$–$10^{13}$ W/m$^2$, and 14% and 23% at $2.5 \times 10^{13}$ W/m$^2$; $NO^+$ is formed mainly through $O_2^+$ + N and $N_2^+$ + O. The $NO^+$ ions themselves change the electron density only slightly. The main effect is associative detachment $O^- + O \rightarrow O_2 + e$, which returns the attached electrons. For $2 \times 10^{12}$–$10^{13}$ W/m$^2$ the electron density increases by 5% at 10 ns and by a factor of 1.4–1.5 at 100 ns; at $2.5 \times 10^{13}$ W/m$^2$ it increases by a factor of 1.4 at 10 ns and up to $\sim 7$ at 100 ns (3.5 without the instantaneous quenching of excited $N_2$ and the ionization of O, which are upper estimates). Since the microwave signal is emitted within the first 7–9 ns (Section 8.2), its energy with refraction and screening changes by only 2% for $2 \times 10^{12}$–$10^{13}$ W/m$^2$; at $2.5 \times 10^{13}$ W/m$^2$ it increases by 20% and the signal becomes longer (90% of the energy within 16 ns instead of 9 ns). The results of Tables 9, 11 and 12, obtained with the basic scheme, are therefore retained, but at the end of the pulse atomic oxygen noticeably slows down the decay of the plasma.

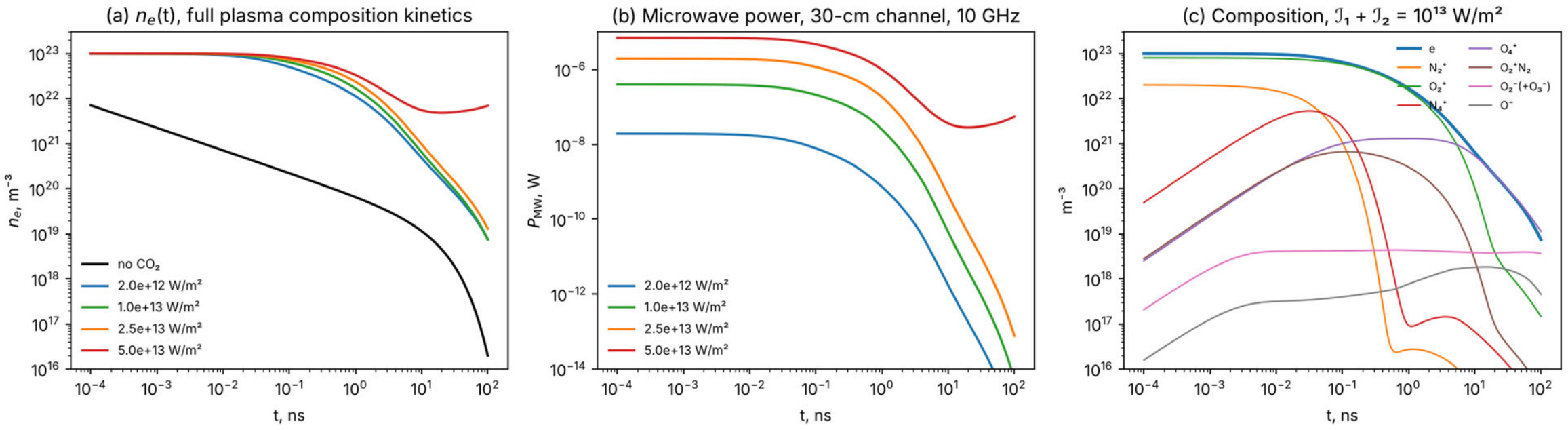

Figure 11. Full plasma composition kinetics computed with BOLSIG+ electron rate coefficients: (a) electron density for several total $CO_2$ laser intensities, including $5 \times 10^{13}$ $W/m^2$ above threshold; (b) microwave power of a 30-cm sharp channel at 10 GHz without the refraction correction; (c) ion composition at $10^{13}$ $W/m^2$.

## 7.4. Thermal (electron-pressure) force at the beat frequency

The calculations of Sections 4–6 and 8–12 retain only the beat ponderomotive force. However, in a collisional plasma the beat also modulates the heating of the electrons. The absorbed power is proportional to the instantaneous intensity $\mathcal{I}_1 + \mathcal{I}_2 + 2\sqrt{\mathcal{I}_1\mathcal{I}_2}\cos(\Omega t - \mathbf{q}\cdot\mathbf{r})$, and the energy relaxation frequency of the electrons is comparable with $\Omega$ (Section 7.1). Therefore, the mean electron energy acquires a component $\delta\bar{\varepsilon}\, e^{i(\mathbf{q}\cdot\mathbf{r}-\Omega t)}$ with the same wave vector as the ponderomotive force. In the drift–diffusion form the electron flux along the channel is $\Gamma = -\mu n E_z - \partial(Dn)/\partial z$; for a density uniform along $z$ it contains the term $-n\,\partial D/\partial z$, an additional drift caused by the gradient of the electron diffusion coefficient (for a Maxwellian distribution and constant $\mu$ this is the electron-pressure force $\propto -\nabla T_e$). The corresponding equivalent field is $E_{\text{th}} = q_z \delta D/\mu$. It should be compared with $E_{\text{eff}} = q_z U_p$, where $U_p = E_{\text{eff}}/q_z = (e/m)(\mathcal{I}_1\mathcal{I}_2)^{1/2}/(\varepsilon_0 c\,\omega_1\omega_2)$ is the beat ponderomotive potential expressed in volts ($U_p = 2.1$ mV for $\mathcal{I}_1 = \mathcal{I}_2 = 10^{12}$ $W/m^2$). Both forces have the same luminal structure $e^{i(q_z z-\Omega t)}$, so the electrodynamics of Sections 4–6 applies to their sum. This thermal nonlinearity is well known: in a weakly ionized collisional plasma it exceeds the striction (ponderomotive) nonlinearity by a factor of the order of the inverse fraction of energy lost by an electron per collision [59].

We estimated $\delta D$ in the local mean-energy approximation using the tables computed with BOLSIG+ in Section 7.1. The mean energy obeys $d\bar{\varepsilon}/dt = P_e - L_\varepsilon(\bar{\varepsilon})$ with $P_e = E^2 g_\varepsilon(\bar{\varepsilon})$, where $P_e$ is the absorbed power per electron and $L_\varepsilon$ the energy loss, determined mainly by inelastic collisions (rotational, vibrational and electronic excitation of the molecules), both taken along the stationary solution as functions of $\bar{\varepsilon}$; the transport coefficients $\mu N$ and $DN$ are also functions of $\bar{\varepsilon}$. Here $E^2$ is the square of the $CO_2$ laser field averaged over the optical period but not over the beat period, $E^2 = \mathcal{I}(t)/(\varepsilon_0 c)$ with $\mathcal{I}(t) = \mathcal{I}_1 + \mathcal{I}_2 + 2\sqrt{\mathcal{I}_1\mathcal{I}_2}\cos(\Omega t - \mathbf{q}\cdot\mathbf{r})$, so that the beat enters the energy balance through $E^2$. For a given distribution function the absorbed power is quadratic in the field, and $g_\varepsilon$ is the high-frequency conductivity per electron; in the Drude limit $g_\varepsilon = e^2\nu/[m(\nu^2 + \omega^2)]$, whereas BOLSIG+ averages over the computed distribution. The nonlinearity of the balance therefore enters only through $\bar{\varepsilon}$.

Equation (34) below is obtained as follows. In the stationary state $E^2 g_\varepsilon(\bar{\varepsilon}_0) = L_\varepsilon(\bar{\varepsilon}_0)$. The beat modulates the square of the field, $E^2 \to E^2[1 + \eta_b\cos(\Omega t - \mathbf{q}\cdot\mathbf{r})]$, where $\eta_b = 2\sqrt{\mathcal{I}_1\mathcal{I}_2}/(\mathcal{I}_1 + \mathcal{I}_2)$ is the depth of the beat modulation ($\eta_b = 1$ for equal beams), and we seek $\bar{\varepsilon} = \bar{\varepsilon}_0 + \text{Re}\left[\delta\bar{\varepsilon}\, e^{i(\mathbf{q}\cdot\mathbf{r}-\Omega t)}\right]$. Linearization of the energy balance gives

$$\frac{d\,\delta\bar{\varepsilon}}{dt} = \eta_b P_e - \nu_\varepsilon\,\delta\bar{\varepsilon}, \qquad \nu_\varepsilon = \frac{dL_\varepsilon}{d\bar{\varepsilon}} - E^2\frac{dg_\varepsilon}{d\bar{\varepsilon}},$$

where $\nu_\varepsilon$ is the frequency of linear energy relaxation. Differentiation of the stationary condition with respect to $\ln E$ gives $2E^2 g_\varepsilon = \nu_\varepsilon\, d\bar{\varepsilon}/d\ln E$, i.e. $\nu_\varepsilon = 2P_e/(d\bar{\varepsilon}/d\ln E)$, which expresses $\nu_\varepsilon$ through the tables computed with BOLSIG+. With $d/dt \to -i\Omega$ we obtain $\delta\bar{\varepsilon} = \eta_b P_e/(\nu_\varepsilon - i\Omega)$, or, with the expression for $\nu_\varepsilon$,

$$\delta\bar{\varepsilon} = \frac{\eta_b}{2}\,\frac{d\bar{\varepsilon}}{d\ln E}\,\frac{\nu_\varepsilon}{\nu_\varepsilon - i\Omega}, \qquad \nu_\varepsilon = \frac{2P_e}{d\bar{\varepsilon}/d\ln E}, \qquad \eta_b = \frac{2\sqrt{\mathcal{I}_1\mathcal{I}_2}}{\mathcal{I}_1 + \mathcal{I}_2}, \qquad (34)$$

In Eq. (34) $E$ is the stationary rms $CO_2$ laser field, $E = [(\mathcal{I}_1 + \mathcal{I}_2)/\varepsilon_0 c]^{1/2}$ ($E/N$ of Section 7.1), and the derivatives with respect to $\ln E$ are taken along the stationary BOLSIG+ solution at fixed $N$. The ratio of the two forces is

$$\mathcal{R} \equiv \frac{E_{\text{th}}}{E_{\text{eff}}} = \frac{\eta_b}{2U_p}\,\frac{d(DN)/d\ln E}{\mu N}\,\frac{\nu_\varepsilon}{\nu_\varepsilon - i\Omega}. \qquad (35)$$

Since the energy losses grow steeply with energy (rotational and vibrational excitation), $d\bar{\varepsilon}/d\ln E \approx 0.25$ eV at $2 \times 10^{12}$ W/m$^2$ is much smaller than $\bar{\varepsilon} \approx 0.6$ eV, and $\nu_\varepsilon$ is several times larger than the estimate $P_e/\bar{\varepsilon}$. The results are given in Table 10.

| $\mathcal{I}_1 + \mathcal{I}_2$, W/m$^2$ | $n_e/N$ | $\bar{\varepsilon}$, eV | $\nu_\varepsilon$, s$^{-1}$ | $\delta T_e$ ($\Omega \ll \nu_\varepsilon$), meV | $\lvert\mathcal{R}\rvert$: 10 / 30 / 100 / 300 GHz | $\arg(1 + \mathcal{R})$: 10 / 100 GHz |
| --- | --- | --- | --- | --- | --- | --- |
| $2 \times 10^{12}$ | $4 \times 10^{-3}$ | 0.60 | $1.4 \times 10^{11}$ | 85 | 32 / 21 / 7.6 / 2.6 | 24° / 70° |
| $2 \times 10^{12}$ | $10^{-5}$ | 0.78 | $6.1 \times 10^{10}$ | 97 | 13 / 6.0 / 1.9 / 0.6 | 43° / 58° |
| $10^{13}$ | $4 \times 10^{-3}$ | 0.97 | $2.0 \times 10^{11}$ | 298 | 20 / 15 / 6.2 / 2.2 | 17° / 64° |
| $10^{13}$ | $10^{-5}$ | 1.11 | $1.3 \times 10^{11}$ | 310 | 8.8 / 5.5 / 1.9 / 0.7 | 24° / 54° |

Table 10. Thermal force relative to the ponderomotive force, Eqs. (34)–(35), for equal beams ($\eta_b = 1$). $\delta T_e = 2/3\,\delta\bar{\varepsilon}$ is the quasi-static amplitude of the electron temperature modulation; $U_p = 2.1$ mV at $2 \times 10^{12}$ W/m$^2$ and 10.5 mV at $10^{13}$ W/m$^2$.

The temperature modulation does not have to propagate with the beat pattern. Each element of the channel is heated by the local intensity, which oscillates at the frequency $\Omega$ with the phase $-q_z z$ set by the optical fields arriving there, and the mean energy responds locally, with the amplitude and the delay given by the factor $\nu_\varepsilon/(\nu_\varepsilon - i\Omega)$ in Eq. (34). The modulation of $T_e$ is therefore a pattern of phases of local oscillations, like the current wave of Section 4: its phase velocity $\Omega/q_z \approx c$, which may also exceed $c$ (Section 5.5), carries neither energy nor information along the channel. The only condition is temporal. At 10 GHz $|\nu_\varepsilon/(\nu_\varepsilon - i\Omega)| = 0.7$–0.95, i.e. the temperature nearly follows the beat, whereas at 100 and 300 GHz this factor is 0.1–0.3 and 0.03–0.1; this is the origin of the decrease of $|\mathcal{R}|$ with frequency in Table 10. The gradient of $T_e$ along the channel, $iq_z\delta T_e$, arises because neighboring elements are at different phases of the same local oscillation. Since the ponderomotive force is the gradient of a quantity with the same phase, $\mathcal{R}$ does not depend on $q_z$ or on the phase velocity. The spatial locality of the response is checked below.

A solution of the nonlinear energy equation with the full modulation (the intensity oscillating between 0 and $2(\mathcal{I}_1 + \mathcal{I}_2)$) changes $|\mathcal{R}|$ by less than 10%. Electron heat conduction does not smooth the temperature modulation: with the energy diffusion coefficient $D_\varepsilon \approx 0.04$–0.1 m$^2$/s (BOLSIG+), an electron diffuses during the energy relaxation time only over $\ell_T = (D_\varepsilon/\nu_\varepsilon)^{1/2} \approx 0.5$–1.3 µm. This is much smaller than all relevant scales of the problem: $\lambda_\Omega/2\pi$ (4.8 mm at 10 GHz, 0.16 mm at 300 GHz), the transverse scale of the fringes $1/(k\alpha)$ (0.17–0.56 mm), the channel radius and the skin depth $c/\omega_p \approx 17$ µm; heat conduction becomes important only for micron-scale lattices such as the counter-propagating geometry of Section 5.5. For $\Omega \ll \nu_\varepsilon$ the ratio does not depend on the frequency, since both forces are gradients of the same pattern. For $\Omega \gg \nu_\varepsilon$ the thermal field no longer depends on the frequency, whereas $E_{\text{eff}} \propto \Omega$ (Eq. 5), so that $|\mathcal{R}|$ decreases as $\nu_\varepsilon/\Omega$. The thermal force lags the ponderomotive force by $\arctan(\Omega/\nu_\varepsilon)$ but acts in the same direction (both push the electrons out of the regions of higher intensity), so that $|1 + \mathcal{R}| > 1$ at all frequencies.

Three consequences follow.

1. The results that depend on the structure of the drive rather than on its amplitude are unchanged: the compensation of the longitudinal field and the screening (Section 4), the radiation patterns (Section 5), the limiting linear density and the optimum density (Section 6) and the temporal shape (Section 8). The amplitude of the current is multiplied by $|1 + \mathcal{R}(t)|$, which varies with $n_e(t)$ through $\nu_\varepsilon$ and $n_e/N$. For the 30-cm channel at 10 GHz with refraction and screening (Table 12) the calculation with the kinetics and the drive $a_0[1 + \mathcal{R}(t)]$ gives a pulse energy of $3.4 \times 10^{-17}$ J at $2 \times 10^{12}$ $W/m^2$ (380 times more) and $3.1 \times 10^{-16}$ J at $10^{13}$ $W/m^2$ (170 times more). The powers and energies obtained with the ponderomotive drive alone are therefore lower bounds. The modulation of the recombination rate through $T_e$ produces in addition a grating of the electron density; within the first $\sim 0.1$ ns its force is comparable with the thermal one, but it decreases with $n_e$ and changes the energy by less than 1%.

2. The frequency dependence changes. At $2 \times 10^{12}$ $W/m^2$ the power factor $|1 + \mathcal{R}|^2$ is $(2\text{–}11) \times 10^2$ at 10 GHz, but only 5–60 at 100 GHz and 1–8 at 300 GHz. With the thermal force the gain of 30–300 GHz over 10 GHz (Eq. (37), Table 14) is reduced from 10–600 to $\sim$ 2–5.
3. The phase of the current is shifted by $\arg(1 + \mathcal{R})$, i.e. by 17–43° at 10 GHz and 54–70° at 100 GHz, and the shift changes during the pulse together with $\nu_\varepsilon$ and $n_e/N$. The phase relation of Section 12, Eq. (38), and the inversion of Section 12.2, which neglect the thermal force, must therefore be extended by a model of $\nu_\varepsilon(t)$. Conversely, the phase then contains information on the energy relaxation of the electrons.

These estimates rest on the two-term BOLSIG+ solution, the local mean-energy approximation and a vibrationally unexcited gas ($T_v = 300$ K). A nonstationary solution of the Boltzmann equation may change $\nu_\varepsilon$ by up to a factor of $\sim 2$, but not the order of magnitude of $\mathcal{R}$. A self-consistent calculation of the current with the thermal force, which requires the coupled energy equation and changes the absolute powers, the frequency dependence and the phase model of the diagnostics, is left for separate work. In the rest of this paper the drive is the ponderomotive force alone, and all powers and energies refer to it.

# 8. Temporal shape, spectrum and pulse energy

## 8.1. Envelope and spectrum

Here $I(z,t) = I_0(t)g(z)e^{i(q_z z - \Omega t)}$ with the Gaussian overlap of the beams, $g(z) = e^{-z^2/\ell^2}$, where $\ell = \sqrt{2}\, r_L/\alpha = 0.47$ m is the overlap length for $r_L = 1$ mm and $\alpha = 3$ mrad (Section 5.4; the power does not depend on $\ell$ for $k_0\ell \gg 1$, Eq. (19), and $\ell$ affects only the cone angle and the width of the pattern), and the amplitude of the current is $|I_0(t)| \propto n_e(t)/\sqrt{\nu(t)^2 + \Omega^2}$ (refraction neglected, $D = 1$). The envelope follows the plasma adiabatically, since $n_e$ and $\nu$ change over nanoseconds, much longer than $1/\Omega$; $\nu$ decreases with $n_e$ as electron–ion collisions weaken (at $10^{13}$ $W/m^2$, from $3.4 \times 10^{12}$ to $2.2 \times 10^{12}$ $s^{-1}$ in 100 ns). As a result, the current decays slightly more slowly than the density. Thus $I_0(t) = I_0(0)h(t)$, and the instantaneous total radiated power (averaged over the microwave period) is $P(t) = Z_0 I_0^2(0)h^2(t)/8$ for a Gaussian envelope, with $h \approx n_e(t)/n_0$. For purely recombinative decay $W \approx P(0)/(\beta n_0)$: the energy grows as $n_0$, while the signal duration (inverse linewidth) scales as $1/n_0$. If the femtosecond seed co-propagates with the beams, $n_e(z,t) = n_e(t - z/c)$ and the current depends only on $\tau = t - z/c$:

$$
\begin{aligned}
I(z,t) = I_0(0)h(\tau)e^{-i\Omega\tau} \;\Rightarrow\; I(z,\omega) = \tilde{I}(\omega)e^{i\omega z/c}, \qquad & \frac{dW}{df} \\
& = \frac{Z_0}{8}\left|\int_0^{\tau_p} I_0(0)h(t)e^{2\pi i(f - f_0)t}dt\right|^2. \qquad (36)
\end{aligned}
$$

Here $\tau_p$ is the $CO_2$ laser pulse duration.

In Eq. (36) every spectral component of the current has the spatial phase $e^{i\omega z/c}$, i.e. it travels along the channel at the speed of light whatever its frequency. Each component therefore radiates as a luminal traveling-wave antenna (Section 5.3), into a cone whose angle varies across the line only as $f^{-1/2}$, and the radiated spectrum is that of the envelope $h(t)$ shifted to the beat frequency $f_0 = \Omega/2\pi$; it is practically the same in all directions.

The situation is different if the channel is ionized simultaneously along its whole length, e.g. by side illumination. Then $n_e$ depends on $t$ only, $I(z,t) = I_0(0)h(t)e^{i(qz-\Omega t)}$ with $q = \Omega/c$, and $I(z,\omega) = \tilde{I}(\omega)e^{iqz}$: the spatial phase is set by the beat pattern and is the same for all frequencies. A component of frequency $f$ then travels along the channel with the phase velocity $\omega/q = cf/f_0$, which is superluminal for $f > f_0$ and subluminal for $f < f_0$. Its far field is proportional to $\int I\, e^{i(q-k\cos\theta)z}dz$, $k = \omega/c$, and the contributions of all elements of the channel add in phase at the Cherenkov angle $\cos\theta = q/k = f_0/f$. For $f > f_0$ this angle is real, $\theta \approx [2(f - f_0)/f_0]^{1/2}$ at small detuning (about 8° for $f - f_0 = 100$ MHz and 26° for 1 GHz at $f_0 = 10$ GHz), and these components are radiated coherently from the whole channel, as by a superluminal Cherenkov source. For $f < f_0$ phase matching is impossible ($\cos\theta > 1$), and only the ends and the inhomogeneities of the channel radiate. Two consequences follow. First, an angular chirp: a receiver at the angle $\theta$ sees mainly the frequency $f \approx f_0(1 + \theta^2/2)$, so that the observed spectrum depends on the direction. Second, an asymmetric line, with enhanced high-frequency and suppressed low-frequency wings. The co-propagating seed avoids both effects, and it is assumed throughout this paper.

| Case | $\mathcal{I}_1 + \mathcal{I}_2$, $W/m^2$ | FWHM | Width at −10 dB | Width at −20 dB | Band containing 50% of energy | Band containing 90% of energy | Time to emit 90% of energy | $W$, J |
| --- | --- | --- | --- | --- | --- | --- | --- | --- |
| 10 GHz, no refraction | $2 \times 10^{12}$ | 88 MHz | 0.54 GHz | 2.8 GHz | 0.27 GHz | 2.0 GHz | 1.5 ns | $1.5 \times 10^{-18}$ |
| 10 GHz, no refraction | $10^{13}$ | 97 MHz | 0.57 GHz | 2.5 GHz | 0.26 GHz | 1.7 GHz | 1.5 ns | $4.4 \times 10^{-17}$ |
| 10 GHz, no refraction | $2.5 \times 10^{13}$ | 83 MHz | 0.48 GHz | 2.1 GHz | 0.22 GHz | 1.5 GHz | 1.8 ns | $2.8 \times 10^{-16}$ |
| 100 GHz, no refraction | $2 \times 10^{12}$ | 90 MHz | 0.56 GHz | 2.9 GHz | 0.28 GHz | 2.0 GHz | 1.4 ns | $1.4 \times 10^{-16}$ |
| 100 GHz, no refraction | $10^{13}$ | 98 MHz | 0.58 GHz | 2.5 GHz | 0.26 GHz | 1.7 GHz | 1.5 ns | $4.2 \times 10^{-15}$ |
| 100 GHz, no refraction | $2.5 \times 10^{13}$ | 83 MHz | 0.48 GHz | 2.1 GHz | 0.22 GHz | 1.5 GHz | 1.8 ns | $2.7 \times 10^{-14}$ |
| 100 GHz, refraction + screening | $2 \times 10^{12}$ | 42 MHz | 0.23 GHz | 0.83 GHz | 0.10 GHz | 0.61 GHz | 4.5 ns | $2.5 \times 10^{-17}$ |
| 100 GHz, refraction + screening | $10^{13}$ | 48 MHz | 0.24 GHz | 0.80 GHz | 0.10 GHz | 0.55 GHz | 4.6 ns | $6.6 \times 10^{-16}$ |
| 100 GHz, refraction + screening | $2.5 \times 10^{13}$ | 38 MHz | 0.21 GHz | 0.68 GHz | 0.08 GHz | 0.47 GHz | 5.3 ns | $4.3 \times 10^{-15}$ |

Table 11. Spectral line at 10 and 100 GHz. Rows 1–6: without refraction and screening ($D = 1$); current envelope along $z$: Gaussian overlap of the beams, $P(t) = Z_0 I_0^2(t)/8$ (Eq. 19; $\ell = 0.47$ m for $r_L = 1$ mm, $\alpha = 3$ mrad); $n_e(t)$ and $\nu(t)$ from Section 7. $W = \int P\,dt$ over 100 ns (equal to the spectral integral by Parseval’s theorem); the band $f_0 \pm 2.5$ GHz contains 92–97% of it. Rows 7–9: 100 GHz with refraction and screening, for the sharp-ended 30-cm channel with the drive $a_{0,\text{peak}}N_l^{\text{eff}}(z,t)$ of a beam with $r_L = 1$ mm (as in column 5 of Table 12) and the basic kinetic scheme of Section 7.2 (as in Tables 9 and 12); the spectrum is obtained from the far field $F(\theta,t)$, Eq. (16), calculated at 110 instants from 0 to 100 ns, by Fourier transformation at each angle and integration over angles; the band $f_0 \pm 2.5$ GHz contains 99–100% of the energy. All widths are full widths of the spectral energy density $dW/df$ around $f_0$: FWHM and the widths at −10 dB and −20 dB are the intervals where $dW/df$ exceeds 0.5, 0.1 and 0.01 of its maximum; the bands containing 50% and 90% of the energy lie between the 25% and 75% and between the 5% and 95% points of the cumulative spectral energy $\int dW/df\,df$. The time to emit 90% of the energy is the time at which $\int_0^t P\,dt' = 0.9W$. The kinetics is solved for the density on the axis with a self-similar Gaussian profile; with the radially resolved kinetics (Section 6.1) the energies are 2.2–3.3 times larger in rows 1–6 and 2.1–2.7 times larger in rows 7–9.

The narrow core is due to the slow tails of the current; the broad wings are due to the fast initial decay and the abrupt onset of the current. Since the gas is hardly heated, the plasma lifetime and the linewidth depend only weakly on the intensity below threshold (in the previous effective-field model the line narrowed with intensity because gas heating was overestimated). Additional contributions: laser phase noise; the broadband THz burst of the femtosecond filament at $t \approx 0$ [6], removable by filtering and gating; weak components at $2f_0$ from the modulation of $T_e$ and $\nu$ at the beat frequency. (The modulation of $T_e$ also contributes at $f_0$ itself, through the thermal force of Section 7.4.)

**At 100 GHz** (Table 11, rows 4–9, and Fig. 12d–f) two effects should be distinguished. Without refraction the envelope of the current, $\propto n_e/\sqrt{\nu^2 + \Omega^2}$, is practically the same as at 10 GHz, since $\nu \gg \Omega$ in both cases. The line therefore has the same shape and absolute width, while its relative width is ten times smaller; the energy is 92–96 times larger, since the drive $E_{\text{eff}} \propto \Omega$ (Eq. 5). With refraction and screening the emission changes qualitatively. At 100 GHz the first millimeters of a dense channel, in which the $CO_2$ laser light is not yet expelled, already radiate efficiently, so that the power reaches its maximum at 0.1–0.2 ns (at 10 GHz, at 0.6–1.2 ns). As the density decays, an increasing part of the channel is driven, and this compensates the decrease of $n_e$; the envelope therefore decays much more slowly than without refraction (Fig. 12e), 90% of the energy is emitted within 4.5–5.3 ns instead of 1.4–1.8 ns, and the line becomes narrower: FWHM 38–48 MHz instead of 83–98 MHz. At 10 GHz with refraction and screening the emission lasts longer (7–9 ns, Table 12) and the line is somewhat narrower, FWHM 29–34 MHz. The relative width of the line at 100 GHz is thus $\sim (4–5) \times 10^{-4}$. The energy with refraction and screening, $2.5 \times 10^{-17}$–$4.3 \times 10^{-15}$ J, is 290–420 times larger than at 10 GHz (Table 12, column 5). As in the rest of Section 8, these values contain only the ponderomotive drive; the thermal force (Section 7.4) changes them much less at 100 GHz than at 10 GHz.

The phase noise of the lasers enters through the beat frequency $\Omega = \omega_2 - \omega_1$. If the two frequencies are produced by two independent lasers (or two independent lines), the phase fluctuations of the two fields (finite linewidth of the pulsed single-mode TEA laser, frequency chirp during the pulse, cavity drift) do not cancel in the difference but add, which broadens the line at $f_0$ by up to a few megahertz. This is small compared with the plasma linewidth of Table 11, but the absolute phase of the beats then varies randomly from shot to shot, and coherent accumulation over many shots (Section 12) requires a phase reference in every shot, e.g. the optical beat recorded by a fast photodetector. If instead the two frequencies are produced from one laser by an electro-optic modulator driven by a microwave synthesizer at $f_0$, both components originate from the same optical carrier, its phase noise cancels in the difference, and the frequency and phase of the beats are set by the synthesizer (linewidth $\lesssim 1$ Hz). The contribution of the lasers to the linewidth is then negligible and the phase is reproducible from shot to shot; the price is the limited power of the sidebands and the bandwidth of the modulator. For this reason, the coherent accumulation recommended in Table 14 and the phase-locked heterodyne receiver of Section 12 require either an electro-optic modulator or a per-shot reference of the optical beat.

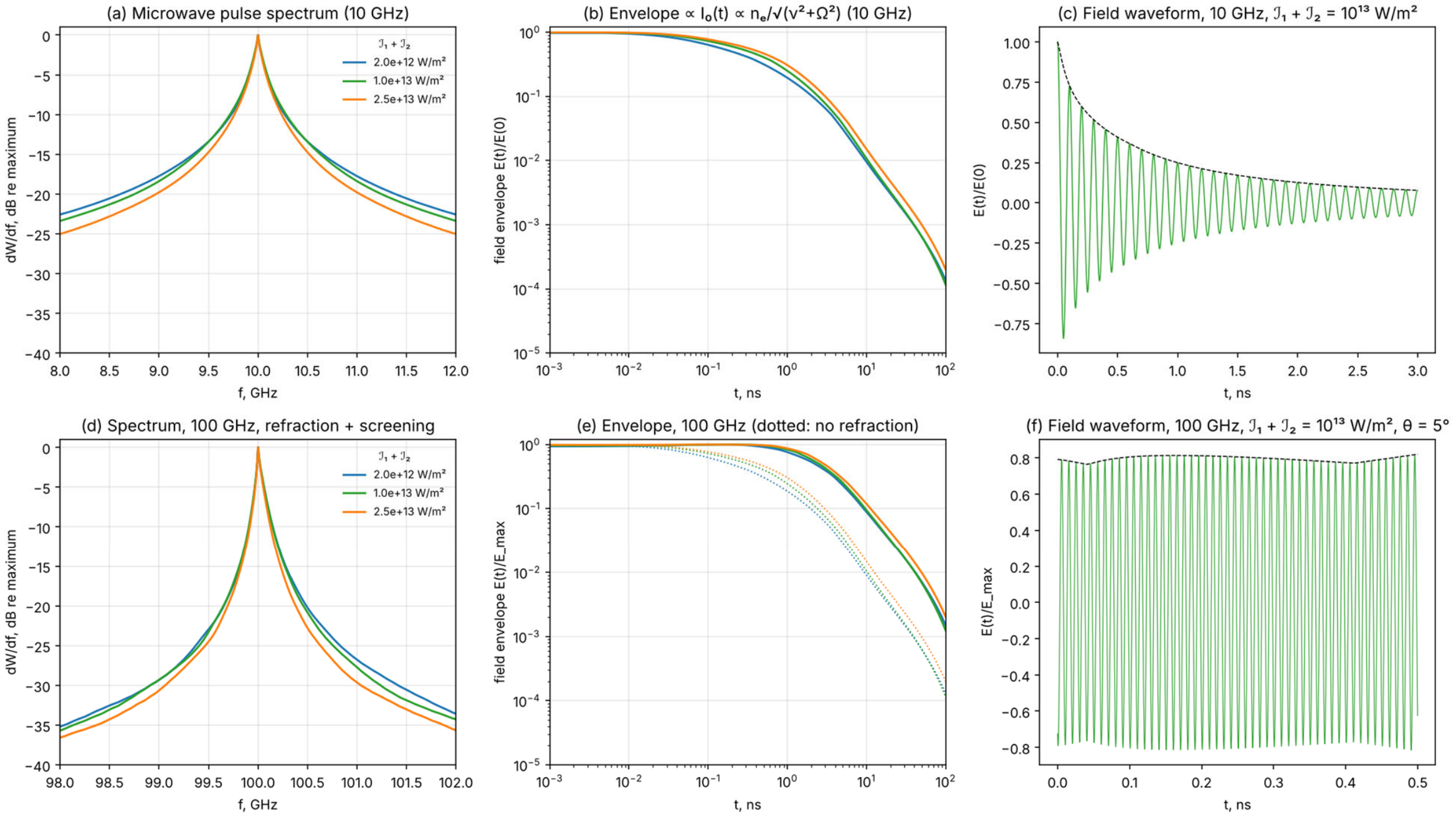

Figure 12. (a) Spectrum at 10 GHz, (b) field envelope $\propto I_0(t) \propto n_e/\sqrt{\nu^2 + \Omega^2}$ and (c) radiated field waveform during the first 3 ns at $10^{13}$ W/m$^2$, without the refraction correction (Gaussian overlap). Panel (c) shows the microwave field itself at a far-field receiver, normalized to its initial value and plotted versus the retarded time: the 10-GHz carrier modulated by the envelope (dashed). The spectrum in panel (a) follows directly from this waveform: the slow tail of the envelope produces the narrow core of the line, whereas the abrupt onset and the fast initial decay produce the broad wings. (d)–(f) The same at 100 GHz with refraction and screening (sharp 30-cm channel, $r_L = 1$ mm, Table 11, rows 7–9): (d) spectrum; (e) envelope $\propto P(t)^{1/2}$, normalized to its maximum (dotted: 100 GHz without refraction, normalized to its initial value); (f) radiated field $E_\theta(t)/\max|E_\theta|$ at a far-field point versus the retarded time, during the first 0.5 ns at $10^{13}$ W/m$^2$, in the direction of the maximum of the time-integrated pattern ($\theta \approx 5°$), with the envelope (dashed). With refraction the envelope decays much more slowly than without it, and the line is correspondingly narrower.

## 8.2. Pulse energy including refraction and screening

Using $n_e(\tau)$ from Section 7, $D(z; n(\tau))$ from Section 6.2 and the self-consistent current (Section 6.3) at every time step ($n_0 = 10^{23}$ m$^{-3}$, 30-cm channel, 10 GHz):

| $\mathcal{I}_1 + \mathcal{I}_2$, W/m$^2$ | No refraction, Gaussian overlap (Table 11), J | No refraction, sharp 30-cm channel, J | Refraction only, J | Refraction + screening, J | 90% energy within (refraction + screening) |
| --- | --- | --- | --- | --- | --- |
| $2 \times 10^{12}$ | $1.5 \times 10^{-18}$ | $4.3 \times 10^{-18}$ | $1.9 \times 10^{-19}$ | $8.8 \times 10^{-20}$ | 7 ns |
| $10^{13}$ | $4.4 \times 10^{-17}$ | $1.25 \times 10^{-16}$ | $4.3 \times 10^{-18}$ | $1.8 \times 10^{-18}$ | 7 ns |
| $2.5 \times 10^{13}$ | $2.8 \times 10^{-16}$ | $7.8 \times 10^{-16}$ | $2.4 \times 10^{-17}$ | $1.0 \times 10^{-17}$ | 9 ns |

Table 12. Pulse energy at 10 GHz. Columns 3–5: sharp-ended channel $0 \le z \le L = 30$ cm with a uniform drive along $z$ (Section 5.2, as in Tables 5 and 6), far field by numerical quadrature of Eq. (16), calculated at 110 instants from 0 to 100 ns; the basic kinetic scheme of Section 7.2. Column 2 repeats Table 11 (Gaussian overlap) as the common reference. Column 6 gives the time at which $\int_0^t P \, dt' = 0.9W$. As in Table 11, the kinetics is solved for the density on the axis with a self-similar Gaussian profile; with the radially resolved kinetics (Section 6.1) the energies are 2.2–3.3 times larger in columns 2 and 3 and 2.2–2.7 times larger in column 5, and the time in column 6 increases to $\approx 20$–25 ns.

**Comparison with Table 11.** Both calculations use the same $n_e(t)$, $\nu(t)$ and $I_0(t) = eN_l(t)a_0/\sqrt{\nu^2 + \Omega^2}$ and, in columns 2 and 3, neither refraction nor screening. They differ only in the current envelope along $z$. Table 11 assumes the Gaussian overlap of the beams, for which $P = Z_0 I_0^2/8$ (Eq. 19); Table 12 assumes a channel with sharp ends and uniform current over 30 cm, for which $P = (Z_0 I_0^2/4\pi)[\ln(2k_0 L) - 0.42]$ (Eq. 18). We denote by $W_{\text{Gauss}}$ and $W_{\text{sharp}}$ the corresponding pulse energies, $W = \int P \, dt$ over 100 ns, i.e. the values in columns 2 and 3 of Table 12: the same current $I_0(t)$ distributed along the channel with a smooth Gaussian envelope and with a uniform envelope cut off abruptly at the ends. Since both powers are proportional to $I_0^2(t)$, the energies differ by the time-independent factor

$$\frac{W_{\text{sharp}}}{W_{\text{Gauss}}} = \frac{2}{\pi}[\ln(2k_0 L) - 0.42] = 2.80 \qquad (10 \text{ GHz}, \; L = 30 \text{ cm}),$$

which is the ratio of columns 3 and 2 (2.82 for the unrounded values; the difference from 2.80 is due to the time quadrature and is below 1%). The difference comes from the abrupt ends: they produce the side lobes of Eq. (17) and the logarithmic growth of $P$ with $L$ (Appendix D), whereas for a smooth Gaussian envelope $P$ does not depend on $\ell$. The factor applies only to the calculation without refraction: with refraction the radiating length is set by the decay of the drive along the channel ($\sim 1$ cm, Section 6.3), not by the overlap envelope.

With refraction alone the energy is reduced by a factor of 23–32 (this factor includes the diffraction of the free beam, which by itself accounts for a factor of up to 1.5; Table 5) and 90% of it is emitted within 4.5–5.6 ns; screening reduces it by a further factor of 2.1–2.4. The overall reduction relative to the estimate without refraction is 50–80. The signal is longer (7–9 ns instead of 1.5–1.8 ns, Table 11) because generation occurs when the density has decayed to $\lesssim 3 \times 10^{21}$ m$^{-3}$; correspondingly the line is narrower. With the previous effective-field model the energies were $6.5 \times 10^{-20}$, $1.05 \times 10^{-18}$ and $1.1 \times 10^{-17}$ J, i.e. of the same order; only the duration at $2.5 \times 10^{13}$ W/m$^2$ changed appreciably (46 → 9 ns), because gas heating had been overestimated.

# 9. Frequency tuning

The frequency is set solely by the lasers, $f_0 = c(1/\lambda_2 - 1/\lambda_1)$.

| Method | Range of $f_0$ | Tuning |
| --- | --- | --- |
| Two lines of one isotope (P/R branches, 9.4 and 10.4 µm) [60, 61] | ~40–55 GHz between adjacent lines; up to ~3–5 THz between the bands [60] | discrete |
| Different isotopes ($^{12}C^{16}O_2$, $^{13}C^{16}O_2$, $^{12}C^{18}O_2$) [61] | pairs down to a few GHz | discrete, denser |
| Waveguide $CO_2$ lasers (gain width ±0.5–1 GHz) [62] | ±(0.5–1) GHz around a line pair | continuous |
| High-pressure $CO_2$ lasers (≳10 atm) [63] | practically the whole band | continuous |
| One laser + electro-optic modulator (CdTe, GaAs) [20–22] | ~1 GHz to tens of GHz | equals the RF synthesizer frequency |

Table 13. Tuning methods.

For $f_0 \sim 10$ GHz a modulator is optimal: the frequency is stable and electronically tunable, the beat is phase-locked to the synthesizer (allowing synchronous detection), and the beams are automatically collinear; chirping the modulation produces a chirped microwave pulse.

**Frequency dependence of the radiated power.** Let us find how the radiation of the channel depends on the beat frequency at fixed laser intensities and fixed electron density. Three factors enter: the drive, the response of the electrons and the radiation of the current wave.

(i) *Drive.* The beat ponderomotive force is the gradient of $\langle A^2 \rangle_\Omega \propto \cos(\Omega t - \mathbf{q} \cdot \mathbf{r})$, Eqs. (2)–(4), and is therefore proportional to the wave vector of the beat pattern. The current along the channel is driven by its longitudinal component, $q_z \approx \Omega/c$, which does not depend on the crossing angle, Eq. (20). Therefore, by Eq. (5), $E_{\text{eff}} \propto q_z \propto \Omega$ and $a_0 = eE_{\text{eff}}/m \propto \Omega$ at fixed $\mathcal{I}_1 \mathcal{I}_2$; the dependence of the product $\omega_1 \omega_2$ on $\Omega$ is negligible, since $\Omega/\omega \leq 10^{-2}$ in the range considered.

(ii) *Response.* In the nearly luminal regime the self-field of the current wave is compensated, $N_{\text{eff}} \omega_p^2 \ll \nu\Omega$ (Section 4.2), and Eq. (13) with $\Omega_{\text{sc}} \to 0$ gives the electron velocity $v = a_0/(\nu - i\Omega)$. The current amplitude is

$$I_0 = \frac{e\pi a^2 n\, a_0}{\sqrt{\nu^2 + \Omega^2}} \propto \frac{\Omega}{\sqrt{\nu^2 + \Omega^2}}.$$

For $\Omega \ll \nu$ the response is resistive, $v \approx a_0/\nu$, and $I_0$ grows linearly with frequency. For $\Omega \gg \nu$ the response is inertial, $v \approx ia_0/\Omega$, the growth of the drive is compensated by the inertia of the electrons, and $I_0$ tends to a constant.

(iii) *Radiation.* For the Gaussian envelope the angular distribution of the power is given by Eq. (19). At $k_0\ell \gg 1$ the emission is concentrated at small angles, where $\sin\theta \approx \theta$ and $1 - \cos\theta \approx \theta^2/2$, so that $dP/d\Omega_s = (Z_0 k_0^2 I_0^2 \ell^2/32\pi)\, \theta^2 \exp(-k_0^2 \ell^2 \theta^4/8)$. With the variable $x = k_0\ell\theta^2$ we have $\theta^2 = x/(k_0\ell)$ and $d\Omega_s = 2\pi\theta\, d\theta = \pi\, dx/(k_0\ell)$, and the total power is

$$P = \int \frac{dP}{d\Omega_s}\, d\Omega_s = \frac{Z_0 k_0^2 I_0^2 \ell^2}{32\pi} \int_0^\infty \frac{x}{k_0\ell}\, e^{-x^2/8}\, \frac{\pi\, dx}{k_0\ell} = \frac{Z_0 I_0^2}{32} \int_0^\infty x\, e^{-x^2/8} dx = \frac{Z_0 I_0^2}{8}.$$

The factors $k_0$ and $\ell$ cancel: the total power of a luminal current wave with a smooth envelope depends neither on the overlap length nor on the frequency. These enter only the shape of the pattern. The maximum of $\theta^2 \exp(-k_0^2 \ell^2 \theta^4/8)$ is at $\theta_p^2 = 2/(k_0\ell)$, which gives the cone angle $\theta_p = (2/k_0\ell)^{1/2}$ and the peak intensity $(dP/d\Omega_s)_{\max} = Z_0 I_0^2 k_0\ell/(16\pi e^{1/2}) \propto I_0^2 k_0$, Eq. (19).

Combining (i)–(iii), we obtain at fixed $\ell$

$$I_0 \propto \frac{\Omega}{\sqrt{\nu^2 + \Omega^2}}, \qquad P = \frac{Z_0 I_0^2}{8} \propto \frac{\Omega^2}{\nu^2 + \Omega^2}, \qquad \theta_p \propto f^{-1/2}, \qquad \left(\frac{dP}{d\Omega_s}\right)_{\max} \propto \begin{cases} f^3, & \Omega \ll \nu \\ f, & \Omega \gg \nu \end{cases}, \qquad (37)$$

For $\Omega \ll \nu$ the power grows as $f^2$ and the peak intensity as $f^3$ ($I_0^2 \propto f^2$, $k_0 \propto f$). For $\Omega \gg \nu$ the power tends to a constant and the peak intensity grows as $f$, owing only to the narrowing of the cone. The transition is at $f = \nu/2\pi \approx 0.5$ THz at 1 atm and $n_e = 10^{23}$ m$^{-3}$ ($\nu = 3.1 \times 10^{12}$ s$^{-1}$). Equation (37) assumes the nearly luminal regime without screening, no refraction ($D = 1$), a current uniform over the channel cross-section ($\delta_s > a$) and $\nu$ and $n$ independent of $\Omega$. Without the refraction correction ($r_L = 1$ mm, $\alpha = 3$ mrad, $\mathcal{I}_1 + \mathcal{I}_2 = 2 \times 10^{12}$ W/m$^2$): $P = 7.4 \times 10^{-9}, 6.7 \times 10^{-8}, 6.8 \times 10^{-7}$ and $4.7 \times 10^{-6}$ W at 10, 30, 100 and 300 GHz (cone angles $8.2°, 4.7°, 2.6°, 1.5°$); the refraction factor of Section 6 applies similarly. These values and Eq. (37) contain only the ponderomotive drive. The thermal force (Section 7.4) increases the power at 10 GHz by $\sim 10^2$–$10^3$ but at 300 GHz only by $\sim 1$–8, so that with it the gain of 30–300 GHz over 10 GHz is reduced to $\sim 2$–5. Upper limits: thin-wire condition $f \ll c/(2\pi a) \approx 0.5$ THz; channel plasma frequency $f_p \approx 2.8$ THz; skin effect, $\delta_s < a$ above $\approx 25$ GHz at $10^{23}$ m$^{-3}$ but only above $\gtrsim 400$ GHz at $n \lesssim 3 \times 10^{21}$ m$^{-3}$ (Section 4.4); coherence length $\propto 1/f$.

# 10. Detection and optimum regime

For a matched filter (a band of 0.3–1 GHz around $f_0$ collects 50–80% of the energy), $\mathrm{SNR} = \xi W/(k_B T_{\mathrm{sys}})$, where $W$ is the total energy radiated per pulse (Tables 11 and 12), $\xi$ is the collection efficiency, i.e. the fraction of the radiated energy delivered to the receiver input, including the fraction of the emission cone intercepted by the receiving aperture and the losses in the collector, and $T_{\mathrm{sys}} \approx 600$ K is the system noise temperature. It is estimated as $T_{\mathrm{sys}} = T_A + T_{\mathrm{rx}}$ [64]: the antenna temperature $T_A \approx 300$ K, since the receiving antenna or collector views objects at room temperature (laboratory walls, optics, on an open path also the atmosphere), and the receiver noise temperature referred to the input, $T_{\mathrm{rx}} \approx 300$ K, which corresponds to a noise figure of $\approx 3$ dB of an uncooled receiver with a low-noise input amplifier. At 10 GHz this is typical; at 100 GHz it is an optimistic value: uncooled W-band low-noise amplifiers have noise figures of 3–5 dB ($T_{\mathrm{rx}} \approx 300$–600 K), and room-temperature Schottky-diode mixers without an amplifier have $T_{\mathrm{rx}} \sim 10^3$ K [65], so that $T_{\mathrm{sys}}$ may reach $\sim 1500$ K. Since $\mathrm{SNR} \propto 1/T_{\mathrm{sys}}$, doubling $T_{\mathrm{sys}}$ doubles the number of shots that have to be accumulated for the same result. For a horn at the far-field boundary ($\sim 40$ m for $\ell = 0.47$ m) $\xi \sim 4 \times 10^{-5}$. With the self-consistent energies of Table 12, collection of the entire cone provides $\mathrm{SNR} \approx 10$, 23 and 31 dB per shot (3.4–4.3 dB more with the radially resolved kinetics, Section 6.1), whereas a single horn requires coherent accumulation. The cone can be collected by a conical or parabolic mirror (or lens) with a central hole for the laser beams, since there is no emission along the axis. The carrier phase is set by the optical beat, not by the seed timing; with a modulator the RF synthesizer serves as the reference and the SNR grows linearly with the number of shots.

Two practical points follow from the short radiating length. First, when only the first 1–3 cm of a dense channel radiate, the far zone begins at $L^2/\lambda_\Omega$ of the order of centimeters rather than tens of meters, as for the Gaussian overlap with $\ell = 0.47$ m. The collector can therefore be placed close to the channel and intercept almost the whole lobe; the price is the loss of directivity, since the lobe is as wide as that of a short channel. Second, the main noise in a real experiment is likely to be not thermal but electromagnetic interference from the high-voltage discharge of the TEA $CO_2$ laser. Shielding of the receiver, time gating and synchronous (heterodyne) detection referenced to the RF synthesizer or to a fast photodetector of the optical beat are required; synchronous detection separates the coherent signal at $f_0$ from the incoherent interference.

**Broadband precursor from the seeding filament.** The femtosecond pulse that creates the channel is itself a source of a broadband electromagnetic pulse (Section 11 and [6, 7, 10, 11, 66]). This pulse precedes the beat signal and falls into the same frequency range. From near- and mid-infrared laser plasmas in air it is a few-cycle pulse lasting $\sim 0.5$ ns, with a spectrum covering 2–70 GHz at a relative bandwidth above 100% and a forward cone peaking at 50–70° from the laser axis [67]; with mid-infrared drivers the microwave–THz energy reaches the microjoule level, and the low-frequency components are emitted even at obtuse angles [68]. Even if only a small fraction of this energy falls into the receiver band, it exceeds the beat signal ($10^{-19}$–$10^{-17}$ J) by many orders of magnitude and has to be separated from it. Four features allow this. (i) Time: with refraction the beat signal is generated mainly after the density has decayed to $\lesssim 3 \times 10^{21}$ m$^{-3}$, i.e. from $\sim 1$–2 ns after the seed pulse, and lasts 7–9 ns (Section 8.2), whereas the precursor is over within $\lesssim 0.5$ ns. A gate, or a fast protective switch in front of the low-noise amplifier, that opens $\sim 1$ ns after the seed pulse removes it and protects the receiver from saturation (for the diagnostics of the first nanosecond, Section 12, method (iii) is preferable); the gate has to act before the narrow-band filter, since a filter of bandwidth $B$ would stretch the precursor to $\sim 1/B$. (ii) Spectrum: a matched filter of 0.3–1 GHz around $f_0$ passes only a fraction $\sim B/f_0$ of the energy of the broadband precursor. (iii) Phase: the precursor does not depend on the phase of the optical beat. If the phase of the synthesizer is changed by $\pi$ from shot to shot and alternate shots are subtracted, the precursor and the beat-independent part of the interference cancel, while the beat signal adds; a reference shot with one $CO_2$ line blocked gives the precursor alone. (iv) Direction: the precursor is emitted into a wide cone, whereas the beat emission of a channel with the Gaussian overlap forms a cone at $\theta_p = \sqrt{2/k_0\ell}$ (8° at 10 GHz for $\ell = 0.47$ m), so that the collector can partly discriminate between them; this does not hold when only the first centimeters of a dense channel radiate and the cone is wide. Conversely, the precursor marks the instant of ionization and can serve as the time reference $t = 0$ for the envelope analysis of Section 12.

The horn estimate above refers to 10 GHz. A waveguide horn works only in its own band, so the receiving antenna has to be chosen for each frequency: standard waveguide horns up to $\sim 100$–300 GHz (e.g. WR-10 for 75–110 GHz, and WR-3 for 220–325 GHz [69]), and in the sub-millimeter and THz range quasi-optical collection by parabolic mirrors or lenses [70] with corrugated feed horns [71], Schottky-diode mixers for heterodyne detection [65], or broadband bolometric and pyroelectric detectors [72, 73]. The conical or parabolic collector mentioned above is itself broadband; only the feed and the mixer depend on the frequency.

**Repetition rate and accumulation over many shots.** Coherent accumulation over $10^2$–$10^4$ shots does not by itself heat the gas noticeably. In a single shot the prompt heating is only 1–12 K (Table 9), but the energy stored in vibrations (0.02–0.75 eV per molecule for a 100-ns pulse) is released as heat during vibrational–translational relaxation; if released locally, it would correspond to $\sim 90$ K at $2 \times 10^{12}$ W/m$^2$ and $\sim 900$ K at $10^{13}$ W/m$^2$. Since the V–T relaxation time in air (from $\sim 0.1$–1 ms in humid air to much longer in dry air) exceeds the conduction time of the channel, $a^2/4\chi \approx 0.1$ ms, the actual heating on the axis is much smaller, of the order of tens of kelvins at $10^{13}$ W/m$^2$, and produces a density depression lasting milliseconds. At the usual repetition rates of TEA $CO_2$ lasers (1–100 Hz) the channel cools between shots, and the mean heating in still air is $\sim 3$ K at 10 Hz and $\sim 30$ K at 100 Hz ($10^{13}$ W/m$^2$, 100 ns). What can accumulate in still air at $\gtrsim 100$ Hz is vibrational excitation, which in dry air relaxes slowly; the next shot then starts with $T_v > 300$ K, which lowers the breakdown threshold (Section 7.1) and changes $\nu$ and attachment. A weak transverse gas flow that replaces a layer of width $\sim 2a$ between shots, $v \gtrsim 2af$ ($\approx 0.2$ cm/s at 10 Hz and 2 cm/s at 100 Hz), removes this accumulation, so that every shot starts in fresh gas at 300 K. A $CO_2$ laser pulse of $\lesssim 10$ ns reduces the stored energy by about an order of magnitude. These V–T times are order-of-magnitude estimates; they were not calculated in the model.

| Parameter | Recommendation | Reason |
| --- | --- | --- |
| Linear density | $N_l \lesssim 10^{14}$ m$^{-1}$, or a plasma waveguide with plasma in the core, $n_{\text{core}} \sim (3\text{–}10) \times 10^{21}$ m$^{-3}$ | avoid expulsion of the drive field; guiding without the limit on the linear density set by refraction (Section 6.4) |
| $\mathcal{I}_1 + \mathcal{I}_2$ | $\lesssim (3\text{–}5) \times 10^{12}$ W/m$^2$; $10^{13}$ W/m$^2$ as an upper limit | margin to breakdown with the beat maxima and vibrational excitation taken into account (Section 7.1); ~2–6 times more energy than at $2 \times 10^{12}$ (~20 times at $10^{13}$); negligible gas heating |
| Geometry | long channel along $\mathbf{q}$, $L \gg \ell_{\text{end}} \approx 2$ cm | no screening |
| Seed | femtosecond pulse co-propagating with $CO_2$, at the $CO_2$ peak | luminal envelope, no angular chirp |
| $CO_2$ duration | a few to ~10 ns | signal lasts 7–9 ns ($\approx 20$–25 ns with the radially resolved kinetics, Section 6.1); less vibrational loading |
| Repetition rate, gas flow | 1–100 Hz; transverse flow $v \gtrsim 2af$ (0.2–2 cm/s) | every shot in fresh gas at 300 K: no accumulation of vibrational excitation and of the density depression |
| Frequency | 50–300 GHz | narrow relative linewidth and cone; $\sim 30$–700 times more power than at 10 GHz with the ponderomotive drive alone (Eq. (37)), but only $\sim 2$–5 times with the thermal force (Section 7.4) |
| Crossing angle | $\lambda/(\pi r_L) \lesssim \alpha \lesssim \lambda/(2\pi a)$ | sets $\ell$ and the cone angle |

| Parameter | Recommendation | Reason |
|---|---|---|
| Receiver | cone collector, ~1 GHz band, coherent accumulation; gate opening $\sim 1$ ns after the seed pulse and shot-to-shot $\pi$ alternation of the beat phase | $10^{-19}$–$10^{-17}$ J per shot (ponderomotive drive alone; $\sim 10^2$ times more at 10 GHz with the thermal force); rejection of the broadband precursor from the seeding filament (Section 10) |

Table 14. Recommended parameters.

# 11. Comparison with filament THz sources and related work

The two kinds of sources serve different purposes, and the comparison below is not one of efficiency. Femtosecond filaments are broadband, high-energy THz emitters. The present scheme is a narrow-band microwave source whose frequency and phase are set from outside, and only in this respect can it compete (Table 15).

| Parameter | fs filament (single/two-color) | Present scheme |
|---|---|---|
| Mechanism | $\omega$–$2\omega$ photocurrent; ponderomotive current behind the ionization front (transition–Cherenkov) [6, 7, 74] | beat ponderomotive force of two lines; luminal current wave in a collisional plasma |
| Energy per pulse | up to 30 µJ (two-color, near IR); sub-mJ (3.9 µm) [9] | $10^{-19}$–$10^{-17}$ J at 10 GHz with the ponderomotive drive alone (a few hundred times more with the thermal force, Section 7.4); with the ponderomotive drive, $\sim 10^2$–$7 \times 10^2$ times more at 100–300 GHz |
| Efficiency | $\sim 10^{-4}$ (near IR); 2.36% (mid IR) [9] | $\sim 10^{-18}$ of the $CO_2$ laser pulse energy (~1.6 J in 100 ns) |
| Spectrum | broadband, 0.1 to several (tens of) THz | single line at $f_0 = (\omega_2 - \omega_1)/2\pi$ |
| Frequency control | indirect; narrow-band variants need complex pulse shaping [19] | direct: line difference or RF synthesizer; electronic tuning and chirp |
| Carrier phase | locked to the laser pulse; sub-cycle | locked to the optical beat (synthesizer) |
| Duration | sub-ps | 7–9 ns, tens to hundreds of periods |
| Strong range | 0.1–10 THz; broadband GHz wing [66], coherently enhanced and extending to sub-GHz with mid-IR drivers [10] | 1–300 GHz |
| Drive intensity | $10^{13}$–$10^{14}$ W/cm$^2$ (filamentation) | $10^8$–$10^9$ W/cm$^2$, below breakdown; fs laser only for seeding |
| Pattern | forward cone set by filament length [6] | forward cone, $\theta_p = \sqrt{2/k_0 \ell}$ set by beam geometry |

Table 15. Comparison with femtosecond-filament sources.

Related work: Antipov et al. [2] observed microwave emission from an optical-breakdown plasma produced by 1.06-µm laser radiation whose intensity was modulated at 2.2 GHz; the microwave component appeared in the thermal emf of the plasma (amplitude up to 0.7 V at 6 GW/cm$^2$), and about 0.5 W was radiated at a laser power of about 5 MW. This is the closest experimental precursor; however, there the signal arises from the modulated heating of a dense breakdown plasma rather than from the beat ponderomotive force on a pre-formed channel. Theoretical studies of THz generation by beating lasers in plasma [16, 17] use the same drive but require density ripples, dc or magnetic fields, or a plasma boundary to obtain a rotational current and phase matching, mostly in dense collisionless plasma with $\Omega \approx \omega_p$. Blair and Sprangle [18] analyzed directed RF generation in air by a laser pulse train forming a filament, with the frequency defined by the pulse spacing (0.5–6 GHz). This is the closest modern analog; however, the currents there are predominantly radial, and the longitudinal self-field was not analyzed. Zhou et al. [19] demonstrated tunable narrow-band THz emission from a filament driven by a chirped two-color pulse sequence (photocurrent mechanism). Mitrofanov et al. [10] attributed the coherently enhanced microwave emission of mid-infrared-driven laser plasmas to Cherenkov-type radiation by ponderomotively driven plasma currents, i.e. to the same kind of force as here. However, there the force is impulsive, set by the envelope of an ultrashort pulse, so that the emission is broadband and its spectrum is determined by the plasma and by the filament length [11], whereas here the force acts at the beat frequency of two lines and produces a single tunable spectral line. A unified theory of THz emission from femtosecond-laser-induced gas plasmas, which includes both the ionization current and the transition–Cherenkov mechanism, was developed by Thiele et al. [74]: for single-color multicycle pulses the transition–Cherenkov mechanism dominates, and the emission originates from longitudinal electron currents, whereas plasma oscillations do not contribute to the emission spectrum. The present scheme also radiates through a longitudinal current driven by the ponderomotive force, but the force oscillates at the beat frequency in an already formed collisional plasma instead of following the ionizing pulse. In the present scheme such broadband emission of the seeding filament appears as a precursor of the beat signal (Section 10). $CO_2$ beat-wave excitation of plasma waves is well established for acceleration [75] and current drive [76], where line differences from 30 GHz to 3.6 THz have been used [76].

# 12. Diagnostic potential

The decay of the filament plasma has been measured by several methods: time- and space-resolved interferometry [77], microwave diagnostics of the filament in a rectangular waveguide with single-shot time resolution better than 0.3 ns [78], and elastic (coherent) microwave scattering, which gives the total number of electrons with nanosecond resolution [79] and, with longitudinal scanning, the electron density along the filament [80]; the same scattering technique was used to measure the electron loss rate in air [81]. The first nanoseconds after the femtosecond pulse, when the density is highest and decays fastest, are the most difficult to resolve. The time resolution of the microwave methods is limited by the detection bandwidth to a fraction of a nanosecond or more; at high density the scattered signal is no longer simply proportional to the number of electrons because of depolarization and skin effects [13]; and the broadband emission of the filament itself (Section 10) overlaps this interval. Interferometry resolves the early stage, but requires a scan of the probe delay over many shots and loses sensitivity at the low densities of the later decay. The emission considered here is complementary: it is generated by the plasma itself, its envelope and phase follow $n_e(t)$ and $\nu(t)$ with a resolution set by the receiver bandwidth ($\sim 0.1$ ns at 100 GHz, Section 12.2), and the broadband precursor can be removed by alternating the beat phase rather than by gating (Section 10), so that the first nanosecond is accessible. For a dense channel, however, the drive is expelled by refraction at this stage (Section 6.2), so that the earliest stage can be followed only in a thin channel with $N_l \lesssim 1/(4r_e)$, as in the example of Section 12.2.

The detected emission is a contactless diagnostic of the plasma in the overlap region, phase-locked to the optical beat. It is related to coherent microwave scattering [13] and radar REMPI [14, 15], but the plasma itself is the source and no external microwave source is needed. The received signal is related to the current as follows. The far field (16) is linear in the current: it is determined by the form factor $F(\theta) = \int I(z)e^{-ik_0 z\cos\theta}dz$. The current has the form $I(z,t) = I_0(t)g(z)e^{i(qz-\Omega t)}$, and its amplitude $I_0(t)$ follows the decay of the plasma, i.e. it changes on time scales from $\sim 0.1$ to $\sim 10$ ns, long compared with the period of the beat (10 ps at 100 GHz). At each moment the current may therefore be regarded as stationary, and $F(\theta,t) = I_0(t)\int g(z)e^{i(q-k_0\cos\theta)z}dz$ is the product of $I_0(t)$ and an integral that depends on the direction but not on time (the change of the shape $g(z)$ due to refraction is discussed below). Hence, at a fixed position of the receiver the amplitude and the phase of the received field follow those of $I_0(t)$, up to a constant complex factor that includes the geometry and the propagation phase $k_0R$ and is removed by calibration. Since the screening is negligible in the nearly luminal regime (Section 4.2), the self-field term $-(e/m)E_z$ can be dropped from the equation of motion of the electrons, Eq. (C1). Averaging it over the cross-section with the weight $n$, Eq. (C2), and over the radiating length gives $-i\Omega v = a_0\widetilde{D} - \nu v$ for the mean electron velocity $v$ (the velocity relaxes in $1/\nu \approx 0.3$ ps, much faster than $n_e$ changes, so that $d/dt \rightarrow -i\Omega$); with $I_0 = -eN_lv$ this gives

$$I_0(t) = -\frac{eN_l(t)\widetilde{D}(t)a_0}{\nu(t) - i\Omega}, \qquad |I_0| \propto \frac{N_l\widetilde{D}}{\sqrt{\nu^2 + \Omega^2}}, \qquad \arg I_0 = \Psi_0 + \arctan\frac{\Omega}{\nu(t)}, \qquad (38)$$

where $a_0$ is the complex amplitude of the beat acceleration at the on-axis intensities of the incident beams ($a_{0,\text{peak}}$ of Eq. (30)); its modulus $eE_{\text{eff}}/m$ is known from the laser intensities, and its phase is the phase of the optical beat in the channel. Here $\widetilde{D}(t) = L^{-1}\int_0^L D(z,t)\,dz$ is the overlap factor (28) averaged over the radiating length at time $t$ (in the main lobe the phase factor $e^{-ik_0z(1-\cos\theta)}$ varies little along the channel, so the far field is proportional to this average). For $N_l \lesssim 1/(4r_e)$, $\widetilde{D} \approx 1$. The modulus and the phase in Eq. (38) follow from $1/(\nu - i\Omega) = (\nu + i\Omega)/(\nu^2 + \Omega^2) = e^{i\arctan(\Omega/\nu)}/\sqrt{\nu^2 + \Omega^2}$. Since $N_l$ and $\widetilde{D}$ are real and positive, the phase of the factor $-eN_l\widetilde{D}a_0$ does not depend on the plasma. It consists of $\pi$ from the negative charge of the electrons, the phase of $a_0$, i.e. the phase of the optical beat in the channel, which is set by the synthesizer or recorded by the reference photodetector, and the phase $k_0R$ accumulated on the way to the receiver together with the delays in the receiver. All these contributions are constant in time and, with a phase-locked beat, from shot to shot; they are combined in the constant $\Psi_0$, which is unknown and is found by fitting (Section 12.2). With the time dependence $e^{-i\Omega t}$ a positive phase means a delay: the current lags behind the drive by $\arctan(\Omega/\nu)$ because of the inertia of the electrons, as in the Drude model. For $\Omega \ll \nu$ the lag is small, $\approx \Omega/\nu$; for $\Omega \gg \nu$ it tends to $\pi/2$. Since $\nu(t)$ changes as the plasma decays, the phase changes with it, and $\nu = \Omega/\tan(\arg I_0 - \Psi_0)$ is obtained without calibration of the amplitude. Residual screening would replace $\Omega$ by $\Omega - \Omega_{\text{sc}}^2/\Omega$ in the numerator of the arctangent, Eq. (13); in the nearly luminal regime this correction is negligible. A heterodyne receiver referenced to the RF synthesizer (or to a fast photodetector of the optical beat) measures both the amplitude and the phase. Eq. (38) contains only the ponderomotive drive; the thermal force (Section 7.4) multiplies $I_0$ by $1 + \mathcal{R}(t)$ and adds the phase $\arg(1 + \mathcal{R})$, which depends on $\nu_\varepsilon(t)$ and $n_e/N$. The analysis below neglects this term.

## 12.1. Measurable quantities

| Measured quantity | Plasma parameter | Method |
| --- | --- | --- |
| Envelope $\lvert E(t)\rvert$ | relative $n_e(t)$; effective $\beta, \nu_a$ | $\lvert E\rvert \propto N_l/\sqrt{\nu^2 + \Omega^2}$; fit of $dn/dt = -\beta n^2 - \nu_a n$ |
| Spectrum $dW/df$ | the same decay times (no phase) | core width set by the slow-tail decay time, wings by the fast decay |
| Carrier phase vs. reference | absolute $\nu$ | $\tan(\arg I_0 - \Psi_0) = \Omega/\nu$ for the ponderomotive drive (the thermal force adds $\arg(1 + \mathcal{R})$, Section 7.4); $\arg I_0 - \Psi_0 \approx$ 11–31° at 100–300 GHz |
| Phase evolution (“chirp”) | $\nu(t)$ and, through $\nu_{ei} \propto n_e$, absolute $n_e(t)$ | no amplitude calibration; insensitive to $D$ (real) |
| Scan of $f_0$ | $\nu$ | $P(f) \propto f^2/(\nu^2 + \Omega^2)$ |
| Time of the signal maximum (dense channel) | reference density | emission sets in at $N_l \approx 1/(4r_e)$ (Section 6.2) |
| Absolute pulse energy | $N_l D/\nu$ | requires calibration of the collection efficiency $\xi$ |
| Cone angle, pattern | $\ell$ (or $L$); role of screening | $\theta_p \approx \sqrt{2/k_0\ell}$; shift of the maximum (16° → 39°) signals a current decaying because of refraction |
| Cone angle, superluminal regime | $\Delta = n_g - n_{\text{MW}}$ | $\sin^2\theta_c \approx \alpha^2/4 - 2\Delta$ |
| Dependence on $\mathcal{I}_1 + \mathcal{I}_2$ | $\beta(T_e), \nu(T_e)$ | test of BOLSIG+ and of the recombination scheme |
| Component at $2f_0$ | energy relaxation time $\tau_\varepsilon$ | modulation of $T_e$ at the beat frequency (which also adds the thermal force at $f_0$, Section 7.4) |

Table 16. Plasma parameters accessible from the detected emission.

The amplitude alone does not separate $N_l$ and $\nu$. The phase gives $\nu$ directly, and since the electron–ion part $\nu_{ei} = k_{ei}(T_e)n_e$ is nearly proportional to the density ($k_{ei}$ is the electron–ion rate coefficient, Section 7.1), the phase evolution also yields the absolute $n_e$. At 10 GHz the phase shift is small ($\Omega/\nu \approx 0.02$ rad), and the range 100–300 GHz is preferable for diagnostics. A weak “probe” regime is particularly attractive: at low $CO_2$ laser intensity the beat does not heat the plasma, and the signal measures the natural decay of a femtosecond-filament plasma with nanosecond resolution and spatial selectivity (only the overlap region contributes).

## 12.2. Numerical example: synthetic signal and inversion

*Setup.* $f_0 = 100$ GHz, $\mathcal{I}_1 + \mathcal{I}_2 = 10^{13}$ W/m$^2$, $n_0 = 10^{23}$ m$^{-3}$, a thin channel $a = 15$ μm ($N_l = 7 \times 10^{13}$ m$^{-1} < 1/(4r_e)$, so that refraction is weak and neglected), Gaussian overlap, collection efficiency $\xi = 0.5$; $n_e(t)$ and $\nu(t)$ from the kinetics of Section 7. Receiver: quadrature heterodyne with an intermediate-frequency (IF) bandwidth $B = 10$ GHz (0.1-ns sampling), $T_{\text{sys}} = 600$ K, unknown constant phase offset, coherent accumulation of $10^2$ and $10^4$ shots (10 s and $\approx 17$ min at 10 Hz). At $t = 0.2$ ns ($n_e \approx 4.9 \times 10^{22}$ m$^{-3}$; “initial” values here and in the frequency scan refer to this sample) the radiated power is $2.6 \times 10^{-9}$ W ($7.4 \times 10^{-9}$ W at $t = 0$), of which $\xi P = 1.3 \times 10^{-9}$ W is collected, against $k_B T_{\text{sys}} B = 8 \times 10^{-11}$ W, i.e. a single-shot SNR $\sim 15$ that falls as $n_e^2$.

*Inversion.* Three unknowns: the phase offset $\Psi_0$, a scale factor $s_{en}$ of the electron–neutral frequency and the absolute density $n_1$ at the first usable sample. The model is $\nu(t) = s_{en}\nu_{en}(n) + \nu_{ei}(n)$ with both dependences from the tables computed with BOLSIG+, and $n(t) = n_1\tilde{n}(t)$ with $\tilde{n}(t) \propto |E|\sqrt{\nu^2 + \Omega^2}$ (iterated). The parameters are found by weighted least squares on the phase (weight $\sqrt{2\,\mathrm{SNR}}$), after which $n(t)$ is fitted with the solution of $dn/dt = -\beta n^2 - \nu_a n$. The uncertainties of the inversion were estimated by the Monte Carlo method: the noiseless synthetic signal was perturbed by many independent random realizations of the measurement errors, each perturbed signal was inverted in the same way as a measured one, and the spread of the results over the realizations gives the errors. Two independent sets of such realizations were used, one for each type of measurement. (i) Time-resolved inversion: for each number of shots, 200 independent realizations of the receiver noise were generated and inverted separately; the uncertainties in Table 17 are standard deviations over these realizations. The noise is complex white Gaussian noise, independent in each 0.1-ns sample, each quadrature being a zero-mean Gaussian random variable with variance $P_n/2$, where $P_n = k_B T_{\mathrm{sys}} B/N_s$ is the noise power per sample after coherent accumulation over $N_s$ shots and $B$ is the IF bandwidth; the accumulation reduces the noise variance by a factor of $N_s$, which assumes a stable beat phase from shot to shot (Section 8.1). The phase offset is fixed (0.7 rad) and treated as unknown in the inversion. (ii) Frequency scan: the receiver noise is neglected, since the initial power is measured with a high SNR, and only the relative calibration of the receivers at 10, 30, 100, 200 and 300 GHz is varied. The initial powers are multiplied by independent log-normal factors $\exp(0.1\zeta)$, where $\zeta$ is a standard normal random variable (zero mean, unit variance), i.e. $\approx 10\%$ rms, and $\nu(0)$ is fitted together with a free overall scale in 500 realizations, so that only the relative calibration matters. Random numbers were generated with the NumPy PCG64 generator with a fixed seed, so that the results are reproducible.

| Quantity | $10^2$ shots | $10^4$ shots | True |
| --- | --- | --- | --- |
| Inversion window (SNR > 10), median, ns | 0.1–5.3 | 0.1–24 | – |
| $\nu(t)$, rms error | 21% | 6% | – |
| Scale factor $s_{en}$ | $0.81 \pm 0.19$ | $0.95 \pm 0.09$ | 1 |
| Absolute $n_e$ from the phase, measured/true | $0.60 \pm 0.26$ | $0.80 \pm 0.15$ | 1 |
| $n_e(t)$, rms error | 41% | 24% | – |
| $\beta n_0$, $\mathrm{s}^{-1}$ | $(1.3 \pm 0.7) \times 10^{10}$ | $(1.2 \pm 0.3) \times 10^{10}$ | $4.4 \times 10^9$; $8.1 \times 10^9$ |
| $\nu_a$, $\mathrm{s}^{-1}$ | not determined | $(8.3 \pm 2.1) \times 10^7$ | $1.15 \times 10^8$ |
| $\beta n_0$, measured/true | $3.0 \pm 1.6$ | $1.46 \pm 0.25$ | 1 |
| $\nu_a$, measured/true | not determined | $0.70 \pm 0.14$ | 1 |
| $\nu(0)$ from the frequency scan, $\mathrm{s}^{-1}$ | $(2.8 \pm 0.7) \times 10^{12}$ | $(2.8 \pm 0.7) \times 10^{12}$ | $2.8 \times 10^{12}$ |

Table 17. Inversion of the synthetic signal: mean $\pm$ standard deviation over 200 noise realizations; rms errors are medians over the realizations. “True” $\beta n_0$ and $\nu_a$ are the same two-parameter fit applied to the noiseless $n_e(t)$ in the window of each realization, averaged over the realizations (for $\beta n_0$: $10^2$ and $10^4$ shots); the ratios measured/true are averaged realization by realization. In the inversion window the true $\nu$ falls from $3.0 \times 10^{12}$ to $2.0 \times 10^{12}$ $\mathrm{s}^{-1}$. The frequency scan does not depend on the number of shots (receiver noise neglected, Monte Carlo set (ii)). Real recombination is not described by a single $\beta$ (conversion into cluster ions); only effective values can be measured.

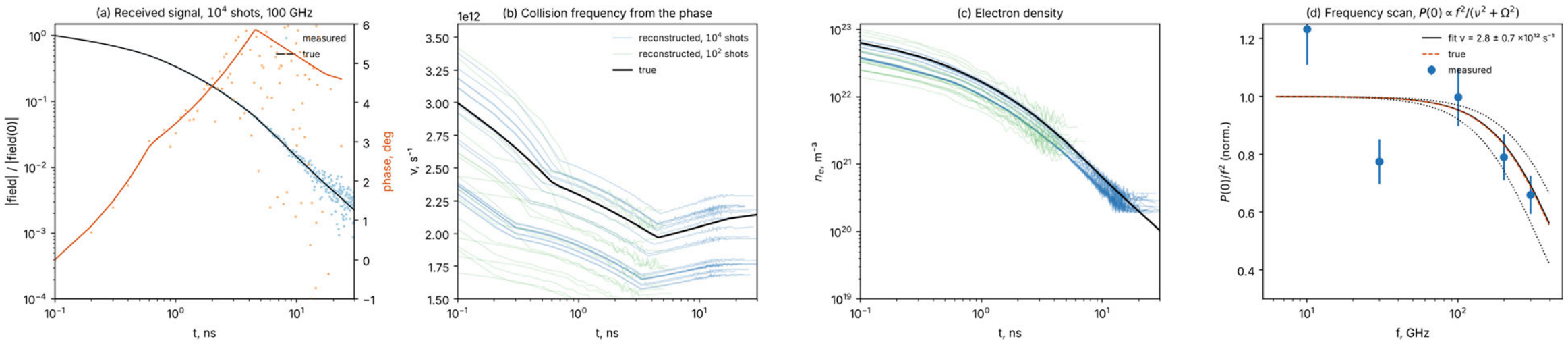

Figure 13. Synthetic diagnostic at 100 GHz ($\mathcal{I}_1 + \mathcal{I}_2 = 10^{13}$ $\mathrm{W/m^2}$, $n_0 = 10^{23}$ $\mathrm{m}^{-3}$, $a = 15$ μm). (a) Amplitude and phase of the received signal ($10^4$ shots) and the true values. (b) Reconstructed collision frequency and (c) electron density for 20 of the 200 noise realizations with $10^2$ and $10^4$ shots; black lines: kinetic model. (d) Determination of $\nu(0)$ from the frequency dependence of the initial power (10% calibration error); dotted: $\pm 1\sigma$. “True”: noiseless values from the kinetic

model of Section 7; “measured”: the same signal with receiver noise and an unknown constant phase offset, accumulated over $N_s$ shots (in (a) the phase is plotted relative to the first sample). In (b) and (c) the thin lines are inversions for 20 of the 200 independent noise realizations; their spread is the random error, and their systematic shift (mostly below the true curves) is the bias of the inversion caused by the partial degeneracy between the scale factor $s_{en}$ and the absolute density $n_1$ (Table 17). In (d) the points are one realization with a 10% calibration error at each frequency; the fit uncertainty is from 500 realizations.

Figure 13 shows the synthetic signal and the results of the inversion. With $10^4$ shots $n_e(t)$ is recovered over two decades (0.1–24 ns, median window) with an rms error of $\sim 24\%$, and $\nu(t)$ to $\sim 6\%$. The effective $\beta$ and $\nu_a$ are biased: compared with the same fit applied to the noiseless $n_e(t)$ in the same windows, $\beta$ is overestimated by $\approx 50\%$ and $\nu_a$ underestimated by $\approx 30\%$ (scatter 15–25%). This bias follows mainly from the underestimated absolute density, since a scale error of $n_e$ enters $\beta n_0$ inversely. The absolute density from the phase chirp requires no receiver calibration but is systematically low by $\sim 20\%$ ($0.80 \pm 0.15$ of true): $\nu_{ei}$ is a modest fraction of the total collision frequency, and even a few-percent mismatch between $\nu_{en} + \nu_{ei}$ and the exact $\nu_{\text{eff}}$ is amplified; the accuracy is limited mainly by the knowledge of $k_{ei}(T_e)$, i.e. of the Coulomb logarithm. Most of the change of $\nu$ occurs within the first nanosecond, while $n_e$ is high. An IF bandwidth $\gtrsim 10$ GHz is therefore required; with 2 GHz the phase chirp is not resolved and the inversion becomes degenerate. The frequency scan over 10–300 GHz determines $\nu(0)$ to $\sim 25\%$ with a 10% calibration error, because the deviation from the $f^2$ law at 300 GHz is only 30–40%; above $\sim 0.5$ THz ($\Omega \gtrsim \nu$) it would be more accurate.

## 12.3. Limitations

The single-shot SNR is low, so coherent accumulation is required. It is made possible by the phase locking of the carrier to the beat; however, it requires shot-to-shot reproducibility of the plasma. The time resolution is limited by the IF bandwidth; the fastest decay ($\lesssim 0.1$ ns) is seen only through the spectral wings. In a dense channel ($N_l \gtrsim 10^{14}$ $\text{m}^{-1}$) the amplitude is distorted by refraction ($D$ grows as the density decays), and $D(n)$ must be included in the forward model; the phase hardly depends on $D$, which makes $\nu(t)$ more reliable than amplitude-based quantities. The inversion relies on the current model (Section 6.3, Appendix C), on BOLSIG+ values of $\nu_{en}(T_e)$ and $k_{ei}(T_e)$, and on the known beam profiles and crossing angle. The thermal force (Section 7.4) adds to the phase a term $\arg(1 + \mathcal{R})$ of tens of degrees that changes with $\nu_\varepsilon(t)$; it is neglected in the synthetic example of Section 12.2, and a realistic inversion must include it in the forward model.

*Practical realization of the accumulation.* Accumulation of $10^2$–$10^4$ shots takes 10 s–17 min at 10 Hz and less at the 100–200 Hz of compact TEA $CO_2$ lasers with 0.1–0.3 J per pulse [82]; 0.15–0.3 J in 50 ns corresponds to $\mathcal{I}_1 + \mathcal{I}_2 \approx (2\text{–}4) \times 10^{12}$ $\text{W/m}^2$ at $r_L = 1$ mm, and higher intensities require a smaller $r_L$ or a larger laser. Each of the two frequencies must be a single longitudinal mode, since the beats between longitudinal modes (spaced by $\sim 150$ MHz) would destroy the narrow line. Synchronized single-mode emission on two independently tunable lines has been obtained from a hybrid TEA $CO_2$ laser [83], and a shot-to-shot stability of the balance between two lines better than 90% has been reached in a high-power system [84]. With two independent lines the absolute phase of the beat is random from shot to shot, but an external phase reference is not necessary: the single-shot SNR at the start of the signal ($\sim 15$ per 0.1-ns sample in Section 12.2) is sufficient to measure the initial phase of each shot, and each shot can be referred to its own initial phase before summation, because the inversion uses only the change of the phase, $\arctan[\Omega/\nu(t)] - \arctan[\Omega/\nu(0)]$. The phase of the signal is set by the optical beat and is insensitive to the position of the channel: a transverse displacement of 10–50 µm or a shift of the start of the channel by 5 mm changes it at 100 GHz by less than 0.1 rad. The jitter of the TEA discharge (several nanoseconds) changes only the part of the $CO_2$ laser pulse that the plasma sees, i.e. the amplitude, which is normalized by the $CO_2$ laser pulse recorded in each shot; the acquisition is triggered by the femtosecond pulse, and the broadband precursor of the filament (Section 10) gives an additional time mark. Long free filaments fluctuate strongly from shot to shot because of laser jitter and air turbulence [85]; a short channel formed by moderate focusing or by an axicon is much more reproducible. The accumulated signal gives the ensemble-averaged $n_e(t)$ and $\nu(t)$, and the initial amplitude of each shot can be used to normalize the shots or to reject outliers. At repetition rates $\gtrsim 100$ Hz the gas in the channel has to be refreshed between shots by a weak cross flow (Section 10).

## 12.4. Diagnostics with the $CO_2$ laser radiation itself

Without probe lasers or external microwave sources, using only IR detectors and spectral selection, the $CO_2$ laser beams provide three further diagnostic channels. Estimates are for $\mathcal{I}_1 + \mathcal{I}_2 = 10^{13}$ W/m$^2$, $r_L = 1$ mm, $a = 100$ µm, $n_e = 10^{23}$ m$^{-3}$ and $T_e \approx 0.4$ eV; the signals per pulse include the overlap factor and the decay $n_e(t)$ of Section 7. The plasma is the filled filament channel of Sections 4–6 (Gaussian radial profile, $a = 100$ µm, $n_e = 10^{23}$ m$^{-3}$) inside the wider $CO_2$ laser beams, not a bulk plasma filling the beams. For the waveguide configurations of Section 6.4, channels 2 and 3 change: the light is guided rather than expelled, so there is no deflected halo, and the absorption is determined by the whole beam passing through the plasma, $(n/n_c)\nu/c$, rather than by the fraction $2(a/r_L)^2$ of the beam power.

*At 10.6 µm light is scattered predominantly by electrons.* The Thomson cross section $r_e^2$ is independent of the wavelength, whereas molecular Rayleigh scattering falls as $\lambda^{-4}$ (by $1.6 \times 10^5$ relative to 532 nm). Per unit length and solid angle, $n_e r_e^2 \approx 8 \times 10^{-7}$ m$^{-1}$sr$^{-1}$ at $10^{23}$ m$^{-3}$ versus $N\, d\sigma_R/d\Omega_s \approx 10^{-11}$ m$^{-1}$sr$^{-1}$ for air. Electrons dominate down to $n_e \sim 10^{18}$ m$^{-3}$. Thus, the scattered $CO_2$ laser light is a plasma signal; conversely, the neutral gas cannot be diagnosed by Rayleigh scattering at 10.6 µm.

*1. Thomson scattering of the $CO_2$ laser light.* The regime is strongly collective: $\alpha_s \approx 80$ at 90° and $\approx 57$ in backscatter (17–24 at $10^{22}$ m$^{-3}$), where $\alpha_s = 1/(k_s \lambda_D)$ is the scattering parameter, $\lambda_D \approx 15$ nm the Debye length and $k_s = |\mathbf{k}_i - \mathbf{k}_{sc}| = 2k\sin(\theta_s/2)$ the scattering wavenumber ($\mathbf{k}_i$ and $\mathbf{k}_{sc}$ are the wave vectors of the incident and scattered light, $\theta_s$ is the scattering angle). Since $\alpha_s \gg 1$, the scattering density fluctuations have wavelengths $2\pi/k_s$ much longer than $\lambda_D$, and the light is scattered not by individual electrons but by collective plasma oscillations. The broad noncollective electron feature (width $\sim k_s v_{Te}$), usually used to measure $T_e$, is therefore absent: its weight $\sim 1/(1 + \alpha_s^2)$ is concentrated in two narrow satellites at $\pm\omega_p$, and almost all the scattered power goes into the ion feature at the laser frequency; noncollective scattering at 10.6 µm would require $n_e \lesssim 3 \times 10^{19}$ m$^{-3}$ or a separate visible probe.

- Electron satellites at $\pm\omega_p$: $\Delta\lambda/\lambda \approx \omega_p/\omega = 0.10$ at $10^{23}$ m$^{-3}$ ($\pm 1.06$ µm), 0.032 at $10^{22}$ ($\pm 0.34$ µm) and 0.010 at $10^{21}$ ($\pm 0.11$ µm). Their position determines the absolute $n_e(t)$ without the current model and without calibration. The satellites are broadened by collisions ($\nu/\omega_p \approx 0.17$ at $10^{23}$ m$^{-3}$), which restricts the method to $n_e \gtrsim (0.3\text{–}1) \times 10^{22}$ m$^{-3}$. Signal: the satellite weight is $\sim 1/\alpha_s^2 \approx 2 \times 10^{-4}$; for the full $CO_2$ laser intensity in the channel, a 1-cm viewed length and a collection solid angle of 0.01 sr this gives $\sim 4 \times 10^{-9}$ W. Two effects reduce the signal. First, a dense channel expels the light (Section 6.2), so the signal is multiplied by the overlap factor averaged over the viewed length; for the first centimeter of the channel it is 0.18 at $10^{23}$ m$^{-3}$ and 0.6 at $10^{22}$ m$^{-3}$. Second, $n_e \gtrsim 10^{22}$ m$^{-3}$ is maintained only for $\approx 1.6$ ns at $10^{13}$ W/m$^2$ (Section 7). Since the satellite power, $\propto n_e/\alpha_s^2$, hardly depends on $n_e$, the signal is only $\sim 150$ photons per pulse, and accumulation over many shots is required. The shift of several percent allows separation from stray light by a grating and filters; the detector is a cooled HgCdTe photodiode, as in $CO_2$ laser scattering diagnostics of plasmas [86] (for HgCdTe detectors see [87]).
- The ion feature at the laser frequency carries most of the power. Its integrated weight $\approx 1/(1 + T_e/T_i) \approx 0.06$ is independent of collisions (it is determined by the thermal fluctuation level): $\sim 1.5 \times 10^{-6}$ W at $10^{23}$ m$^{-3}$ for the full intensity in the channel; with the overlap factor and the decay of $n_e$ (the power is proportional to $n_e$) this gives $\sim 3 \times 10^4$ photons per pulse. The ratio of its intensity to $n_e$ (from the satellites) gives $T_e/T_i$ and, with $T_i \approx T_{\text{gas}}$, $T_e$. This is a direct test of the BOLSIG+ mean energy. The difficulty is that this feature coincides with the laser frequency: with beam powers of $\sim 1.6 \times 10^7$ W, stray light must be suppressed to $\sim 10^{-13}$, which requires careful beam dumps and baffling.

*2. Refraction and diffraction of the transmitted beams.* About $2(a/r_L)^2 \approx 2\%$ of the beam power, i.e. $\sim 3 \times 10^5$ W, passes through the channel cross-section. A dense channel expels this light (Section 6.2) into angles $\sim \lambda/(\pi a) \approx 34$ mrad, ten times the beam divergence $\lambda/(\pi r_L) \approx 3.4$ mrad. The deflected fraction $(1 - \widetilde{D})$ shows how much $N_l$ exceeds the limit $1/(4r_e)$, i.e. it measures directly the averaged overlap factor $\widetilde{D}(t)$ that Sections 6.2–6.3 had to take from the model; the angular distribution depends on $\omega_p a/c$. A fast IR detector ($\sim 1$ ns) behind an annular stop in the far field records the decay of the halo as the density falls;

the moment at which it disappears marks the same reference $N_l \approx 1/(4r_e)$ as the onset of microwave emission. This is the strongest and simplest channel.

*3. Absorption (inverse bremsstrahlung).* If the light filled the channel, the depletion rate at $10^{23}$ $\mathrm{m}^{-3}$ would be $-(1/P_L)dP_L/dz \approx 2.1$–$2.8$ $\mathrm{m}^{-1}$ (Section 7.3). However, a dense channel expels the light, and the absorption, like the drive of the current, is determined by the effective linear density: $-(1/P_L)dP_L/dz = 2e^2\nu N_l^{\mathrm{eff}}/(\varepsilon_0 m\omega^2 c\,\pi r_L^2)$, which at $N_l^{\mathrm{eff}} \approx N_l^{\mathrm{lim}}$ is $2\nu c/(\omega^2 r_L^2) \approx 0.06$ $\mathrm{m}^{-1}$. With the overlap factor of Section 6.3 (static plasma, $\nu = 3.1 \times 10^{12}$ $\mathrm{s}^{-1}$) the absorbed fraction over a 30-cm channel is 0.3–0.6% of the beam power for $n_0 = 10^{21}$–$10^{23}$ $\mathrm{m}^{-3}$, almost independently of the density (without refraction it would be 0.6–60%). The dip in the transmitted power is proportional to $\int \nu N_l^{\mathrm{eff}} dz$; together with $\nu$ from the microwave phase (Section 12.2) it gives $n_e$ for a thin channel ($N_l \lesssim 1/(4r_e)$, $\tilde{D} \approx 1$) and $N_l^{\mathrm{eff}}$, i.e. $\tilde{D}$, for a dense one, independently of channel 2.

*What does not work.* Coherent mixing (scattering into the sidebands $\omega_2 + \Omega$ and $\omega_1 - \Omega$ by a density modulation, as in [12]) is negligible: in the luminal geometry the current wave carries practically no density modulation, $\delta n/n \approx v/c \sim 10^{-10}$. The difference between the plasma phase shifts of the two beams is only $\sim \Omega/\omega \sim 10^{-4}$ of the phase shift itself; interferometry without a reference arm is therefore impossible.

| Channel | Parameter | Signal | Difficulty |
| --- | --- | --- | --- |
| Deflected (refracted) light | $\tilde{D}(t)$, $N_l$ relative to $1/(4r_e)$, channel profile | $\sim 3 \times 10^5$ W | minimal |
| Thomson electron satellites | absolute $n_e(t)$ | $\sim 150$ photons per pulse | weak signal; $n_e \gtrsim 10^{22}$ $\mathrm{m}^{-3}$ |
| Thomson ion feature | $T_e/T_i$, i.e. $T_e$ | $\sim 3 \times 10^4$ photons per pulse | stray-light suppression $\sim 10^{-13}$ |
| Absorption | $\int \nu N_l^{\mathrm{eff}} dz$; $n_e$ for a thin channel | dip of 0.3–0.6% of the beam power | small dip on a large background; mixed with refraction |

Table 18. Diagnostics with the $CO_2$ laser beams themselves.

Together with the microwave signal (Sections 12.1–12.2) this forms a nearly closed set of measurements with a single laser system: $n_e$ from the Thomson satellites, $T_e$ from the ion feature, $\nu(t)$ from the microwave phase, $D$ from the deflected light, and $\beta$ and $\nu_a$ from the envelope.

# 13. Limitations and outlook

*Electrodynamics.* Collision frequency taken at the maximum density, which underestimates the current of a Gaussian channel at $10^{23}$ $\mathrm{m}^{-3}$ by a factor of up to 1.37 and the pulse energy by 4–20% (Section 6.1). Uniform current over the cross-section (the skin effect, which makes $\delta_s < a$ above $\approx 25$ GHz at $10^{23}$ $\mathrm{m}^{-3}$ but only above $\gtrsim 400$ GHz at $3 \times 10^{21}$ $\mathrm{m}^{-3}$, Section 4.4, is not included); undepleted beams; plasma-lens effects on the beam envelope are included only in the paraxial model; the feedback of the current and of skin-layer heating on the plasma profile is not included. The hollow channel is computed for a static wall with a real refractive index and thin-shell screening (Section 6.4, assumptions 1–8). At 1 atm the wall keeps the density required for guiding only for 1–2 ns, and a continuous annular plasma in atmospheric air has not yet been demonstrated (end of Section 6.4). The channel is assumed to be parallel to the bisector of the beams; the effect of a tilt in the crossing plane, which changes the phase velocity of the drive along the channel, is estimated in Section 5.5 for a static plasma only.

*Kinetics.* 0D model solved for the density on the axis with a self-similar Gaussian profile (no radial expansion; valid for $t \ll a^2/D_a$); the radially resolved kinetics, in which the wings of the profile decay more slowly than the core, increases the pulse energies by a factor of 2.1–2.7 with refraction and screening and 2.2–3.3 without (Section 6.1); electron coefficients from a two-term HF BOLSIG+ [49] solution for vibrationally unexcited air ($T_v = 300$ K), whereas 0.2–0.75 eV per molecule is stored in vibrations at $10^{13}$–$2.5 \times 10^{13}$ $\mathrm{W/m}^2$; the response of the electron energy to the beat modulation of the intensity is estimated in the local mean-energy approximation (Sections 7.1 and 7.4), and the resulting thermal force is not included in the self-consistent calculations of Sections 6–12; three-body attachment from [53]; the Coulomb logarithm is $\sim 2.5$–$5$ at $n_e/N \sim 10^{-3}$–$4 \times 10^{-3}$; under these conditions the classical treatment of electron–ion collisions is approximate; the atoms O and N, the molecule NO and the ions $O^+$ and $NO^+$ are included only in a check with the extended scheme (Section 7.3, item 6), with upper estimates of the atom sources; stepwise ionization, vibrational kinetics and associative ionization are not included; the scheme [53] was formulated for cold (200–500 K) vibrationally unexcited gas. Accumulation of heat and vibrational excitation between shots is only estimated (Section 10); the model assumes that every shot starts in fresh gas at 300 K.

*Open problems.* (i) Lower pressure ($\nu \propto p_g$, three-body attachment $\propto p_g^2$, current $\propto 1/\nu$); an optimum may lie at 0.1–0.3 atm. (ii) Ionization equilibrium ($\nu_i \approx \nu_a + \beta n_e$) with a long $CO_2$ laser pulse for truly monochromatic generation (linewidth $\sim 1/\tau_p$) and its stability against overheating. (iii) Arrays of channels with phase shifts and focusing of the radiation. (iv) A 2D ($r$, $z$) model with a self-consistent field and kinetics. (v) Creation of uniform annular plasmas in air by high-order (vortex) Bessel beams, the kinetics of the wall and ways to extend the lifetime of the waveguide (thicker walls, trains of femtosecond pulses, reduced pressure). (vi) Experimental demonstration with a TEA $CO_2$ laser with two lines or a modulator, a femtosecond filament along the axis, a cone collector and a heterodyne receiver. (vii) A self-consistent calculation of the current with the thermal force (Section 7.4), including the time-dependent electron energy distribution. (viii) The optimum superluminal tilt of the channel to the bisector in the crossing plane with the plasma kinetics (Section 5.5).

# 14. Conclusions

The main results of this work are as follows.

1. In a long plasma channel oriented along the bisector of the beams the driven current forms a traveling wave that moves practically at the speed of light. The fields of its charge and current then almost cancel each other, so that the plasma does not screen the current. Screening remains only in short regions near the ends of the channel, where the current must vanish and uncompensated charges accumulate.

2. The channel radiates as a traveling-wave antenna into a narrow forward cone. For a smooth overlap of the beams the radiated power does not depend on the channel length, while the radiation becomes more directional as the length increases. The overlap length and the cone angle are set by the crossing angle of the beams.

3. The beat pattern moves at the speed of light only along the bisector of the beams; across it, and in particular for counter-propagating beams (as in coherent Rayleigh–Brillouin scattering), it is slow and does not radiate efficiently. A superluminal (Cherenkov) regime obtained with a larger crossing angle brings no gain. A tilt of the channel to the bisector in the crossing plane changes the phase velocity of the beat pattern along the channel much more strongly: if the tilt makes the beat pattern move along the channel slower than light, the power decreases; if it makes it move faster than light, the emission becomes phase-matched along the channel and the power increases without requiring a thinner channel. The channel must therefore be carefully aligned with the bisector.

4. The breakdown threshold of air for the $CO_2$ laser intensity is $\approx 3 \times 10^{13}$ $W/m^2$. It is lowered by the beat modulation of the intensity and by vibrational excitation of the gas, so that intensities of $(3–5) \times 10^{12}$ $W/m^2$ are recommended and $10^{13}$ $W/m^2$ should be regarded as an upper limit. Below the threshold the electrons are heated to an energy of about 1 eV, which slows recombination and keeps the electron density high for nanoseconds.

5. Refraction of the $CO_2$ laser beams on a dense filled channel pushes the light out of the plasma. The channel may contain many more electrons, but only about $N_l^{\text{lim}} = 1/(4r_e) \approx 9 \times 10^{13}$ $m^{-1}$ of them per unit length are exposed to the beat force and drive the longitudinal current; the others take part only in the screening. As a result, the radiated power saturates at $\sim 10^{-11}$ W at 10 GHz, the pulse energy with the ponderomotive drive alone is $10^{-19}$–$10^{-17}$ J and 90% of it is emitted within 7–9 ns; the radially resolved kinetics, in which the wings of the profile decay more slowly than the core, increases the energy 2.2–2.7 times and the emission time to $\approx 20$–25 ns. A filled channel a few centimeters long is therefore sufficient.

6. The beat also modulates the electron temperature, which produces an electron-pressure (thermal) force with the same luminal structure as the ponderomotive force. An estimate with the BOLSIG+ coefficients shows that at 10 GHz it exceeds the ponderomotive force by an order of magnitude, whereas at 300 GHz the two forces are comparable. The powers and energies obtained with the ponderomotive drive alone are therefore lower bounds, the advantage of high frequencies largely disappears, and the phase of the emission acquires an additional shift. A self-consistent treatment of this force is left for future work.

7. A plasma waveguide removes the limit on the linear density set by refraction. A hollow channel reduces the required $CO_2$ laser power by more than two orders of magnitude, and a waveguide with a lower-density plasma in the core radiates several times more than the best filled channel at a 60 times lower $CO_2$ laser power. The density of the core plasma is limited by absorption of the $CO_2$ laser light.

8. The detected signal can itself be used for diagnostics of the filament plasma: with a phase-locked heterodyne receiver and coherent accumulation over many shots it gives the decay of the electron density, the collision frequency and, through electron–ion collisions, the absolute electron density. The scattered and transmitted $CO_2$ laser light provides additional information on the electron density and temperature and on the overlap of the beams with the plasma.

9. The device should be regarded as a phase-locked, tunable coherent microwave source rather than a high-efficiency THz generator. In energy and efficiency it is inferior to femtosecond-filament THz sources by many orders of magnitude. Its advantage is the externally set, electronically tunable and phase-locked narrow-band emission in the 1–300 GHz range at a remote location. It may therefore be useful wherever frequency, phase and spectral purity matter more than energy:

   - time-resolved diagnostics of the decaying filament plasma, including, in a thin channel, the first nanosecond after the femtosecond pulse, which is difficult to access by microwave scattering and other methods. The envelope, phase and frequency dependence of the signal give the decay of the electron density, the collision frequency and the absolute density without calibration of the collection efficiency, and, through the thermal force, information on the energy relaxation of the electrons;
   - a remote, phase-locked microwave source in air whose position is set by the optics and which needs no antennas, electrodes or waveguides, for example as a coherent reference or calibration source for receivers;
   - coherent combination of the emission of several channels placed on beat fringes of the same sign, whose currents are driven in phase; such phased arrays of plasma channels could increase the radiated power and steer the beam by the phase of the drive;
   - laboratory studies of the nonlinear electrodynamics of a collisional plasma: current waves moving at the speed of light without depolarization screening, and the competition of the ponderomotive and thermal nonlinearities at the beat frequency.

# Appendix A. Numerical methods

All calculations were performed in Python 3.13 with NumPy, SciPy and Matplotlib [88]. Standard references for the algorithms are given in the second column; general background (quadrature, interpolation, discrete Fourier transforms) is in [89].

| Calculation (section) | Method | Discretization / accuracy | Check |
| --- | --- | --- | --- |
| Example of [1] (3.2) | direct evaluation; $\nu$ by inverting Eq. (10) of [1] | – | reproduces $\mathcal{I}_{\mathrm{rad}}$ and $E_{0,\mathrm{rad}}$ of [1] |

| Calculation (section) | Method | Discretization / accuracy | Check |
| --- | --- | --- | --- |
| Depolarization factor, $\ell_{\text{end}}$ (3.3, 4.4) | exact prolate-spheroid formula [24]; $\ell_{\text{end}}$ by Brent root finding [90] | – | confirmed by the self-consistent solver (6.3) |
| $N_{\text{eff}}$ of a long channel (4.2) | analytic with $K_0$ | – | – |
| Radiation patterns and powers (5) | adaptive quadrature (QUADPACK [91]) with break points near $\theta = 0$; analytic Fourier transform for the Gaussian envelope | $2 \times 10^5$ angles for maxima | Hertzian-dipole limit; asymptote $\ln(2k_0L) - 0.42$; $P = Z_0I_0^2/8$ |
| Electron coefficients, threshold (7.1) | tables computed with BOLSIG+ [49] (HF Boltzmann solution, cross sections [50–52]) on 50 $E/N$ × 5 ionization degrees; bilinear interpolation in $\lg(E/N)$, $\lg(n_e/N)$ [89]; threshold from $\nu_i = \nu_a$ on 400 intensities | $E/N$ 100–20 000 Td, $n_e/N$ $10^{-6}$–$4 \times 10^{-3}$ | Power/N = Re$(\mu N)(E/N)^2$ (rms $E/N$); $\nu_{\text{eff}} \approx \nu_{en} + \nu_{ei}$; threshold $\approx 3 \times 10^{13}$ W/m$^2$ (mean intensity; $\approx 1.7 \times 10^{13}$ with the beat modulation, quasi-stationary) |
| Full plasma composition kinetics (7) | stiff system of 10 ODEs, implicit variable-order BDF (NDF variant, quasi-constant step) [92, 93]; BOLSIG+ electron coefficients updated at every step from the current $n_e/N$ | rtol $10^{-6}$, atol $10^3$ cm$^{-3}$ | during the first $\approx 10$ ns lies between the analytic single-$\beta$ solutions $n_0/(1 + \beta n_0 t)$ for cold electrons ($T_e = 300$ K, $\beta = 2 \times 10^{-13}$ m$^3$/s) and hot electrons ($T_e = 2/3\,\bar{\varepsilon} =$ 0.4–1.3 eV, Table 8; $\beta = 2 \times 10^{-13}(0.026\ \text{eV}/T_e)^{0.7} = (2.9\text{–}1.3) \times 10^{-14}$ m$^3$/s [53]); later it falls below both because of attachment and conversion into $O_4^+$ |
| Extended kinetics with O, N, NO, $O^+$, $NO^+$ (7.2, 7.3) | same BDF solver, 15 ODEs; atom sources from BOLSIG+ dissociation and excitation rates; energy as in (6.2, 8.2) | as for the full plasma composition kinetics | without the new reactions reproduces the basic scheme |
| Spectrum (8.1) | interpolation of $n_e(t)$ in $\log t$ onto a uniform grid; zero-padded FFT [94] | step 5 ps, window 100 ns, $2^{22}$ points | Parseval: $\int (dW/df)\,df = \int P\,dt$ within 1% over the full band; 92–97% of the energy lies within $\pm 2.5$ GHz of $f_0$ (the rest in the wings due to the abrupt onset) |
| Phase velocities, Cherenkov regime (5.5) | analytic | – | – |
| Integral $\pi^2/3$ (6.1) | adaptive quadrature on $[0, \infty)$ [91] | – | agreement to $10^{-12}$ |
| Radially resolved kinetics (6.1) | kinetic scheme of Section 7.2 solved independently at each radius with the local initial density and beam intensity; drive and $\nu(n)$ integrated over the cross-section; self-consistent current and far field as in (6.3, 8.2) | 39 radii, $\rho^2/a^2 =$ 0–15 (step 0.25 up to 4, 0.5 above); 51 instants, logarithmic in $\tau$ from 1 ps to 100 ns | the self-similar variant reproduces Table 12, column 5, and Table 11, rows 7–9, to 1% |
| Refraction (6.2) | paraxial equation in cylindrical geometry: Crank–Nicolson in $z$ [37, 38], finite-volume radial Laplacian, banded tridiagonal solver [39]; absorbing layer as imaginary potential [40] | $\Delta\rho = 2$ µm, $\Delta z = 50$ µm, radial domain 10 mm, absorber 6–10 mm | free beam computed with the same scheme; halving $\Delta\rho$ or $\Delta z$ changes $D$ by $< 7 \times 10^{-4}$; power conserved to $10^{-6}$ and vacuum Gaussian-beam diffraction reproduced to $2 \times 10^{-4}$; a run without absorber (boundary reflections) was discarded |
| Energy with refraction and kinetics (6.2, 8.2) | table $D(z; n)$ on a logarithmic density grid, interpolation in $\lg n$; far field by trapezoidal quadrature in $z$ and $\theta$; energy by trapezoidal rule in $\tau$ [89] | 12–15 densities; 60–70 times; $\Delta z = 0.1$ mm | reproduces Section 8 without refraction |
| Self-consistent current (6.3) | Fredholm equation of the second kind, Nyström method [95]; kernel built in the spectral domain (exact cylinder form factor via scaled Bessel functions [96]; for $\lvert p \rvert < k_0$ the exact form with complex argument $\kappa a = -ik_\perp a$, which contains radiation damping), | $M = 3000$ nodes along $z$ ($\Delta z = 0.1$ mm, $p_{\text{max}}a \approx 3$); $\Delta z =$ 4–20 µm for short channels | 1-mm channel vs depolarization estimate; 30-cm channel: 0.97 of unscreened power; convergence in $\Delta z$ (200–50 µm: change below 0.1%); power balance (C9) vs Eq. (16) within 1% |

| Calculation (section) | Method | Discretization / accuracy | Check |
| --- | --- | --- | --- |
| | transformed by FFT with 8× padding to a Toeplitz matrix [97]; dense LU solution [39, 97]; $n_{\mathrm{MW}} = 1$ in the kernel, with $q = k_0(1 + \Delta)$, $\Delta = 10^{-4}$, prescribed (at 10 GHz the results change by $< 2\%$ for $-1.5 \times 10^{-4} \le \Delta \le 10^{-4}$, Section 5.6) | | |
| Hollow channel (6.4) | same Crank–Nicolson scheme as in (6.2) with the annular profile and a Gaussian input beam $r_L = 0.64R_{\mathrm{in}}$; Nyström method [95] with the thin-shell kernel $G = I_0(\kappa\bar{R})K_0(\kappa\bar{R})$; $\nu$ from BOLSIG+ at $n_e/N = n_0/N$ | $\Delta\rho = 1$ µm, $\Delta z = 50$ µm, radial domain 2.5 mm, absorber from 1.5 mm; $\Delta z = 0.1$ mm for the current | halving $\Delta\rho$ or $\Delta z$, or doubling the domain, changes $N_l^{\mathrm{eff}}$ by $< 1\%$ at 1 and 30 cm and by $< 2.5\%$ at 10 cm ($n_0 = 10^{23}$ $\mathrm{m}^{-3}$, $R_{\mathrm{in}} = 100$ µm) |
| Synthetic diagnostic (12) | complex heterodyne signal with Gaussian receiver noise; weighted nonlinear least squares (trust-region reflective) on the phase with BOLSIG+ $\nu_{en}(n)$, $\nu_{ei}(n)$; fixed-point iteration for $n(t)$; Monte Carlo over noise (NumPy PCG64 generator, fixed seed) | $dt = 0.1$ ns, 200 noise realizations; frequency scan: 500 realizations of the calibration error | recovered parameters vs. kinetic model |

Table A1. Numerical methods, discretization and checks. $\Delta\rho$ and $\Delta z$ are the radial and longitudinal grid steps; $M$ is the number of nodes in the discretization of the integral equation (30).

# Appendix B. Ion kinetic scheme

Rate constants in $\mathrm{cm}^3$/s (two-body) and $\mathrm{cm}^6$/s (three-body); $T$ and $T_e$ in K. After Kossyi et al. [53] unless stated otherwise.

| Process | Rate constant |
| --- | --- |
| $\mathrm{e + O_2 + O_2 \rightarrow O_2^- + O_2}$ | $1.4 \times 10^{-29}(300/T_e)e^{-600/T}e^{700(T_e-T)/(T_eT)}$ |
| $\mathrm{e + O_2 + N_2 \rightarrow O_2^- + N_2}$ | $1.07 \times 10^{-31}(300/T_e)^2e^{-70/T}e^{1500(T_e-T)/(T_eT)}$ |
| $\mathrm{e + O_2 \rightarrow O^- + O}$ | BOLSIG+ (cross section [51]) |
| $\mathrm{O_2^- + O_2 \rightarrow e + 2O_2}$ | $2.7 \times 10^{-10}(T/300)^{0.5}e^{-5590/T}$ |
| $\mathrm{O_2^- + N_2 \rightarrow e + O_2 + N_2}$ | $1.9 \times 10^{-12}(T/300)^{0.5}e^{-4990/T}$ |
| $\mathrm{O^- + O_2 + M \rightarrow O_3^- + M}$ | $1.1 \times 10^{-30}(300/T)$ |
| $\mathrm{N_2^+ + N_2 + M \rightarrow N_4^+ + M}$ | $5 \times 10^{-29}(300/T)^2$ |
| $\mathrm{N_2^+ + O_2 \rightarrow O_2^+ + N_2}$ | $6 \times 10^{-11}(300/T)^{0.5}$ |
| $\mathrm{N_4^+ + O_2 \rightarrow O_2^+ + 2N_2}$ | $2.5 \times 10^{-10}$ |
| $\mathrm{O_2^+ + O_2 + M \rightarrow O_4^+ + M}$ | $2.4 \times 10^{-30}(300/T)^3$ |
| $\mathrm{O_2^+ + N_2 + N_2 \rightarrow O_2^+N_2 + N_2}$ | $9 \times 10^{-31}(300/T)^2$ |
| $\mathrm{O_2^+N_2 + N_2 \rightarrow O_2^+ + 2N_2}$ | $1.1 \times 10^{-6}(300/T)^{5.3}e^{-2360/T}$ |
| $\mathrm{O_2^+N_2 + O_2 \rightarrow O_4^+ + N_2}$ | $10^{-9}$ |
| $\mathrm{O_4^+ + M \rightarrow O_2^+ + O_2 + M}$ | $3.3 \times 10^{-6}(300/T)^4e^{-5030/T}$ (constant of [53] for M = $\mathrm{O_2}$, used for all M) |
| $\mathrm{e + N_2^+ \rightarrow N + N}$ | $1.8 \times 10^{-7}(300/T_e)^{0.39}$ |
| $\mathrm{e + O_2^+ \rightarrow O + O}$ | $2.7 \times 10^{-7}(300/T_e)^{0.7}$ |
| $\mathrm{e + N_4^+ \rightarrow 2N_2}$ | $2 \times 10^{-6}(300/T_e)^{0.5}$ |
| $\mathrm{e + O_4^+ \rightarrow 2O_2}$ | $1.4 \times 10^{-6}(300/T_e)^{0.5}$ |
| $\mathrm{e + O_2^+N_2 \rightarrow O_2 + N_2}$ | $1.3 \times 10^{-6}(300/T_e)^{0.5}$ |
| $\mathrm{e + e + X^+ \rightarrow e + X}$ | $10^{-19}(300/T_e)^{4.5}$ |
| $\mathrm{X^+ + Y^-}$ (+M) $\rightarrow$ neutrals | $2 \times 10^{-7}(300/T)^{0.5} + 2 \times 10^{-25}(300/T)^{2.5}[M]$ |

# Appendix C. Derivation of the integral equation for the channel current

All quantities vary as $e^{-i\Omega t}$. The channel of radius $a$ occupies $0 \le z \le L$; outside this interval there are no electrons. We use the thin-wire approximation $k_0 a \ll 1$, $\kappa a \lesssim 1$ and assume that the longitudinal current is distributed uniformly over the cross-section when its self-field is calculated (for a Gaussian profile the form factor changes by $\sim 10\%$, Section 6.1).

**1. Equation of motion and the overlap factor.** An electron at the transverse position $\boldsymbol{\rho} = (x, y)$ (a vector in the plane perpendicular to the channel axis, $|\boldsymbol{\rho}| = \rho$) is driven by the local beat force, proportional to the local product of the two $CO_2$ laser fields, $a_0 |E(\boldsymbol{\rho}, z)|^2 / \langle |E_0|^2 \rangle \, e^{iqz}$ (identical beam profiles), and by the longitudinal self-field $E_z$. Here $E_0(\boldsymbol{\rho})$ is the field without plasma, $\langle |E_0|^2 \rangle = \int n |E_0|^2 dS / N_l$ is its square averaged over the electrons, and $a_0$ is the drive amplitude at this mean vacuum intensity; for $r_L \gg a$ it differs from the on-axis value by $\sim 2(a/r_L)^2$.

$$-i\Omega v = a_0 \frac{|E(\boldsymbol{\rho}, z)|^2}{\langle |E_0|^2 \rangle} e^{iqz} - \frac{e}{m} E_z - \nu v \;\Rightarrow\; v = \frac{1}{\nu - i\Omega} \left[ a_0 \frac{|E|^2}{\langle |E_0|^2 \rangle} e^{iqz} - \frac{e}{m} E_z \right]. \qquad (C1)$$

**2. Current.** Integrating $j_z = -en(\boldsymbol{\rho}, z)v$ over the cross-section,

$$I(z) = -e \int n \, v \, dS = -\frac{eN_l}{\nu - i\Omega} \left[ a_0 D(z) e^{iqz} - \frac{e}{m} \langle E_z \rangle \right], \qquad D(z) = \frac{\int n |E|^2 dS}{\int n |E_0|^2 dS}, \quad N_l = \int n \, dS. \qquad (C2)$$

Since $a_0 / \langle |E_0|^2 \rangle = a_{0,\text{peak}} / \left| E_{\text{peak}} \right|^2$, where $E_{\text{peak}}$ is the on-axis field of the incident beam at $z = 0$, the source term is $N_l a_0 D(z) = a_{0,\text{peak}} N_l^{\text{eff}}(z)$ exactly, with $N_l^{\text{eff}}$ from Eq. (29); this gives the right-hand side of Eq. (30). Two features of Eq. (30) follow directly from (C2). The drive is weighted by the overlap factor $D(z)$, defined exactly as in Eq. (28), whereas the self-field acts on all $N_l$ electrons. The latter is justified because the 10-GHz field penetrates the whole channel: for $\nu \gg \Omega$ the skin depth is $\delta_s = (c/\omega_p)\sqrt{2\nu/\Omega} \approx 170\ \mu\text{m} > a$ at $n = 10^{23}\ \text{m}^{-3}$ and $\nu = 3.1 \times 10^{12}\ \text{s}^{-1}$, and larger at lower densities. Since $\kappa a \ll 1$, $E_z$ is nearly uniform across the channel, and we use its cross-section average $\langle E_z \rangle$.

**3. Potentials of an arbitrary current $I(z)$.** Air is treated as a dielectric with $\varepsilon_r = n_{\text{MW}}^2$ ($n_{\text{MW}} - 1 \approx 3 \times 10^{-4}$) and $\mu = \mu_0$. In the Lorenz gauge of this medium, $\nabla \cdot \mathbf{A} + (\varepsilon_r / c^2) \, \partial_t \varphi = 0$, the potentials satisfy $(\nabla^2 + k_0^2) A_z = -\mu_0 j_z$ and $(\nabla^2 + k_0^2) \varphi = -\rho_{\text{ch}} / (\varepsilon_0 \varepsilon_r)$ with $k_0 = n_{\text{MW}} \Omega / c$. The line charge follows from continuity, $-i\Omega Q + dI/dz = 0$, i.e. $Q = -(i/\Omega) \, dI/dz$. After the Fourier transform $\tilde{I}(p) = \int I(z) e^{-ipz} dz$, we have $\tilde{Q}(p) = (p/\Omega) \tilde{I}(p)$, and each potential satisfies the radial equation $(\nabla_\perp^2 - \kappa^2) \tilde{A} = -\mu_0 \tilde{I} \, \Theta(a - \rho) / \pi a^2$ with $\kappa^2 = p^2 - k_0^2$. Its regular solution is

$$\tilde{A}_z(\rho) = \frac{\mu_0 \tilde{I}}{\pi a^2 \kappa^2} \begin{cases} 1 - \kappa a \, K_1(\kappa a) \, I_0(\kappa \rho), & \rho < a \\ \kappa a \, I_1(\kappa a) \, K_0(\kappa \rho), & \rho > a \end{cases}, \qquad (C3)$$

which is continuous with its derivative at $\rho = a$ because $I_0(x) K_1(x) + I_1(x) K_0(x) = 1/x$. With $\int_0^a I_0(\kappa \rho) \rho \, d\rho = a I_1(\kappa a) / \kappa$, its average over the cross-section is

$$\langle \tilde{A}_z \rangle = \frac{\mu_0 \tilde{I}(p)}{2\pi} G(p), \qquad \langle \tilde{\varphi} \rangle = \frac{\tilde{Q}(p)}{2\pi \varepsilon_0 \varepsilon_r} G(p), \qquad G(p) = \frac{2[1 - 2I_1(x) K_1(x)]}{x^2}, \quad x = \kappa a. \qquad (C4)$$

For $x \ll 1$, $G \approx K_0(x) + 1/4$, which reproduces the averaged potential of Section 4.1.

**4. Longitudinal field and the kernel.** From $E_z = -\partial_z \varphi - \partial_t A_z$,

$$\langle \tilde{E}_z \rangle = -ip \langle \tilde{\varphi} \rangle + i\Omega \langle \tilde{A}_z \rangle = \frac{iG\tilde{I}}{2\pi \varepsilon_0 \varepsilon_r \Omega} (k_0^2 - p^2) = \tilde{K}(p) \tilde{I}(p), \qquad \tilde{K}(p) = -\frac{i(p^2 - k_0^2) G(p)}{2\pi \varepsilon_0 \varepsilon_r \Omega}, \qquad (C5)$$

where $\mu_0\varepsilon_0\varepsilon_r\Omega^2 = k_0^2$ was used. The medium enters only through $p^2 - k_0^2$ and the factor $1/\varepsilon_r \approx 1 - 6 \times 10^{-4}$, which is dropped below and in Eq. (31). At $p = q$, $\widetilde{K}(q) = -i\kappa^2 G/(2\pi\varepsilon_0\Omega)$, i.e. $\langle E_z\rangle = -i(c^2\kappa^2/\Omega)\langle A_z\rangle$, which is Eq. (12) with $\kappa^2 = q^2 - k_0^2$ (Section 4.2). The factor $p^2 - k_0^2$ expresses the cancellation of the electrostatic and inductive fields for luminal Fourier components; it is the same cancellation as in Eq. (12), now for each $p$ separately. Returning to coordinates by the convolution theorem gives Eq. (31):

$$\langle E_z\rangle(z) = \int_0^L K(z - z')I(z')\,dz', \qquad K(u) = \int \frac{dp}{2\pi} e^{ipu}\widetilde{K}(p). \qquad (C6)$$

**5. Radiation damping.** For $|p| < k_0$, $\kappa^2 < 0$. The outgoing-wave branch is $\kappa = -ik_\perp$, $k_\perp = \sqrt{k_0^2 - p^2} > 0$, for which $K_0(\kappa\rho) = (i\pi/2)H_0^{(1)}(k_\perp\rho)$ describes a cylindrical wave leaving the channel. Then $G$ acquires an imaginary part (for $k_\perp a \ll 1$, $G \approx -\ln(k_\perp a/2) - \gamma_E + 1/4 + i\pi/2$), and $\mathrm{Re}\,\widetilde{K}(p) \neq 0$: these components of $E_z$ are in phase with the current and describe the power radiated into the cone $\cos\theta = p/k_0$. Components with $|p| > k_0$ are evanescent and give a purely reactive field (screening).

**6. Integral equation.** Substituting (C6) into (C2) leads to Eq. (30), a Fredholm equation of the second kind:

$$I(z) - \frac{e^2 N_l}{m(\nu - i\Omega)}\int_0^L K(z - z')I(z')\,dz' = -\frac{eN_l a_0}{\nu - i\Omega}D(z)e^{iqz}. \qquad (C7)$$

**7. Checks.** (i) Infinite uniform channel, $D = 1$, $I = I_\infty e^{iqz}$: the convolution reduces to multiplication by $\widetilde{K}(q)$, and with $e^2 N_l/(2\pi\varepsilon_0 m) = \omega_p^2 a^2/2$,

$$I_\infty\left[1 + \frac{i\Omega_{\mathrm{sc}}^2}{\Omega(\nu - i\Omega)}\right] = -\frac{eN_l a_0}{\nu - i\Omega}, \qquad \Omega_{\mathrm{sc}}^2 = \omega_p^2\frac{a^2\kappa^2 G(q)}{2}, \qquad (C8)$$

which is exactly Eq. (13). (ii) Short channel ($L \ll \lambda_\Omega$): the kernel is dominated by $|p| \gg k_0$, the end charges are uncompensated, and the solution reproduces the depolarization estimate of Section 3.3 (Section 6.3). (iii) Long channel without refraction: 0.97 of the unscreened power for 30 cm. The current is reduced by the screening of the end charges and, by $\approx 2\%$ in the middle of the channel, by radiation reaction; the latter is of the order of $R_{\mathrm{rad}}/R_{\mathrm{coll}} \approx 3\%$, where $R_{\mathrm{rad}} = (Z_0/2\pi)[\ln(2k_0 L) - 0.42] \approx 265\ \Omega$ follows from Eq. (18) and $R_{\mathrm{coll}} = m\nu L/(e^2 N_l) \approx 8\ \mathrm{k}\Omega$. (iv) Power balance: the power taken from the current by its own field, $P = -\frac{1}{2}\mathrm{Re}\int \langle E_z\rangle I^* dz$, contains only the components $|p| < k_0$; with $\mathrm{Re}\,\widetilde{K} = -k_\perp^2/(4\varepsilon_0\Omega)$,

$$P = \frac{1}{16\pi\varepsilon_0\Omega}\int_{-k_0}^{k_0} k_\perp^2\left|\tilde{I}(p)\right|^2 dp, \qquad (C9)$$

which coincides term by term with the angular integral of Eq. (16) after the substitution $p = k_0\cos\theta$ ($\sin^2\theta = k_\perp^2/k_0^2$, $Z_0/k_0 = 1/\varepsilon_0\Omega$). The numerical kernel satisfies (C9) to within 1% for uniform channels of 5 and 30 cm and for an exponentially decaying current, at 10 and 100 GHz. The numerical solution (Nyström method, kernel built in the spectral domain and transformed by FFT) is described in Appendix A.

# Appendix D. Derivation of Eqs. (17) and (18)

For $I(z) = I_0 e^{iqz}$ on $[0, L]$ with $q = k_0$ the integral in Eq. (16) is $F(\theta) = I_0\left(e^{i\,\delta k\,L} - 1\right)/(i\,\delta k)$ with $\delta k = k_0(1 - \cos\theta)$, and $|F|^2 = 4I_0^2\sin^2(\delta k\,L/2)/\delta k^2$; this gives Eq. (17). With $d\Omega_s = 2\pi\sin\theta\,d\theta$ and the substitution $y = 1 - \cos\theta$, for which $\sin\theta\,d\theta = dy$ and $\sin^2\theta = y(2 - y)$, the total power becomes

$$P = \frac{Z_0 I_0^2}{4\pi}\int_0^2 \frac{2 - y}{y}\sin^2\frac{k_0 L y}{2}\,dy = \frac{Z_0 I_0^2}{4\pi}(2\mathcal{J}_1 - \mathcal{J}_2). \qquad (D1)$$

Writing $\sin^2(k_0 Ly/2) = [1 - \cos(k_0 Ly)]/2$ and substituting $t = k_0 Ly$ in $\mathcal{J}_1 = \int_0^2 y^{-1}\sin^2(k_0 Ly/2)\,dy$, we obtain

$$2\mathcal{J}_1 = \int_0^{2k_0L} \frac{1-\cos t}{t}\,dt = \mathrm{Cin}(2k_0L) = \ln(2k_0L) + \gamma_E - \mathrm{Ci}(2k_0L), \qquad \mathcal{J}_2 = \int_0^2 \sin^2\frac{k_0Ly}{2}\,dy = 1 - \frac{\sin 2k_0L}{2k_0L}, \qquad (D2)$$

where $\gamma_E = 0.5772$ is Euler’s constant. Substitution of (D2) into (D1) gives Eq. (18). For $k_0L \gg 1$ the terms $\mathrm{Ci}(2k_0L)$ and $\sin(2k_0L)/2k_0L$ vanish and $\gamma_E - 1 \approx -0.42$. The logarithm comes from the term $2/y$, i.e. from the narrow lobe near the axis, $y \lesssim 1/k_0L$; for this reason the total power grows only logarithmically with $L$, whereas the peak $dP/d\Omega_s$ grows as $k_0L$. For $k_0L \ll 1$ the expansions $\mathrm{Cin}(x) \approx x^2/4$ and $\sin x/x \approx 1 - x^2/6$ give $P = Z_0k_0^2L^2I_0^2/12\pi = (\pi Z_0/3)(L/\lambda_\Omega)^2I_0^2 \approx 40\pi^2(L/\lambda_\Omega)^2I_0^2$, the Hertzian dipole.

# Declaration of generative AI and AI-assisted technologies

During the preparation of this work the author used Claude Opus 5.5 (Anthropic) to assist with literature search, numerical calculations, preparation of figures and editing of the text; all content was reviewed and verified by the author, who takes full responsibility for it.

# Acknowledgements

The author acknowledges partial support from the Princeton Collaborative Research Facility (PCRF).